\documentclass[11pt]{article}

\usepackage[letterpaper,margin=1in]{geometry}
\usepackage[T1]{fontenc}
\usepackage[utf8]{inputenc}
\usepackage{lmodern}
\usepackage{microtype}

\usepackage{amsmath,amssymb,amsthm,mathtools}
\usepackage{bm}
\usepackage{enumitem}
\usepackage{graphicx}
\usepackage{xcolor}
\usepackage{float}
\usepackage{authblk}

\usepackage[
  colorlinks=true,
  linkcolor=blue!65!black,
  citecolor=green!45!black,
  urlcolor=blue!65!black
]{hyperref}
\usepackage{algorithm}
\usepackage{algpseudocode}
\floatstyle{ruled}
\newfloat{protocol}{htbp}{lop}
\floatname{protocol}{Protocol}
\newlength{\protocolLabelWidth}
\newenvironment{protocolio}
  {\vspace{2pt}%
   \settowidth{\protocolLabelWidth}{\normalfont\bfseries Common Output.}%
   \addtolength{\protocolLabelWidth}{.5em}%
   \begin{description}[style=sameline, align=left, font=\normalfont\bfseries,
    labelwidth=\protocolLabelWidth, labelsep=.65em, labelindent=0pt,
    leftmargin=!, topsep=3pt, itemsep=1pt, parsep=0pt, partopsep=0pt,
    before=\raggedright]}
  {\end{description}\vspace{2pt}\hrule\vspace{2pt}}
\newlist{protocolsteps}{enumerate}{1}
\setlist[protocolsteps]{label=\textbf{Step \arabic*.}, leftmargin=*,
  itemsep=3pt, topsep=2pt, parsep=0pt, partopsep=0pt}
\usepackage[nameinlink,capitalize,noabbrev]{cleveref}
\crefname{protocol}{Protocol}{Protocols}
\Crefname{protocol}{Protocol}{Protocols}

\theoremstyle{plain}
\newtheorem{theorem}{Theorem}[section]

\newtheorem*{lemhyperbolicrestate}{Lemma~\ref{lem:hyperbolic-damping}}
\newtheorem{lemma}[theorem]{Lemma}
\newtheorem{proposition}[theorem]{Proposition}
\newtheorem{corollary}[theorem]{Corollary}

\newtheorem{fact}[theorem]{Fact}

\theoremstyle{definition}
\newtheorem{definition}[theorem]{Definition}

\theoremstyle{remark}
\newtheorem*{remark}{Remark}

\crefname{lemma}{Lemma}{Lemmas}
\crefname{proposition}{Proposition}{Propositions}
\crefname{corollary}{Corollary}{Corollaries}
\crefname{claim}{Claim}{Claims}
\crefname{fact}{Fact}{Facts}
\crefname{definition}{Definition}{Definitions}
\crefname{construction}{Construction}{Constructions}
\crefname{observation}{Observation}{Observations}

\AddToHook{env/lemma/begin}{\crefalias{theorem}{lemma}}
\AddToHook{env/proposition/begin}{\crefalias{theorem}{proposition}}
\AddToHook{env/corollary/begin}{\crefalias{theorem}{corollary}}
\AddToHook{env/claim/begin}{\crefalias{theorem}{claim}}
\AddToHook{env/fact/begin}{\crefalias{theorem}{fact}}
\AddToHook{env/definition/begin}{\crefalias{theorem}{definition}}
\AddToHook{env/construction/begin}{\crefalias{theorem}{construction}}
\AddToHook{env/observation/begin}{\crefalias{theorem}{observation}}

\newcommand{\E}{\mathbb{E}}

\newcommand{\1}{\mathbf{1}}

\newcommand{\TV}{d_{\mathrm{TV}}}

\newcommand{\IC}{\mathsf{IC}}
\newcommand{\CC}{\mathsf{CC}}
\newcommand{\RCC}{\mathsf{R}}
\newcommand{\DCC}{\mathsf{D}}

\DeclareMathOperator{\poly}{poly}
\DeclareMathOperator{\supp}{supp}

\newcommand{\GSampler}{\mathsf{G\text{-}Sampler}}
\newcommand{\Locator}{\mathsf{Locator}}
\newcommand{\CompletionTest}{\mathsf{Test}}
\newcommand{\SampleStoppedRecord}{\mathsf{SampleStoppedRecord}}
\newcommand{\WindowReduce}{\mathsf{WindowReduce}}
\newcommand{\FirstFailure}{\mathsf{FirstFailure}}
\newcommand{\Sample}{\mathsf{Sample}}
\newcommand{\SampleRzero}{\mathsf{Sample}_{R_0}}
\newcommand{\SampleRa}{\mathsf{Sample}_{R_a}}
\newcommand{\ExactSim}{\mathsf{ExactSim}}
\newcommand{\HypCoin}{\mathsf{HypCoin}}

\title{An Almost Tight Compression for Interactive Communication}
\author[1]{Minbo Gao\thanks{gmb17@tsinghua.org.cn}}
\author[2,3]{Penghui Yao\thanks{phyao1985@gmail.com}}
\author[2]{Yifan Zhou\thanks{zyfzhouyifan@outlook.com}}

\affil[1]{Institute of Software, Chinese Academy of Sciences}
\affil[2]{State Key Laboratory of Novel Software Technology, Nanjing University, Nanjing 210023, China}
\affil[3]{Hefei National Laboratory, Hefei 230088, China}

\date{}

\usepackage{subfiles}
\begin{document}

\maketitle

\begin{abstract}
The interactive compression problem asks whether a two-party
communication protocol can be simulated using communication
close to its information cost. This problem is closely related
to the direct sum problem in communication complexity, which
asks how the communication complexity of computing $k$
independent instances of a function compares to that of
computing a single instance. For a protocol with the communication cost $C$ and the information cost $I$, Barak, Braverman, Chen, and Rao~\cite{BBCR13} gave a compression protocol with communication cost $\widetilde{O}(\sqrt{CI})$. Braverman~\cite{Bra15} later obtained a compression bound of $2^{O(I)}$.

In this paper, we give a compression protocol with error at most $\varepsilon$ and communication cost
\[
  O\!\left(\frac{1+I\log\!\left(2+\frac{C}{1+I}\right)}
  {\varepsilon}\right).
\]
As an application, we obtain an almost tight direct sum
theorem for randomized communication complexity. If the randomized communication complexity of $f$ is $C$, then computing $k$ independent instances requires at least $\Omega(k\cdot C/\log k )$ communication for sufficiently large $k$.
Using a construction of Rao and Sinha~\cite{RS18}, we
further show that our compression bound for constant error
and our direct sum bound are tight up to a factor $\log\log k$.
\end{abstract}

\newpage
{\small\tableofcontents}
\newpage

% ============================================================================
% Main Sections
% ============================================================================
% !TEX root = ../main.tex
\section{Introduction}
\label{sec:intro}

A central question in communication complexity is whether interactive protocols can be compressed to their information cost~\cite{CSWY01,BBCR13,BR14,Bra15}. Consider Yao's two-party interactive communication model~\cite{Yao79}: Alice and Bob receive inputs $(X, Y)$ drawn from a known joint distribution $\mu$ over finite sets $\mathcal{X} \times \mathcal{Y}$. In an original randomized protocol $\Pi$, Alice holds a private random tape $R_A$, Bob holds a private random tape $R_B$, and both parties share a public random tape $Z$, where $R_A, R_B, Z$ are mutually independent and independent of $(X, Y)$. Write $T$ for the communication transcript generated by $\Pi$ and $C = \CC(\Pi)$ for its worst-case bit length. The \emph{information cost} of $\Pi$ under $\mu$, introduced by Barak, Braverman, Chen, and Rao~\cite{BBCR13}, is
\[
  I = \IC_\mu(\Pi) := I(X; T \mid Y, Z) + I(Y; T \mid X, Z),
\]
measuring the expected amount of information that $T$ reveals to Alice about $Y$ and to Bob about $X$, conditioned on each party's own input and the public tape $Z$.

The interactive compression problem asks for a public-coin simulator $\Pi'$ (with unrestricted local computation, private randomness $R_A', R_B'$ and fresh public randomness $Z'$ independent of $(X, Y, R_A', R_B')$) that produces local transcript estimates $T_A'$ on Alice's side and $T_B'$ on Bob's side satisfying
\[
  \TV\big((X, Y, T_A', T_B'),\ (X, Y, T, T)\big) \le \varepsilon,
\]
using as few bits of communication as possible in terms of $I$ and $C$, where $\TV(\cdot,\cdot)$ is the total variation distance. 

For general input distribution $\mu$, Barak, Braverman, Chen, and Rao~\cite{BBCR13} gave a simulator with communication $\widetilde{O}_\varepsilon(\sqrt{CI})$. Later, Braverman~\cite{Bra15} gave a prior-free protocol of cost $2^{O_\varepsilon(I)}$ independent of $C$. For a product input distribution, more progress has been made when the input distribution $\mu$ is product~\cite{BBCR13}. 
A longstanding open problem in communication complexity is whether the compression $\widetilde{O}_\varepsilon(\sqrt{CI})$ can be improved~\cite{Bra14,Wei15}.

\subsection{Main Results}
\label{sec:main-results}

We resolve this question in the affirmative, showing that the $O_\varepsilon\big((1 + I)\log(2 + C/(1 + I))\big)$ compression bound holds for \emph{every} finite joint input distribution $\mu$.

\begin{theorem}[Main Compression Theorem]
  \label{thm:main}
  Let $\mu$ be a probability distribution on a finite product $\mathcal{X} \times \mathcal{Y}$, and let $\Pi$ be a two-party randomized protocol with public random tape $Z$, transcript $T$, worst-case communication cost $C = \CC(\Pi)$, and internal information cost $I = \IC_\mu(\Pi)$ under $\mu$. For every $\varepsilon \in (0, 1/2)$, there exists a public-coin simulator $\Pi'$ with local outputs $T_A, T_B$ satisfying
  \begin{equation}
    \label{eq:intro-sim-error}
    \TV\big((X, Y, Z, T_A, T_B),\ (X, Y, Z, T, T)\big) \le \varepsilon
  \end{equation}
  whose worst-case communication cost is
  \begin{equation}
    \label{eq:intro-explicit-cc}
    O\!\left(\min\!\left\{C,\ \frac{1 + I \log\!\big(2 + \frac{C}{1 + I}\big)}{\varepsilon}\right\}\right).
  \end{equation}
  % In particular, at any fixed $\varepsilon \in (0, 1/2)$, the worst-case communication cost is
  % \begin{equation}
  %   \label{eq:intro-fixed-eps}
  %   O_\varepsilon\!\Big(\min\big\{C,\ (1 + I) \log\big(2 + \tfrac{C}{1 + I}\big)\big\}\Big).
  % \end{equation}
\end{theorem}

A primary application of the compression algorithms for interactive communication protocols is settling the direct sum problem in communication complexity. A direct sum theorem asserts a lower bound on the communication complexity of solving $k$ copies of a problem, in terms of the cost of a single copy. Let $f^k$ denote the problem of computing $k$ independent instances of the function $f$. Let $\DCC^\mu_{\varepsilon}(f)$ be the communication complexity of computing $f$ with error at most $\varepsilon$, when the input is drawn from the distribution $\mu$. Let $D_{\varepsilon}^{\mu,k}(f)$ be the randomized communication complexity of computing $f^k$ under $\mu^k$ such that each instance errs with probability at most $\varepsilon$.

\filbreak
\begin{theorem}[Direct Sum theorem, informal]
  \label{thm:intro-direct-sum}
  For any fixed $0<\varepsilon<\rho<1/2$, any two-party
function $f$ and input distribution $\mu$ with sufficiently
large $\DCC^\mu_\rho(f)$, and any integer $k\ge 2$, we have
\[
  D_\varepsilon^{\mu,k}(f)
  \ge \Omega\left(\frac{k}{\log k}
  \cdot \DCC^\mu_\rho(f)\right).
\]
  % \begin{enumerate}[label=\textnormal{(\roman*)}]
  %   \item \emph{(Distributional direct sum)} For every probability distribution $\mu$ supported on $\mathcal{P}$,
  %   \[
  %     \DCC^{\mu^k}_\varepsilon(f^k)
  %     \ge \frac{k}{A \log(2 + k)} \Big(\delta \cdot \DCC^\mu_{\varepsilon + \delta}(f) - A\Big).
  %   \]
  %   \item \emph{(Randomized direct sum)} Consequently,
  %   \[
  %     \RCC_\varepsilon(f^k)
  %     \ge \frac{k}{A \log(2 + k)} \Big(\delta \cdot \RCC_{\varepsilon + \delta}(f) - A\Big).
  %   \]
  %   In particular, whenever $\RCC_{5/12}(f) \ge 24 A$ (equivalently, up to a constant factor, whenever $\RCC(f)$ is larger than a universal constant),
  %   \[
  %     \RCC(f^k) = \Omega\!\left(\frac{k}{\log(2 + k)} \cdot \RCC(f)\right).
  %   \]
  % \end{enumerate}
\end{theorem}

By slightly modifying the construction of Rao and Sinha~\cite{RS18}, we show that the factor $k/\log k$ in \cref{thm:intro-direct-sum} is tight up to a factor of $O(\log\log k)$ (\cref{thm:obstruction}).

\begin{theorem}[Optimality of direct sum, informal]
    \label{thm:intro-direct-sum-tightness}
    For any fixed $0<\varepsilon<\rho<1/2$ and all sufficiently large integers $k$, there exist a two-argument function $f$ and an input distribution $\mu$ such that 
    \[D_{\varepsilon}^{\mu,k}(f)\leq O_\varepsilon\left(\frac{k\log\log k}{\log k}\cdot\DCC^{\mu}_{\rho}(f)\right).\]
\end{theorem}

% When $\Pi$ also computes private local outputs $(O_A, O_B)$ at the end of the interaction, Alice and Bob can locally resample conditionally consistent private tapes from $(T_A, T_B)$ with zero additional communication (\cref{lem:output-resampling}), preserving~\eqref{eq:intro-sim-error} on the joint input--output distribution. Moreover, if the original protocol $\Pi$ only has a bound $\overline{C} = \overline{\CC}_\mu(\Pi) > 0$ on its \emph{expected} communication length under $\mu$, truncating $\Pi$ after $\lceil 2\overline{C}/\varepsilon \rceil$ bits cannot increase its internal information cost (by data processing) and adds at most $\varepsilon/2$ to the error, immediately yielding the following consequence.

% \begin{corollary}[Compression of Expected-Length Protocols]
%   \label{cor:expected-len}
%   Let $\Pi$ be a randomized protocol on $(X, Y) \sim \mu$ with expected communication cost $\overline{C} = \overline{\CC}_\mu(\Pi) > 0$ and internal information cost $I = \IC_\mu(\Pi)$. For every $\varepsilon \in (0, 1/2)$, $\Pi$ can be simulated within total variation error $\varepsilon$ in the sense of~\eqref{eq:intro-sim-error} by a public-coin protocol of worst-case communication cost
%   \[
%     O\!\left(\frac{1 + I \log(2 + \overline{C}/\varepsilon)}{\varepsilon}\right).
%   \]
% \end{corollary}

\subsection{Related work}

Information-theoretic methods were systematically brought into communication complexity by Chakrabarti, Shi, Wirth, and Yao~\cite{CSWY01}, who introduced the notion of \emph{informational complexity} for the simultaneous message passing model (later termed external information cost), building on earlier mutual information lower bounds~\cite{KN97}. Since then, information theory has become a central tool for proving communication lower bounds and revisiting classical results. A landmark achievement is the work of Bar-Yossef, Jayram, Kumar, and Sivakumar~\cite{BYJKS04}, who introduced the information statistics framework and gave a clean information-theoretic proof of the optimal $\Omega(n)$ lower bound on the randomized communication complexity of set disjointness~\cite{KS92,Raz92}, drawing inspiration from Raz's proof of the parallel repetition theorem~\cite{Raz98}. Later, Barak, Braverman, Chen and Rao~\cite{BBCR13} further generalized this measure to interactive communication and defined \emph{(internal) information cost} for general interactive protocols. Information complexity captures the amortized communication complexity of a task---the per-copy communication required to compute many independent instances simultaneously---as formalized by Braverman and Rao~\cite{BR14}, who proved that internal information complexity equals amortized distributional communication complexity, extending Shannon's noiseless coding theorem~\cite{Sha48} to interactive communication (see also~\cite{Bra15,Bra17}). Moreover, information complexity enjoys key structural properties that standard communication complexity lacks, most notably additivity (or superadditivity) across independent coordinates via chain rules and coordinate embedding~\cite{CSWY01,BYJKS04,BBCR13,BR14}.

Consequently, proving a direct sum theorem reduces directly to designing interactive compression algorithms that simulate any protocol $\Pi$ using communication close to its information cost $I$. This connection has motivated an extensive body of work on protocol compression across various regimes:

\begin{itemize}[leftmargin=1.5em, itemsep=3pt, topsep=2pt]
  \item \emph{One-way and bounded-round protocols.} In the one-way setting, Harsha, Jain, McAllester, and Radhakrishnan~\cite{HJMR10} achieved near-optimal message compression of $O(I + \log(1/\varepsilon) + O(1))$ bits via rejection sampling, extending earlier one-round compression results of Jain, Radhakrishnan, and Sen~\cite{JRS03compression}. For $r$-round protocols, Barak, Braverman, Chen, and Rao~\cite{BBCR13} gave a round-by-round compression protocol of cost $O_\varepsilon\big(I + r \log(I/r + 2)\big)$ (see also~\cite{BR14} for exact compression in $O(I + r)$ expected communication when $r$ is bounded). This automatically implies a direct sum theorem for bounded-round communication complexity.

  \item \emph{Unbounded-round compression under general and product distributions.} For general (non-product) distributions without round bounds, Braverman~\cite{Bra15} gave a prior-free simulator of cost $2^{O_\varepsilon(I)}$ independent of $C$. Barak, Braverman, Chen, and Rao~\cite{BBCR13} obtained a simulator of cost $\widetilde{O}_\varepsilon(\sqrt{CI})$. This gives a direct sum result: computing $k$ instances of $f$ requires at least $\sqrt{k}$  times of the communication for one instance, i.e., $D_{\varepsilon}^{\mu,k}(f)\geq \Omega(\sqrt{k}\cdot\DCC_{\varepsilon}^{\mu}(f))$. When $\mu$ is a product distribution, Barak et al.~\cite{BBCR13} achieved $O_\varepsilon(I \log(2 + C/I))$ communication (and Braverman, Garg, Pankratov, and Weinstein~\cite{BGPW13} obtained $O(I \log C)$ expected communication for zero-error simulation), which was subsequently improved by Kol~\cite{Kol16} and Sherstov~\cite{She16}.

  \item \emph{Separations and negative results for tight direct sums.} Subsequent breakthroughs by Ganor, Kol, and Raz~\cite{GKR14,GKR16} (simplified by Rao and Sinha~\cite{RS18}) established an exponential separation between internal information and communication complexity, exhibiting Boolean functions with $I = O(t)$ that require $2^{\Omega(t)}$ bits of communication and thereby ruling out compression bounds of the form $\poly(I)$ alone, and tight direct sum theorem for general functions as well. Because the low-information protocols in all known separations have communication length $C$ at least doubly exponential in $I$, Braverman, Ganor, Kol, and Raz~\cite{BGKR18} posed the question of whether polylogarithmic---or even single-logarithmic---dependence on $C$ is achievable for arbitrary joint distributions.
\end{itemize}

\subsection{Technical Overview}
\label{sec:overview}

\paragraph{The G-Sampler and the Locator}

Fix the public tape and a supported transcript prefix. The speaker knows the true distribution $p$ of the next bit. The receiver's own input and the same public history give a prediction $q$ for that bit. Summing $D(p\Vert q)$ along the original protocol and averaging over inputs, public tape, and transcript gives the internal information cost $I$. Our aim is to sample a whole interval at once when the predictions are accurate and to locate the first slot that needs further communication. We work first in the equality oracle model, where sending a bit and testing two locally held strings for equality each cost one operation.

Suppose Alice and Bob hold distributions $A$ and $B$ on a finite alphabet. The $\GSampler$ lets them output a common symbol $W$ with law
\[
  \Pr[W=w]=\sqrt{A(w)B(w)},\qquad
  \Pr[W=\bot]=1-\sum_w\sqrt{A(w)B(w)}.
\]
One party selects a candidate from a public stream of proposals. The other checks it against a randomly rescaled threshold. Randomizing which party selects the candidate gives precisely the geometric mean above, at $O(1)$ expected ideal cost for any alphabet size (\cref{thm:g-sampler}).

Now consider $b$ such trials, each depending on the preceding symbols. For a complete sequence, the product of the stepwise geometric means is the geometric mean of the parties' two local path probabilities. A single $\GSampler$ call on whole paths therefore returns each complete sequence with its correct probability. If that call fails, $\Locator$ samples the emitted prefix and the position of the first failure, conditional on a failure having occurred. If $\pi$ is the probability of halting anywhere in the interval, the expected ideal cost is $O(1+\pi\log(2+b))$ (\cref{thm:locator}). This is where the length of the interval first enters the bound.

The $\GSampler$ resembles the Braverman-Rao protocol~\cite{BR14}, which is also a basic component of many previous compression algorithms. In a Braverman-Rao protocol, Alice and Bob are supposed to jointly sample Alice's distribution $A$, and the expected communication cost is $D(A \Vert B)+O(\sqrt{D(A \Vert B)}+1)+2\log1/\varepsilon$. Suppose Alice is a sender and Bob is a receiver; the Braverman-Rao protocol gives the desired sample. Thus, the geometric-mean sampler is less accurate than Braverman-Rao protocol, which may introduce errors. However, it is much more efficient. We use the geometric-mean sampler as the basic component of our simulation algorithm and show that the error it introduces can be detected and corrected by iteratively adapting modified geometric-mean samplers. Moreover, we show that the number of iterations can be bounded and thus the overall communication is upper bounded in terms of information complexity. 
\paragraph{Sampling Algorithm Based on G-Sampler and the Locator}

Without loss of generality, we may assume that all possible transcripts are of length $C$; each message contains only one bit, and Alice and Bob send messages alternatively. Alice speaks first.
% For each of the $C$ bits, Alice and Bob each send one bit, with Alice
% going first. The original speaker sends the bit and the other party sends $0$.
% This gives a protocol of length $2C$ in which Alice and Bob take turns
% sending one bit. Our goal is to simulate the original protocol by sampling
% a transcript from its distribution.

To describe the recursion, we define a sequence of distributions $K_a$ over $\{0,1\}$ for each
$a\in\{1,2,4,\ldots\}$. Given the inputs $X,Y$ and a prefix $h$, $K_1$ is the
distribution of the next bit in the original protocol. For $a>1$, $K_a$ is distributed over $\{0,1,\bot\}$, which will be specified later.

We use $P_{K_a}$ to denote the distribution obtained by sampling from $K_a$
at each slot of an interval. Suppose the interval consists of the $b$ slots
following $h$. We may sample all $b$ bits successfully, or we may sample
a prefix and then fail at some slot $\tau$ of the interval. In these two
cases, we have
\begin{align*}
  P_{K_a}(w_1,\ldots,w_b)
    &= \prod_{i=1}^b K_a(w_i\mid h\circ w_{<i}),\\
  P_{K_a}(w_{<\tau},\bot_\tau)
    &= \left(\prod_{i=1}^{\tau-1} K_a(w_i\mid h\circ w_{<i})\right)
       K_a(\bot\mid h\circ w_{<\tau}),
\end{align*}
where $\bot$ denotes failure. We use the same notation for $P_{R_a}$,
$P_{R_0}$ and $P_{R_{2a}}$ below.

It is difficult to sample directly from $K_a$, even for $a=1$.
So for each $a$, we construct an intermediate distribution $R_a$ over $\{0,1,\bot\}$.
Like $K_a$, $R_a$ is defined for a single slot, and sampling from $R_a$ may
fail. We make sure that at each slot,
\[
  R_a(0)\le K_a(0), \qquad R_a(1)\le K_a(1)\qquad\text{and}\qquad R_a(\bot)=1-R_a(0)-R_a(1).
\]
Thus, if we sample from $P_{R_a}$ and fail at some slot, we can try to
repair that slot. We split the probability of failure at this slot into
three parts. We assign $K_a(0)-R_a(0)$ to $0$ and $K_a(1)-R_a(1)$ to $1$,
and leave the remaining probability for failure.
If the repair succeeds, we repeat this procedure on the rest of the interval
until we sample the whole interval or a repair fails. In
\cref{thm:sample-interval}, we prove by induction that this gives $P_{K_a}$.

We define
\[
  R_a(w)=G_w H_{2a}(w)\left(\frac{p_w}{q_w}\right)^{a/2}
  \quad\text{for }p_wq_w>0,
\]
and set $R_a(w)=0$ otherwise. Here $G_w=\sqrt{p_wq_w}$ is the probability
that the $\GSampler$ outputs $w$ at this slot.
We choose the factor $H_{2a}(w)$ so that both
$K_a(0)-R_a(0)$ and $K_a(1)-R_a(1)$ are nonnegative. If we drop
$H_{2a}(w)$, the expression becomes
\[
  G_w\left(\frac{p_w}{q_w}\right)^{a/2}
  =\frac{p_w^{(a+1)/2}}{q_w^{(a-1)/2}}.
\]
When $a=1$, this is exactly $p_w$, the probability we want.

It is still difficult to sample directly from $R_a$. So for each $R_a$,
we construct two auxiliary distributions $R_0$ and $R_{2a}$ such that at
each slot,
\[
  \sqrt{R_0(w)R_{2a}(w)}=R_a(w).
\]
Intuitively, $R_a$ lies between $R_0$ and $R_{2a}$. By giving $P_{R_0}$
and $P_{R_{2a}}$ suitable weights and using rejection sampling, we can
sample from $P_{R_a}$, as we show in \cref{sec:sample-ra}.

Moreover, we set
\[K_{2a}=R_{2a}.\]
Hence, to sample from $P_{R_{2a}}$, we simply divide the interval
into two halves and recursively sample from $P_{K_{2a}}$ on the left half.
If we successfully sample the left half, we do the same on the right half
using the prefix we just sampled.

For $R_0$, we have $R_0(w)=G_w H_{2a}(w)$. For each $w$, Alice and Bob
each have a distribution on an auxiliary alphabet. We choose these two
distributions so that the geometric means of their corresponding
probabilities sum to $H_{2a}(w)$. Alice combines her distribution for
$H_{2a}(w)$ with the one she uses for the $\GSampler$, and Bob does the
same. They treat the bit $w$ and the auxiliary symbol as a single symbol.
We then run the $\Locator$ and keep only the bits $w$. Since the
communication cost of the $\Locator$ does not depend on the alphabet size,
the same communication bound applies to sampling from $P_{R_0}$.

\begin{figure}[H]
  \centering
  \includegraphics[width=.54\linewidth]{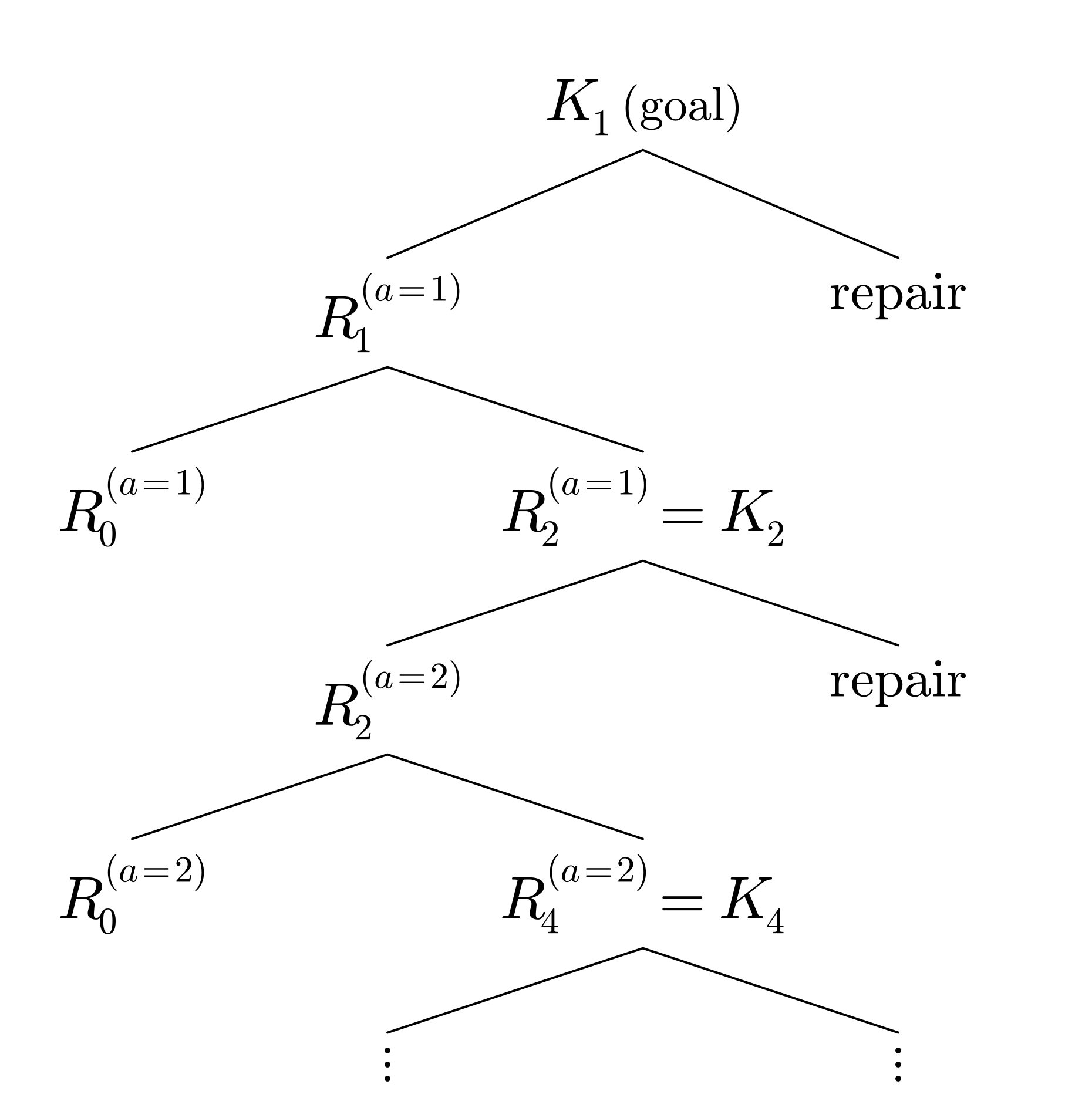}
  \caption{The structure of the recursion.}
  \label{fig:overview-interval-sampling}
\end{figure}

We now consider the communication cost of the recursion. We only make
recursive calls when we sample from $P_{R_{2a}}$. As we give $P_{R_{2a}}$
less weight, the probability of choosing it in each trial decreases faster
than the expected number of trials increases. Also, for $a\ge 2$, each
repair fails with probability at least some positive constant. So we can
choose the weight small enough that each call with $a\ge 2$ makes at most
$1/2$ recursive calls in expectation, counting both halves and all retries.
If we start with one call at $a=2$ and sum over all levels, the expected
total number of calls is at most
\[
  1+\frac12+\frac14+\frac18+\cdots=2.
\]
The communication bound for each call also has a factor of $a$. Since $a$
doubles at each level, we choose the weight small enough to account for
this factor as well.

Suppose we sample once from $P_{K_a}$ on an interval of length $b$.
If $R_a$ fails at a slot, repairing that slot costs
$O\!\left(1+\log a+\log\frac{1}{1-R_a(0)-R_a(1)}\right)$ expected bits
by \cref{cor:single-slot-weights}. Let $W$ be the expected number of repairs
in this call, excluding recursive calls. Averaging over the possible
repair positions and applying Jensen's inequality gives a total expected
repair cost of $O(1+W(\log a+\log(2+b)))$. In the proof of
\cref{thm:sample-interval}, we add the cost of sampling from $P_{R_a}$,
including all recursive calls. This gives an expected ideal cost of
$O(a(1+W\log(2+b)))$ for one sample from $P_{K_a}$.

When $a=1$, the probability of needing a repair at each slot is
$O(D(p\Vert q))$. Since the expected sum of $D(p\Vert q)$ over all $2C$
slots is $I$, we expect $O(I)$ repairs in total at $a=1$. We divide the
$2C$ slots into intervals of length $b=\lceil 2C/(1+I)\rceil$, allowing
the last interval to be shorter, and sample from $P_{K_1}$ on each interval
in order. Since $\lceil 2C/b\rceil\le 2+I$, summing over the intervals
gives an expected ideal cost of
\[
  O\!\left(\left\lceil\frac{2C}{b}\right\rceil+I\log(2+b)\right)
  =O\!\left(1+I\log\!\left(2+\frac{C}{1+I}\right)\right).
\]
In \cref{sec:worst-case}, we stop the simulation if its cost exceeds
$2/\varepsilon$ times the above bound and use public randomness to simulate
the equality tests. Each step adds at most $\varepsilon/2$ to the error.
Since we can also run the original protocol using $C$ bits, the worst-case
communication cost for error at most $\varepsilon$ is
\[
  O\!\left(\min\!\left\{C,\,
  \frac{1+I\log\!\left(2+\frac{C}{1+I}\right)}{\varepsilon}
  \right\}\right).
\]

\paragraph{Acknowledgment:}
This work is supported by the National Natural Science Foundation of China (Grant Nos. 62332009 and 12347104), the Quantum Science and Technology—National Science and Technology Major Project (Grant No. 2021ZD0302901), the NSFC/RGC Joint Research Scheme (Grant No. 12461160276), the Natural Science Foundation of Jiangsu Province (No. BK20243060), the Fundamental and Interdisciplinary Disciplines Breakthrough Plan of the Ministry of Education of China (No. JYB2025XDXM118), the "111 Center"(No. B26023), and the Fundamental Research Funds for the Central Universities (Grant no. 2026300376).

\paragraph{AI disclosure}
This work grew out of sustained interactions with GPT-5.6, GPT-6 Astra, and GPT-6.2 Astra. Our early efforts with GPT-5.6 and GPT-6 Astra did not improve the compression bound of~\cite{BBCR13}. When GPT-6.2 Astra became available, we asked it to improve Sherstov’s compression bound for product input distributions~\cite{She16}. The model derived a simulation with communication cost \(O((I+1)/\varepsilon)\), where \(I\) is the internal information cost of the original protocol and \(\varepsilon\) is the simulation error. This removed the logarithmic factor in Sherstov’s bound. We are preparing a separate manuscript on the product-distribution result.

We then asked GPT-6.2 Astra to extend the result to arbitrary input distributions. The model obtained an intermediate bound with dependence $O(1+I\log^2(1+C/(I+1)))$, where \(C\) is the communication cost of the original protocol. Despite repeated attempts, we could not reduce the logarithmic exponent at that stage.

We next considered formulating the bound in terms of external information cost. This led to a bound with a single logarithmic factor. We then asked GPT-6.2 Astra to achieve the same rate in terms of internal information cost, which led to the main compression theorem of this paper.
\paragraph{Organization of the Paper.}
\Cref{sec:overview} provides a technical overview of our compression protocol. \Cref{sec:prelim} reviews notation, information-theoretic preliminaries, and the equality oracle model. \Cref{sec:g-sampler,sec:locator,sec:sample-interval,sec:sample-ra,sec:exact-simulator} construct and analyze our exact simulator $\ExactSim$ in the equality oracle model. \Cref{sec:worst-case} compiles $\ExactSim$ into a worst-case public-coin protocol, proving \cref{thm:main}. \Cref{sec:direct-sum} proves the direct sum theorem (\cref{thm:direct-sum}). \Cref{sec:lower-bound} gives a lower bound for compression (\cref{cor:compression-lower-bound}) and shows that the direct sum bound is tight up to a factor of $O(\log\log k)$ (\cref{thm:obstruction}).
%\input{sections/overview}
% !TEX root = ../main.tex
\section{Preliminaries}
\label{sec:prelim}

\subsection{Fundamentals of Information Theory}
\label{sec:prelim-info}

Throughout the paper, $\log$ denotes the base-two logarithm and $\ln$ denotes the natural logarithm.

Let $X, Y, Z$ be discrete random variables over finite alphabets.

\begin{definition}[Entropy and Mutual Information]
  \label{def:entropy-mi}
  The entropy of $X$, conditional entropy of $X$ given $Y$, and conditional mutual information between $X$ and $Y$ given $Z$ are defined by
  \begin{align*}
    &H(X) = -\sum_{x} \Pr(X = x) \log \Pr(X = x), \\
    &H(X \mid Y) = \E_{y \sim Y}\big[H(X \mid Y = y)\big], \\
    &I(X; Y \mid Z) = H(X \mid Z) - H(X \mid Y, Z) = H(Y \mid Z) - H(Y \mid X, Z) \ge 0.
  \end{align*}
  For $X^k = (X_1, \dots, X_k)$, the chain rule gives $I(X^k; Y \mid Z) = \sum_{i=1}^k I(X_i; Y \mid Z, X_{<i})$, where $X_{<i} = (X_1, \dots, X_{i-1})$.
\end{definition}

\begin{definition}[KL Divergence]
  \label{def:kl}
  For probability distributions $P, Q$ on a finite set $\Omega$, the KL divergence of 
  $P$ with respect to $Q$ is
  \[
    D(P \Vert Q) = \sum_{w \in \supp(P)} P(w) \log \frac{P(w)}{Q(w)},
  \]
  with $D(P \Vert Q) = +\infty$ if $\supp(P) \not\subseteq \supp(Q)$.
\end{definition}

\begin{definition}[Total Variation and Hellinger Deficit]
  \label{def:tv-hellinger}
  For probability distributions $P, Q$ on a finite set $\Omega$, define their \emph{total variation distance}, \emph{geometric-mean subdistribution}, \emph{Hellinger affinity}, and \emph{Hellinger deficit} as follows.
  \begin{itemize}
      \item Total variation distance:
      \[\TV(P, Q) = \frac{1}{2} \sum_{w \in \Omega} |P(w) - Q(w)| = \sup_{E \subseteq \Omega} |P(E) - Q(E)| = \inf_{(U,V)} \Pr[U \neq V],\] 
      where the infimum ranges over all couplings $(U, V)$ with $U \sim P$ and $V \sim Q$.
      \item Geometric-mean subdistribution: $G(w) = \sqrt{P(w)Q(w)}$.
      \item Hellinger affinity: $r(P, Q) = \sum_{w \in \Omega} G(w).$
      \item Hellinger deficit: $F(P, Q) = 1 - r(P, Q) = \frac{1}{2} \sum_{w \in \Omega} \big(\sqrt{P(w)} - \sqrt{Q(w)}\big)^2$
  \end{itemize}
  \end{definition}

\begin{fact}[Divergence and Distance Inequalities]
  \label{lem:hellinger-kl}
  For any probability distributions $P, Q$ on $\Omega$ with $F = F(P, Q)$:
  \begin{enumerate}[label=\textnormal{(\roman*)}]
    \item $\TV(P, Q)^2 \le \frac{\ln 2}{2}\, D(P \Vert Q)$ and $\TV(P, Q)^2 \le 2F$.
    \item $F \le 1 - 2^{-D(P \Vert Q)/2} \le \frac{\ln 2}{2}\, D(P \Vert Q)$.
    \item For every $E \subseteq \Omega$, $Q(E) \le 2P(E) + 4F \le 2P(E) + (2\ln 2)\, D(P \Vert Q)$.
  \end{enumerate}
\end{fact}
\begin{proof}
  The first bound in (i) follows from Pinsker's inequality with divergence measured in bits.
  For the second bound, Cauchy--Schwarz gives
  \begin{align*}
    \TV(P, Q)^2
    &\le \frac{1}{4}\sum_w \big(\sqrt{P(w)} - \sqrt{Q(w)}\big)^2
                       \sum_w \big(\sqrt{P(w)} + \sqrt{Q(w)}\big)^2 \\
    &= F(2 - F) \le 2F.
  \end{align*}
  
  For (ii), we may assume without loss of generality that \(D(P\Vert Q)<\infty\), as otherwise (ii) is trivial. By Jensen's inequality, $1 - F = \E_{w \sim P}[\exp(-\frac{1}{2}\ln(P(w)/Q(w)))] \ge 2^{-D(P \Vert Q)/2} \ge 1 - \frac{\ln 2}{2} D(P \Vert Q)$. 
  
  For (iii), coarsening $\Omega$ to $\{E, \Omega \setminus E\}$ gives $\frac{1}{2}(\sqrt{Q(E)} - \sqrt{P(E)})^2 \le F$ by Cauchy--Schwarz, so $Q(E) \le 2P(E) + 2(\sqrt{Q(E)} - \sqrt{P(E)})^2 \le 2P(E) + 4F$.
\end{proof}

\subsection{Communication Model}
\label{sec:prelim-cc}

We use Yao's two-party interactive model~\cite{Yao79} (see also~\cite{KN97,RY20}). Let $\mathcal{X}, \mathcal{Y}$ be finite input sets.

\begin{definition}[Interactive Protocols]
  \label{def:protocol}
  A two-party randomized protocol $\Pi$ specifies independent random tapes $(R_A, R_B, Z)$—Alice's private tape $R_A$, Bob's private tape $R_B$, and a shared public tape $Z$—independent of inputs $(X, Y) \in \mathcal{X} \times \mathcal{Y}$. For each $Z = z$, $\Pi$ defines a binary protocol tree in which each internal history $h \in \{0,1\}^*$ is owned by Alice (next bit determined by $(X, z, R_A, h)$) or by Bob (next bit determined by $(Y, z, R_B, h)$), terminating at a leaf transcript $T \in \{0,1\}^*$ with optional local outputs $O_A(X, z, R_A, T)$ and $O_B(Y, z, R_B, T)$. Its worst-case and $\mu$-expected communication costs are
  \[
    \CC(\Pi) = \max_{x, y, z, r_A, r_B} |T|, \qquad
    \overline{\CC}_\mu(\Pi) = \E_{(X, Y) \sim \mu,\, Z, R_A, R_B}\big[|T|\big].
  \]
  A protocol $\Pi$ is \emph{deterministic} if $(R_A, R_B, Z)$ are trivial, \emph{private-coin} if $Z$ is trivial, and \emph{public-coin} if $(R_A, R_B)$ are trivial.
\end{definition}

\begin{definition}[Communication Complexity and $k$-Fold Tasks]
  \label{def:cc-measures}
  Let $\mathcal{P} \subseteq \mathcal{X} \times \mathcal{Y}$ be a domain and $f : \mathcal{P} \to \mathcal{O}$ a function into a finite set $\mathcal{O}$. A protocol $\Pi$ computes $f$ with worst-case error $\varepsilon \in [0, 1)$ if $\Pr[O_A = O_B = f(x, y)] \ge 1 - \varepsilon$ for all $(x, y) \in \mathcal{P}$.
  \begin{enumerate}[label=\textnormal{(\roman*)}]
    \item The \emph{randomized communication complexity} $\RCC_\varepsilon(f)$ is the minimum $\CC(\Pi)$ over public-coin protocols $\Pi$ computing $f$ with worst-case error at most $\varepsilon$; we write $\RCC(f) = \RCC_{1/3}(f)$.
    \item For a distribution $\mu$ supported on $\mathcal{P}$, the \emph{distributional communication complexity} $\DCC^\mu_\varepsilon(f)$ is the minimum $\CC(\Pi)$ over deterministic protocols $\Pi$ with $\Pr_{(X,Y)\sim\mu}[O_A = O_B = f(X, Y)] \ge 1 - 
    \varepsilon$.
%    \item For a distribution $\mu$ supported on $\mathcal{P}$, $C>0$ $\suc{\mu,f,C}$ is the maximum success probability of a public-coin protocol with communication cost $C$ in computing $f$ under input distribution $\mu$. 
    \item For $k \ge 1$, the $k$-fold task $f^k : \mathcal{P}^k \to \mathcal{O}^k$ is given by $f^k(x^k, y^k) = (f(x_1, y_1), \dots, f(x_k, y_k))$.
    Let $D_{\varepsilon}^{\mu,k}(f)$ be the minimum $\CC(\Pi)$ over randomized protocols $\Pi$ whose output vectors $O_A, O_B \in \mathcal{O}^k$ satisfy
    \[
      \Pr[O_{A,i} = O_{B,i} = f(X_i,Y_i)] \ge 1-\varepsilon
      \qquad \text{for every } i \in [k],
    \]
    where the probability is over $(X^k,Y^k) \sim \mu^k$ and the protocol's random tapes.
  \end{enumerate}
\end{definition}

Throughout this paper, our communication model allows unrestricted shared public randomness and local computation; when measuring internal information cost below, private and public randomness are kept distinct~\cite{BBCR13,Bra15}.

\subsection{Information Cost and Protocol Simulation}
\label{sec:prelim-ic}

\begin{definition}[Information Cost and Information Complexity~\cite{CSWY01,BYJKS04,BBCR13,Bra15}]
  \label{def:ic}
  For a randomized protocol $\Pi$ with public tape $Z$ and transcript $T$, and a distribution $\mu$ on $\mathcal{X} \times \mathcal{Y}$, the \emph{information cost} of $\Pi$ under $\mu$ is
  \begin{equation}
    \label{eq:ic-def}
    \IC_\mu(\Pi) = I(X; T \mid Y, Z) + I(Y; T \mid X, Z),
  \end{equation}
  where $(X, Y) \sim \mu$. For $f : \mathcal{P} \to \mathcal{O}$ and a distribution $\mu$ supported on $\mathcal{P}$, let $\mathrm{err}_\mu(\Pi)$ denote the distributional error of $\Pi$ under $\mu$ and $\mathrm{err}(\Pi)$ its worst-case error on $\mathcal{P}$.
  For $\varepsilon \in [0,1)$, the \emph{distributional information complexity} and the \emph{prior-free information complexity} of $f$ are, respectively,
  \[
    \IC_\mu(f, \varepsilon) = \inf_{\Pi :\, \mathrm{err}_\mu(\Pi) \le \varepsilon} \IC_\mu(\Pi),
    \qquad
    \IC(f, \varepsilon) = \inf_{\Pi :\, \mathrm{err}(\Pi) \le \varepsilon}\, \sup_{\nu} \IC_\nu(\Pi).
  \]
  Both infima range over randomized protocols, and $\nu$ ranges over all distributions on $\mathcal{P}$.
\end{definition}

\begin{fact}[\cite{BR14}]
\label{lem:ic-props}
  For every randomized protocol $\Pi$ and input distribution $\mu$,
  \[
    \IC_\mu(\Pi) \le \CC(\Pi).
  \]
\end{fact}

\begin{fact}[Rectangle property]\label{fac:cutandpaste}
  Fix inputs $(x,y)$, a public tape $z$, and a prefix $h$ corresponding to a node in the protocol tree of $\Pi$ for $z$.
  Let $E_A(x,z,h)$ be the set of private tapes for which Alice, on input $x$, sends all her prescribed bits along the path to $h$.
  Define $E_B(y,z,h)$ analogously for Bob.
  Then $\Pi$ reaches $h$ if and only if
  \[
    (R_A,R_B)\in E_A(x,z,h)\times E_B(y,z,h).
  \]
  Suppose $\Pi$ reaches $h$ with positive probability.
  Conditional on reaching $h$, the private tapes $R_A$ and $R_B$ remain independent.
  Alice's tape has the same distribution as $R_A$ conditioned on $R_A\in E_A(x,z,h)$,
  and Bob's tape has the same distribution as $R_B$ conditioned on $R_B\in E_B(y,z,h)$.
\end{fact}
\begin{proof}
  The protocol follows the path to $h$ exactly when each speaker sends the bit specified by the path at every turn.
  Each such constraint involves only the speaker's private tape once the inputs, public tape, and path are fixed.
  Since $R_A$ and $R_B$ are independent, conditioning on both membership events
  gives the product of the two conditional distributions.
\end{proof}

\begin{definition}[Protocol Simulation~\cite{BBCR13,Bra15}]
  \label{def:simulation}
  A public-coin protocol $\Pi'$ (using fresh public randomness independent of $(X, Y, Z, R_A, R_B)$) in which Alice and Bob locally output $T_A$ and $T_B$ \emph{simulates} $\Pi$ under $\mu$ with error $\varepsilon$ if
  \begin{equation}
    \label{eq:sim-criterion}
    \TV\big((X, Y, Z, T_A, T_B),\ (X, Y, Z, T, T)\big) \le \varepsilon.
  \end{equation}
\end{definition}

By the rectangle property, any local outputs of the original protocol can be reconstructed from the simulated transcript with no additional communication or increase in simulation error.

\subsection{Scheduled Binary Slots and Local Subdistributions}
\label{sec:prelim-laws}

%把协议搞成长度恒为2C，且Alice和Bob交替发送的协议。

Assume $C = \mathrm{CC}(\Pi) > 0$. Following~\cite{BBCR13,Bra15}, 
we may assume WLOG that the protocol has a fixed length $n = 2C$ and 
that Alice and Bob strictly alternate turns (Alice speaks in odd rounds, 
and Bob in even rounds). 

Specifically, we first pad any transcript shorter than $C$ with zeros sent by Alice. 
Then, we split each round $r \in [C]$ into two bits: the active speaker sends 
their original bit, while the other player simply sends $0$. 
Since these added bits are fixed to $0$, 
this transformation is reversible when given public randomness $Z$ and does not change 
$\mathrm{IC}_\mu(\Pi)$. From now on, we treat the transcript 
$T \in \{0,1\}^n$ as this alternating sequence.

%对输入x,y和transcript h，概率大于0的3元pair是支撑集

Fix public randomness $Z = z$. We call a state $(x, y, h)$ 
where $h \in \{0,1\}^t$, $0 \le t \le 2C$ \emph{supported} if it occurs 
with positive probability, i.e., $\mu(x, y) > 0$ and 
$\Pr[T_{\le t} = h \mid X = x, Y = y, Z = z] > 0$.

By \cref{fac:cutandpaste}, at slot $t + 1$ with $t<n$, the active speaker
knows the true distribution $p$ of the next bit, while the receiver 
only has a predicted distribution $q$ based on their own input and the history $h$.
For any view with zero probability, we simply set its distribution to $(1/2, 1/2)$. 

For any supported $(x, y, h)$, we have $\supp(p) \subseteq \supp(q)$ since 
any bit the speaker can send must also have positive probability 
under the receiver's prediction. Dropping the subscripts, let 
$p = (p_0, p_1)$ and $q = (q_0, q_1)$ be these two distributions at a 
single round. On the set $S = \{w \in \{0,1\} : p_w q_w > 0\}$, defining 
$G_w = \sqrt{p_w q_w}$ allows us to 
rewrite $p$ and $q$ symmetrically as
\begin{equation}
  \label{eq:slot-tilt-form}
  p_w = G_w \left(\frac{p_w}{q_w}\right)^{1/2}, \qquad q_w = G_w \left(\frac{p_w}{q_w}\right)^{-1/2} \qquad (w \in S),
\end{equation}
with $p_w = 0$ for all $w \notin S$.

We can now define the information charge below.

\begin{definition}[Information Charge]
  \label{def:interval-charge}
  For a contiguous slot interval $J \subseteq [n]$ with a supported prefix $(x, y, h)$ 
  and public randomness $z$, let $(p_t, q_t)$ denote the owner and predictor probability 
  at slot $t \in J$. The \emph{information charge} of $J$ at $x, y, z, h$ is
  \begin{equation}
    \label{eq:interval-charge}
    j(x, y, z, h; J) = \E\left[\sum_{t \in J} D\big(p_t(\cdot \mid T_{<t}) \Vert q_t(\cdot \mid T_{<t})\big) \middle| x, y,z, h\right].
  \end{equation}
\end{definition}

We show two properties of information charge, which will help us compute the communication
complexity of our simulated protocol. First, information charge is additive. For information
charge on the interval $J$, we can split $J$ into a front one $J_1$ and a back one $J_2$, and then
the information charge on $J$ equals the information charge on $J_1$ plus the information charge
on $J_2$. Second, the information charge on the whole message interval equals the information complexity.

\begin{lemma}
  \label{lem:charge-chain}
  Fix public randomness $Z = z$ and a supported $(x, y, h)$.
  \begin{enumerate}[label=\textnormal{(\roman*)}]
    \item If $J$ is partitioned into consecutive subintervals $J_1, J_2$, then
    \begin{equation}
      \label{eq:charge-split}
      j(x, y, z, h; J) = j(x, y, z, h; J_1) + \E_{w_1 \sim P_{T_{J_1} \mid x, y, z, h}}\!\big[j(x, y, z, h \circ w_1; J_2)\big],
    \end{equation}
    where $\circ$ denotes string concatenation.
    \item $\E_{X, Y, Z}\big[j(X, Y, Z, \varnothing; [n])\big] = \IC_\mu(\Pi)$.
  \end{enumerate}
\end{lemma}
\begin{proof}
  Part (i) follows immediately from linearity of expectation. 
  For (ii), at an Alice-owned slot $t$, \cref{def:entropy-mi,def:kl} and \cref{fac:cutandpaste}
  give $\E_{X, Y, Z, T_{<t}}[D(p_x(\cdot \mid T_{<t}) \Vert q_y(\cdot \mid T_{<t}))] = I(X; T_t \mid Y, Z, T_{<t})$ 
  while $I(Y; T_t \mid X, Z, T_{<t}) = 0$, and symmetrically at a Bob-owned slot. 
  Summing over $t \in [n]$ via the mutual-information chain rule yields $\IC_\mu(\Pi)$.
\end{proof}

\subsection{The Equality Oracle Model}
\label{sec:prelim-ideal}

%这个model就是普通的通信模型，多了一个O(1) check相等的oracle
%在后面我们会看到我们怎么去掉这个oracle而不付出任何代价

We consider public-coin communication protocols with access to an equality oracle.
In \cref{sec:worst-case}, we will show that equality oracle model protocols 
can be transformed into ordinary public-coin protocols~\cite{HR24}. 

\begin{definition}[Equality Oracle Model~\cite{CLV19,PSS23,HR24}]
  \label{def:ideal-model}
  In the equality oracle model, Alice and Bob share unlimited fresh public 
  randomness and have unrestricted local computation. 
  Each of the following two operations has ideal cost $1$:
  \begin{enumerate}
    \item a single-bit transmission.
    \item an equality query with no error on finite strings $u, v \in \{0,1\}^*$ 
    computed locally by Alice and Bob, revealing $\1\{u = v\}$ to both parties.
  \end{enumerate}
\end{definition}

%借用哈希和oracle，我们创造出了一个O(log)查询一个字符串是否在另一个人手中的字符串集合的协议

\begin{lemma}[Set Membership Check]
  \label{lem:membership}
  If Alice holds a finite string $u \in \{0,1\}^*$ and 
  Bob holds a set of finite strings $S \subset \{0,1\}^*$ with $m = |S|$, 
  there is a zero-error protocol $\Pi_{check}$ in the equality oracle model of expected ideal cost 
  $O(\log(2 + m))$ showing both parties whether $u \in S$.
\end{lemma}
\begin{proof}
  Bob sends $m$ by $O(\log(2 + m))$ bits. 
  With $w = \lceil \log(m + 2) \rceil$ and a hash function chosen from 
  a universal hash family $h : \{0,1\}^* \to \{0,1\}^w$, Alice sends $h(u)$. 
  For each $v \in S$ with $h(v) = h(u)$, Bob sends $1$ and then Alice and Bob query whether $u = v$.
  If it is, halt after finding $u$; if none matches, Bob sends $0$. 
  
  Since $\sum_{v \in S \setminus \{u\}} \Pr[h(v) = h(u)] \le m 2^{-w} < 1$, 
  the expected ideal cost is $O(\log(2 + m))$.
\end{proof}

% Expected-cost exact simulation
% !TEX root = ../main.tex
\section{The Geometric-Mean Sampler}
\label{sec:g-sampler}

Consider simulating the scheduled protocol $\Pi$ across a contiguous interval $J$ of 
rounds starting from a supported state $(x, y, h)$ under fixed public randomness $z$. 
In an execution of $\Pi$, the interval transcript has conditional distribution $P$,
where $P(w) = \Pr[T_J = w \mid X = x, Y = y, Z = z, T_{<\min J} = h]$ for $w \in \{0,1\}^{|J|}$.
During simulation, however, neither party has access to $P$: Alice knows only her own 
input $x$, the shared prefix $h$, and the description of $\Pi$, so while she knows 
her true transition probabilities at her own turns, she must rely on her posterior 
predictions (\cref{sec:prelim-laws}) for the bits sent by Bob. 
Multiplying these transitions along $J$ yields Alice's local distribution 
$A(w) = \Pr[T_J = w \mid X = x, Z = z, T_{<\min J} = h]$; symmetrically, 
Bob holds only his local distribution $B(w) = \Pr[T_J = w \mid Y = y, Z = z, T_{<\min J} = h]$.

When the interval reveals little information, $A$ and $B$ are similar, but they are not the same. 
So independent local sampling cannot guarantee agreement without error, 
and naive coordination over $\{0,1\}^{|J|}$ would scale with the interval length $|J|$. 
The primitive below resolves both obstacles in the equality oracle model: 
at constant expected cost completely independent of $|\Omega|$, both parties 
output the exact same symbol $w \in \Omega$ with probability $\sqrt{A(w)B(w)}$, 
or else both observe an explicit failure flag $\bot$ with the remaining Hellinger 
deficit probability $F(A, B)$.

\begin{theorem}[Geometric-Mean Sampler]
  \label{thm:g-sampler}
  Let $\Omega$ be a nonempty finite alphabet and let $\bot \notin \Omega$ be a failure symbol. Suppose Alice holds a probability distribution $A$ on $\Omega$ and Bob holds a probability distribution $B$ on $\Omega$. There exists a public-coin protocol $\GSampler(A, B)$ in the equality oracle model after which Alice and Bob output the same random variable $W \in \Omega \cup \{\bot\}$ satisfying
  \[
    \Pr[W = w] = \sqrt{A(w)B(w)} \quad (w \in \Omega), \qquad
    \Pr[W = \bot] = 1 - \sum_{w \in \Omega} \sqrt{A(w)B(w)} = F(A, B).
  \]
  Moreover, the expected ideal cost of $\GSampler(A, B)$ is $O(1)$, bounded by an absolute constant independent of $|\Omega|$, $A$, and $B$.
\end{theorem}

In \cref{prot:g-sampler}, one party selects a public proposal using its own threshold, and the other checks it against a randomly scaled threshold. Averaging the overlap over the random scale and over which party selects the proposal gives the geometric mean.

\begin{protocol}[H]
  \caption{The Geometric-Mean Sampler $\GSampler(A, B)$}
  \label{prot:g-sampler}
  \begin{protocolio}
    \item[Common Input.] A finite alphabet $\Omega$ of size $N \ge 1$.
    \item[Private Inputs.] Alice holds a distribution $A$ on $\Omega$, and Bob holds a distribution $B$ on $\Omega$.
    \item[Common Output.] A symbol $W$ with $\Pr[W=w]=\sqrt{A(w)B(w)}$ for $w\in\Omega$ and the remaining probability on $\bot$.
  \end{protocolio}
  \begin{protocolsteps}
    \item \textbf{Public Setup.} Flip a fair public coin. On heads, interchange Alice and Bob and their distributions $A$ and $B$ in Steps~2--4. Independently draw $V$ uniformly from $(0,1)$ and set $H \gets V^{-2}$. Use fresh public randomness for a stream of independent proposals $(W_i,U_i)$ uniform on $\Omega \times (0,1)$.
    \item \textbf{Proposal Selection.} Alice finds $i_* \gets \min\{i \ge 1 : U_i \le A(W_i)\}$ and sends its block number $L \gets \lceil i_*/N \rceil$ to Bob in unary.
    \item \textbf{Candidate Filtering.} Bob forms the set $S \gets \{i \in [LN] : U_i \le H B(W_i)\}$.
    \item \textbf{Membership and Output.} Alice and Bob use \cref{lem:membership} to test $i_* \in S$. On a match, Bob learns $i_*$ from the successful equality query and both parties output $W_{i_*}$. Otherwise, both output $\bot$.
  \end{protocolsteps}
\end{protocol}

\begin{proof}
  \begin{samepage}
    We analyze the case in which Alice selects the proposal. A single pair qualifies for Alice with probability $\sum_{w \in \Omega} A(w)/N = 1/N$. By independence, the first qualifying pair is distributed as one proposal conditional on qualifying. For fixed $V = v$, a single pair has symbol $w$ and passes both thresholds with probability $N^{-1}\min\{A(w), B(w)/v^2\}$. Thus the probability of outputting $w$ is
    \[
      \frac{N^{-1}\min\{A(w), B(w)/v^2\}}{1/N} = \min\{A(w), B(w)/v^2\}.
    \]
    When Bob selects the proposal, the same computation exchanges $A$ and $B$.
    \par
  \end{samepage}

  To average over $V$ and the two cases, write $a = A(w)$ and $b = B(w)$. If $a \ge b > 0$, the first integrand changes form at $v = \sqrt{b/a}$, giving
  \[
    \int_0^1 \min\{a,b/v^2\}\,\mathrm{d}v = 2\sqrt{ab}-b,
    \qquad
    \int_0^1 \min\{b,a/v^2\}\,\mathrm{d}v = b.
  \]
  Their average is $\sqrt{ab}$. The case $b > a > 0$ is symmetric, and both integrals vanish if $ab=0$. The remaining probability is assigned to $\bot$.

  \paragraph{Expected ideal cost.}
  Each block contains an index qualifying for Alice with probability $1-(1-1/N)^N \ge 1-e^{-1}$. The blocks are independent of each other and of $H$, so $\E[L \mid H] \le (1-e^{-1})^{-1} < 2$. Let $M_k$ be the number of proposals in block $k$ that pass Bob's threshold. Since each block contains $N$ proposals, $\E[M_k \mid H] = \sum_{w \in \Omega}\min\{1,H B(w)\} \le H$. The event $L \ge k$ depends only on the preceding blocks and hence is independent of $M_k$ conditional on $H$. For the size $M$ of Bob's set, this gives
  \[
    \E[M \mid H] = \sum_{k \ge 1} \Pr[L \ge k \mid H]\,\E[M_k \mid H]
    \le H\,\E[L \mid H] \le 2H.
  \]
  By \cref{lem:membership}, the expected cost given the candidate set and index is $O(\log(2+M))$. Applying Jensen's inequality conditional on $H$ gives
  \[
    \E[\log(2+M) \mid H] \le \log(2+\E[M \mid H]) \le \log(2+2H).
  \]
  Since $H \ge 1$ and $-\ln V$ is exponential with mean one, $\E[\ln(2+2H)] \le \ln 4 + \E[\ln H] = \ln 4 + 2$. Thus the membership check costs $O(1)$ in expectation. The bound on $\E L$ gives constant expected cost for the unary message as well. The same bounds apply when Bob selects the proposal.
\end{proof}

% !TEX root = ../main.tex
\section{Locating the First Failure in Sequential Geometric-Mean Sampling}
\label{sec:locator}

We give a protocol that samples the record of a sequence of calls to $\GSampler$ from \cref{thm:g-sampler}. Each call succeeds if its output is in its input alphabet, and fails if its output is $\bot$. The process stops at the first failure. The distributions used in each call may depend on all earlier outputs. For a process with $b$ calls and halting probability $\pi_{\mathrm{halt}}$, our protocol has expected ideal cost $O(1+\pi_{\mathrm{halt}}\log(2+b))$ (\cref{thm:locator}).

\subsection{Sampling Processes and the Completion Test}

During the recursion, a step may contain several $\GSampler$ calls. We therefore allow each step to contain an ordered list of calls. Given the outputs of earlier steps, the calls in that list are independent. The original process has one call per step.

\begin{definition}[Geometric-Mean Sampling with Halting]
  \label{def:stopped-g-process}
  Let $b\ge1$. A $b$-step process $P$ has an ordered list $\mathcal{L}_i$ of $m_i\ge0$ $\GSampler$ calls at each step $i\in[b]$. Both parties know these lists. Call $\ell\in[m_i]$ has a nonempty finite alphabet $\Omega_{i,\ell}$. Given the output vectors $w_{<i}$ of earlier steps, the calls in $\mathcal{L}_i$ are independent. Alice holds $A_{i,\ell}(\cdot\mid w_{<i})$, and Bob holds $B_{i,\ell}(\cdot\mid w_{<i})$. Define
  \[
    g_{i,\ell}(u\mid w_{<i})
      =\sqrt{A_{i,\ell}(u\mid w_{<i})B_{i,\ell}(u\mid w_{<i})},
    \qquad
    a_{i,\ell}(w_{<i})=\sum_{u\in\Omega_{i,\ell}}g_{i,\ell}(u\mid w_{<i}).
  \]
  Step $i$ completes if all its calls succeed, including when $m_i=0$. Its output is the vector $w_i=(w_{i,\ell})_{\ell=1}^{m_i}$, with probability
  \[
    G_i(w_i\mid w_{<i})=\prod_{\ell=1}^{m_i}g_{i,\ell}(w_{i,\ell}\mid w_{<i}).
  \]
  The process halts at the first step containing a failed call. Its stopped record $(w_{<\tau},(\tau,\ell))$ contains the output vectors of the completed steps and the position of the first failed call in step $\tau$. Outputs from step $\tau$ are discarded. Write $P_{GH}$ for the distribution of complete and stopped records. Then
  \begin{align}
    P_{GH}(w_1,\dots,w_b)
      &=\prod_{i=1}^b G_i(w_i\mid w_{<i}), \label{eq:seq-complete}\\
    P_{GH}(w_{<\tau},(\tau,\ell))
      &=\left(\prod_{i<\tau}G_i(w_i\mid w_{<i})\right)
        \left(\prod_{r<\ell}a_{\tau,r}(w_{<\tau})\right)
        \bigl(1-a_{\tau,\ell}(w_{<\tau})\bigr). \label{eq:seq-stopped}
  \end{align}
  The total halting probability is
  \begin{equation}
    \label{eq:locator-fail-prob}
    f=\sum_{\tau,w_{<\tau},\ell}P_{GH}(w_{<\tau},(\tau,\ell)).
  \end{equation}
  When each list has one call, write $\Omega_i$, $A_i$, and $B_i$ for $\Omega_{i,1}$, $A_{i,1}$, and $B_{i,1}$. In this case, $w_i$ is a single symbol, and we write a stopped record as $(w_{<\tau},\bot_\tau)$.
\end{definition}

We use $f$ for the halting probability of the current process. For the original process, write $f_0=\pi_{\mathrm{halt}}$. When searching a list of independent calls, we use $q$ for the failure probability of the current sublist.

\paragraph{Construction overview.}
The geometric mean of two products is the product of their geometric means. This gives a test $\CompletionTest(P)$ with $O(1)$ expected ideal cost. The test returns each complete record with its probability under $P_{GH}$ and returns $\bot$ with probability $f$. After a failure, we need to sample a stopped record conditional on halting. Repeated independent runs take $1/f$ attempts in expectation when $f>0$. A binary search over the steps needs the actual outputs of the first half to define the distributions in the second half.

We first reduce the number of steps. The procedure $\WindowReduce$ takes an $n$-step process and returns a process with $\lceil n/2\rceil$ steps. Each new step is an ordered list of calls that are independent given the earlier outputs. It also returns a map for recovering a stopped record of the original process. After at most $\lceil\log_2 b\rceil$ calls to $\WindowReduce$, only one step remains. We then use $\FirstFailure$ to search its list of independent calls. We first describe this one-step case, then the reduction.

\begin{protocol}[H]
  \caption{Joint Completion Test $\CompletionTest(P_1,\dots,P_m)$}
  \label{prot:locator-test}
  \begin{protocolio}
    \item[Common Input.] The lists of $\GSampler$ calls and alphabets of independent sampling processes or their prefixes $P_1,\dots,P_m$.
    \item[Private Inputs.] Alice and Bob hold their own conditional distributions for each call.
    \item[Common Output.] A tuple of complete records with its probability under independent runs of $P_1,\dots,P_m$, and $\bot$ with the remaining probability.
  \end{protocolio}
  \begin{protocolsteps}
    \item \textbf{Local Record Distributions.} If $m=0$, return the empty tuple. For each $P_i$ and complete record $w$, Alice computes $A_{P_i}(w)=\prod_{j,\ell} A_{j,\ell}(w_{j,\ell}\mid w_{<j})$ using her conditional distributions for $P_i$, where $(j,\ell)$ runs over its call positions. Bob computes $B_{P_i}(w)$ in the same way.
    \item \textbf{Joint Sample.} Run $\GSampler(\bigotimes_i A_{P_i},\bigotimes_i B_{P_i})$. Return the sampled tuple on success and $\bot$ on failure.
  \end{protocolsteps}
\end{protocol}

For a complete record $w$ of $P_i$, the local distributions constructed in Step~1 of $\CompletionTest$ satisfy
\[
  \sqrt{A_{P_i}(w)B_{P_i}(w)}
  =\prod_{j,\ell}\sqrt{A_{j,\ell}(w_{j,\ell}\mid w_{<j})
                            B_{j,\ell}(w_{j,\ell}\mid w_{<j})}.
\]
By \eqref{eq:seq-complete}, this is the probability that $P_i$ returns $w$. Thus $\CompletionTest$ returns each tuple of complete records with the same probability as independent runs of the processes. It returns $\bot$ with the probability that at least one process halts. Given that the test succeeds, its outputs have the distribution of independent runs conditioned on all processes completing. By \cref{thm:g-sampler}, its expected ideal cost is $O(1)$ for any number and lengths of the processes. This bound also holds when earlier calls fix the inputs to the test.

The protocol $\Locator$ first runs the completion test. If it fails, $\Locator$ calls $\SampleStoppedRecord$ to sample a record conditional on halting. The next two subsections give this procedure.

\begin{protocol}[H]
  \caption{First-Failure Locator $\Locator(P)$}
  \label{prot:locator}
  \begin{protocolio}
    \item[Common Input.] Length $b$ and alphabets $(\Omega_i)_{i=1}^b$ of a process $P$ with one $\GSampler$ call per step (\cref{def:stopped-g-process}).
    \item[Private Inputs.] Alice holds $A_i(\cdot\mid w_{<i})$, and Bob holds $B_i(\cdot\mid w_{<i})$, for each step and prefix.
    \item[Common Output.] A record $R$ distributed according to $P_{GH}$, either $(w_1,\dots,w_b)$ or $(w_{<\tau},\bot_\tau)$.
  \end{protocolio}
  \begin{protocolsteps}
    \item \textbf{Completion Test.} Run $U\gets\CompletionTest(P)$ (\cref{prot:locator-test}). If $U\ne\bot$, return the complete record in $U$.
    \item \textbf{Stopped-Record Sampling.} If $U=\bot$, run $\SampleStoppedRecord(P)$ (\cref{prot:locator-stopped}) with fresh randomness, treating each step of $P$ as a list of one call. From its output $(w_{<\tau},(\tau,1))$, return $R\gets(w_{<\tau},\bot_\tau)$.
  \end{protocolsteps}
\end{protocol}

\subsection{Locating a Failure Among Independent G-Sampler Calls}

Let $\mathcal{L}$ be an ordered list of independent $\GSampler$ calls. Let $x$ and $y$ be the failure probabilities of its left and right halves, and let $q=x+(1-x)y>0$. Given that some call fails, the first failure is in the left half with probability $x/q$ and in the right half with probability $(1-x)y/q$. We can therefore search the list by choosing a half with these probabilities at each split. To do so, we first sample a scale close to $1/q$.

The procedure below chooses a power of two $S$ to estimate $1/q$. Its input $s_0$ is the number of copies used in the first completion test. At the next split of the list, we use the returned value $S$ as the new input $s_0$.

In \cref{prot:locator-scale}, $\CompletionTest(m\text{ copies of }\mathcal{L})$ means one completion test on $m$ new independent copies of the whole list $\mathcal{L}$. Each test uses fresh randomness. It succeeds if all $m$ copies complete.

\begin{protocol}[H]
  \caption{Sampling a Power of Two}
  \label{prot:locator-scale}
  \begin{protocolio}
    \item[Common Input.] The list $\mathcal{L}$ and its alphabets, and a starting value $s_0\in\{1,2,4,\dots\}$.
    \item[Private Inputs.] Each party holds its input distributions for the calls in $\mathcal{L}$.
    \item[Common Output.] A power of two $S$ with the distribution in \cref{lem:locator-scale}.
  \end{protocolio}
  \begin{algorithmic}[1]
    \State $u\gets s_0$
    \If{$\CompletionTest(u\text{ copies of }\mathcal{L})\ne\bot$}
      \While{$\CompletionTest(u\text{ copies of }\mathcal{L})\ne\bot$}
        \State $u\gets2u$
      \EndWhile
      \State \Return $2u$
    \EndIf
    \While{$u>1$}
      \State Flip a fair public coin.
      \If{the coin is heads}
        \State $u\gets u/2$
      \ElsIf{$\CompletionTest((u/2)\text{ copies of }\mathcal{L})\ne\bot$}
        \State \Return $u$
      \Else
        \State \textbf{continue} \Comment{Retry at the same $u$.}
      \EndIf
    \EndWhile
    \State \Return $1$
  \end{algorithmic}
\end{protocol}

\begin{lemma}[Sampling a Power of Two]
  \label{lem:locator-scale}
  Let $\mathcal{L}$ be a list of independent $\GSampler$ calls. A run of $\mathcal{L}$ fails if at least one call returns $\bot$. Let $q>0$ be the probability that one run fails. Alice and Bob hold their own input distributions for the calls in $\mathcal{L}$. They are also given a common starting value $s_0\in\{1,2,4,\dots\}$.

  There is a public-coin procedure that uses completion tests and returns the same number $S\in\{1,2,4,\dots\}$ to both parties, with
  \[
    \Pr(S=1)=q,\qquad
    \Pr(S=2^k)=(1-q)^{2^{k-1}}-(1-q)^{2^k}
    \quad(k\ge1).
  \]
  These are the probabilities obtained by running independent copies of $\mathcal{L}$ until the first failure and rounding its copy index up to a power of two. The procedure uses only the parties' local distributions and the starting value $s_0$.

  For every starting value $s_0$, the output obeys
  \[
    \E[|\log(Sq)|]=O(1),
  \]
  and the expected ideal cost of the procedure is
  \[
    O(1+|\log(s_0q)|).
  \]
  Ideal cost counts transmitted bits and equality queries. All constants are independent of $q$, $s_0$, and the list $\mathcal{L}$.
\end{lemma}

\begin{proof}
  \emph{Output distribution.}
  Let $T$ be the index of the first failed run among independent runs of $\mathcal{L}$. Then $\Pr(T=t)=(1-q)^{t-1}q$ for $t\ge1$. The distribution in the lemma is that of $2^{\lceil\log_2T\rceil}$.

  The first test succeeds with probability $\Pr(T>s_0)$. In this case, the next groups have sizes $s_0,2s_0,4s_0,\dots$. If the first failed group has size $u$, the total number of copies tested is $2u$. The first branch therefore returns the required power of two given $T>s_0$.

  If the first test fails, the target condition is $T\le s_0$. At a current value $u>1$, put $g=1-q$. Given $T\le u$, the probabilities that the first failure is in the first or second half of the $u$ copies are
  \[
    \Pr(T\le u/2\mid T\le u)=\frac{1}{1+g^{u/2}},
    \qquad
    \Pr(u/2<T\le u\mid T\le u)=\frac{g^{u/2}}{1+g^{u/2}}.
  \]
  One attempt in the second loop halves $u$ with probability $1/2$ and returns $u$ with probability $g^{u/2}/2$. Otherwise, it retries at the same $u$. Repeating until one of these two actions occurs gives the two probabilities above. Halving $u$ continues under the condition $T\le u/2$. Returning $u$ gives $2^{\lceil\log_2T\rceil}=u$ when $u/2<T\le u$. At $u=1$, the target value is $S=1$. This proves the output distribution.

  \emph{Expected ideal cost.}
  The probability of leaving a given value $u$ in one attempt of the second loop is $(1+g^{u/2})/2\ge1/2$. Thus each doubling or halving uses $O(1)$ completion tests in expectation. The number of different values of $u$ visited is $O(1+|\log(S/s_0)|)$. Each completion test has $O(1)$ expected ideal cost.

  By the output distribution just proved, write $S=2^{\lceil\log_2T\rceil}$ with $T\sim\operatorname{Geom}(q)$. Then $T\le S\le2T$. The bounds
  \[
    \Pr(qT\le z)\le z,\qquad
    \Pr(qT>z)\le e^{1-z}\qquad(z>0)
  \]
  give $\E[|\log(Sq)|]=O(1)$. Finally,
  \[
    |\log(S/s_0)|\le|\log(Sq)|+|\log(s_0q)|
  \]
  gives the expected ideal cost $O(1+|\log(s_0q)|)$.
\end{proof}

We now use the procedure above to choose between the left and right halves of a list $\mathcal{L}$. Each attempt first draws $S$ using \cref{prot:locator-scale} on the whole list, with the same starting value $s_0$. Given $S$, it draws $K_L,K_R\ge0$ independently using public randomness, with
\[
  \Pr(K_L=k\mid S)=\Pr(K_R=k\mid S)
  =\frac{1}{1+S}\left(\frac{S}{1+S}\right)^k
  \qquad(k\ge0).
\]
We test $K_L$ new copies of the left half and $K_R$ new copies of the right half. A test of zero copies succeeds. Every test uses new independent copies and fresh randomness.

\begin{protocol}[H]
  \caption{Choosing the Half Containing the First Failure}
  \label{prot:locator-half}
  \begin{protocolio}
    \item[Common Input.] The left and right halves $\mathcal{L}_L,\mathcal{L}_R$ of a list $\mathcal{L}$, their alphabets, and $s_0\in\{1,2,4,\dots\}$.
    \item[Private Inputs.] Each party holds its input distributions for the $\GSampler$ calls in $\mathcal{L}$.
    \item[Common Output.] A choice $H\in\{\mathrm{left},\mathrm{right}\}$ and a power of two $S$, as in \cref{lem:locator-half}.
  \end{protocolio}
  \begin{algorithmic}[1]
    \While{\textbf{true}}
      \State Draw $S$ using \cref{prot:locator-scale} on $\mathcal{L}$ with starting value $s_0$.
      \State Draw $K_L,K_R$ independently given $S$, as above.
      \State $U_L\gets\CompletionTest(K_L\text{ copies of }\mathcal{L}_L)$
      \State $U_R\gets\CompletionTest(K_R\text{ copies of }\mathcal{L}_R)$
      \If{$U_L=\bot$ and $U_R\ne\bot$}
        \State \Return $(\mathrm{left},S)$
      \EndIf
      \If{$U_L\ne\bot$ and $U_R=\bot$}
        \If{$\CompletionTest(1\text{ copy of }\mathcal{L}_L)\ne\bot$}
          \State \Return $(\mathrm{right},S)$
        \EndIf
      \EndIf
      \State \textbf{continue} \Comment{Restart with the same $s_0$.}
    \EndWhile
  \end{algorithmic}
\end{protocol}

\begin{lemma}[Sampling the Half Containing the First Failure]
  \label{lem:locator-half}
  Let $\mathcal{L}$ be a list of independent $\GSampler$ calls, split into two consecutive nonempty halves $\mathcal{L}_L,\mathcal{L}_R$. Let $x$ be the probability that a run of the left half fails, and let $y$ be the probability that a run of the right half fails. The probability that a run of the whole list fails is $q=x+(1-x)y$. Assume $q>0$.

  For every starting value $s_0\in\{1,2,4,\dots\}$, \cref{prot:locator-half} returns the same pair $(H,S)$ to both parties, with
  \[
    \Pr(H=\mathrm{left})=\frac{x}{q},
    \qquad
    \Pr(H=\mathrm{right})=\frac{(1-x)y}{q}.
  \]
  These are the probabilities that the first failed call is in the left or right half, given that some call in $\mathcal{L}$ fails. The expected ideal cost is
  \[
    O(1+|\log(s_0q)|).
  \]
  For either choice $h\in\{\mathrm{left},\mathrm{right}\}$ that has positive probability, the returned value $S$ satisfies
  \[
    \E[|\log(Sq)|\mid H=h]=O(1).
  \]
  All constants are independent of the list, the failure probabilities, and $s_0$.
\end{lemma}

\begin{proof}
  \emph{Choice of half.}
  Fix the value $S=s$ in one attempt. If a run of a half fails with probability $p$, its test on a random number $K$ of copies succeeds with probability
  \[
    \E[(1-p)^K]
    =\frac{1}{1+s}\sum_{k\ge0}
      \left(\frac{s(1-p)}{1+s}\right)^k
    =\frac{1}{1+sp}.
  \]
  Thus the left test fails with probability $sx/(1+sx)$, and the right test fails with probability $sy/(1+sy)$. The two tests are independent given $S=s$. Returning the right half also requires a successful test on one new copy of the left half. This extra test succeeds with probability $1-x$. Thus the return probabilities in one attempt are
  \[
    \begin{aligned}
      \Pr(\text{return left}\mid S=s)&=\frac{sx}{(1+sx)(1+sy)},\\
      \Pr(\text{return right}\mid S=s)&=\frac{s(1-x)y}{(1+sx)(1+sy)}.
    \end{aligned}
  \]

  Let $A$ be the event that this attempt returns a pair. Adding the two probabilities gives
  \[
    \Pr(A\mid S=s)=\frac{sq}{(1+sx)(1+sy)}.
  \]
  Dividing each return probability by this sum gives $x/q$ for the left half and $(1-x)y/q$ for the right half. These two probabilities are the same for every $s$. They therefore also hold for the pair eventually returned after retries.

  \emph{Returned value and expected ideal cost.}
  By \cref{lem:locator-scale}, there are constants $0<a<b$ such that $\Pr(a\le Sq\le b)\ge1/2$. Since $x,y\le q$, on this event
  \[
    \Pr(A\mid S=s)\ge\frac{a}{(1+b)^2}.
  \]
  It follows that $\Pr(A)=\Omega(1)$. Also, \cref{lem:locator-scale} gives
  \[
    \E[|\log(Sq)|\mid A]
    \le\frac{\E[|\log(Sq)|]}{\Pr(A)}
    =O(1).
  \]
  Given $A$ and $S=s$, the probabilities of the two choices do not depend on $s$. Thus, given $A$, the choice of half and $S$ are independent. The same bound holds after conditioning on either choice that has positive probability. Independent retries return a pair with the distribution of one attempt given $A$, which proves the stated bound on $S$.

  Drawing $S$ costs $O(1+|\log(s_0q)|)$ in expectation by \cref{lem:locator-scale}. Each attempt then uses at most three completion tests, each with $O(1)$ expected ideal cost. Each retry uses the same input and new randomness. The expected total cost is the expected cost of one attempt divided by $\Pr(A)=\Omega(1)$, giving $O(1+|\log(s_0q)|)$.
\end{proof}

\begin{protocol}[H]
  \caption{First Failure in a List of G-Sampler Calls $\FirstFailure(\mathcal{L})$}
  \label{prot:locator-first-failure}
  \begin{protocolio}
    \item[Common Input.] An ordered list $\mathcal{L}$ of independent $\GSampler$ calls with positive failure probability.
    \item[Private Inputs.] Alice and Bob hold their own distributions for each call.
    \item[Common Output.] The index of the first failed call, conditional on at least one failure.
  \end{protocolio}
  \begin{protocolsteps}
    \item \textbf{Initialization.} Set the current sublist to $\mathcal{L}$ and the starting scale to $s_0=1$.
    \item \textbf{Binary Search.} While the current sublist has more than one call, split it into consecutive nonempty halves whose lengths differ by at most one. Use \cref{prot:locator-half} with starting value $s_0$ to draw a half and a value $S$. Keep that half and set $s_0\gets S$.
    \item \textbf{Output.} Return the index of the remaining call in the original list.
  \end{protocolsteps}
\end{protocol}

\begin{proposition}[First Failure Within One Step]
  \label{prop:locator-list}
  Let $\mathcal{L}$ be an ordered list of $m\ge 1$ independent $\GSampler$ calls and let $f>0$ be the probability that at least one call fails. The procedure $\FirstFailure(\mathcal{L})$ samples the index of the first failed call conditional on at least one failure, at expected ideal cost $O(1+\log(2+m)+\log(1/f))$.
\end{proposition}

\begin{proof}
  For $m=1$, \cref{prot:locator-first-failure} returns $1$ immediately. At each split for $m\ge2$, \cref{lem:locator-half} chooses a half with the required probability. Within that half, the calls are conditioned on at least one failure. For the right half, completion of the left half is an independent condition. Induction on the list length gives the required distribution of the returned index.

  For $m\ge2$, the first split costs $O(1+\log(1/f))$ in expectation. At every later split, the starting scale is the last accepted scale. If a split at failure probability $q$ accepts scale $S$ and leaves a half with failure probability $q'\le q$, the logarithmic term charged for the next split satisfies
  \[
    |\log(Sq')|\le|\log(Sq)|+\log(q/q').
  \]
  By \cref{lem:locator-half}, the first term has bounded expectation given either choice of half. It adds $O(1)$ at each level. Adding the log ratios along a path ending at call $i$ gives at most $\log(f/q_i)$, where $q_i$ is the failure probability of call $i$. Let $p_i$ be the probability of returning $i$, given that some call fails. By correctness,
  \[
    fp_i=q_i\prod_{j<i}(1-q_j)\le q_i.
  \]
  Thus,
  \[
    \sum_{i:p_i>0}p_i\log(f/q_i)
    \le\sum_{i:p_i>0}p_i\log(1/p_i)\le\log m.
  \]
  Adding this bound to the initial cost and the $O(1)$ cost at each of the at most $\lceil\log_2 m\rceil$ splits proves the proposition.
\end{proof}

\subsection{Reducing the Number of Sequential Steps}

Let $P$ have $n\ge2$ steps, and set $h=\lceil n/2\rceil$. We build an $h$-step process $Q$ from independent copies of $P$. Copy $c$ starts at time $s_c$, so its step $j$ takes place at time $t=s_c+j-1$. Step $t+1$ of $Q$ collects the lists of $\GSampler$ calls of all copies active at time $t$, for $t=0,\dots,h-1$. Both parties use the same order for these lists. Given the earlier outputs, the calls in each step of $Q$ are independent, as required by \cref{def:stopped-g-process}.

A copy with $s_c<0$ starts before the window. We use one completion test to sample the prefixes of all such copies, given that all these prefixes complete, and save them as $(v_c)_c$. A map $\phi$ gives the copy and original call position for each call in $Q$. The saved prefixes and this map let us recover a record of $P$ from a stopped record of $Q$.

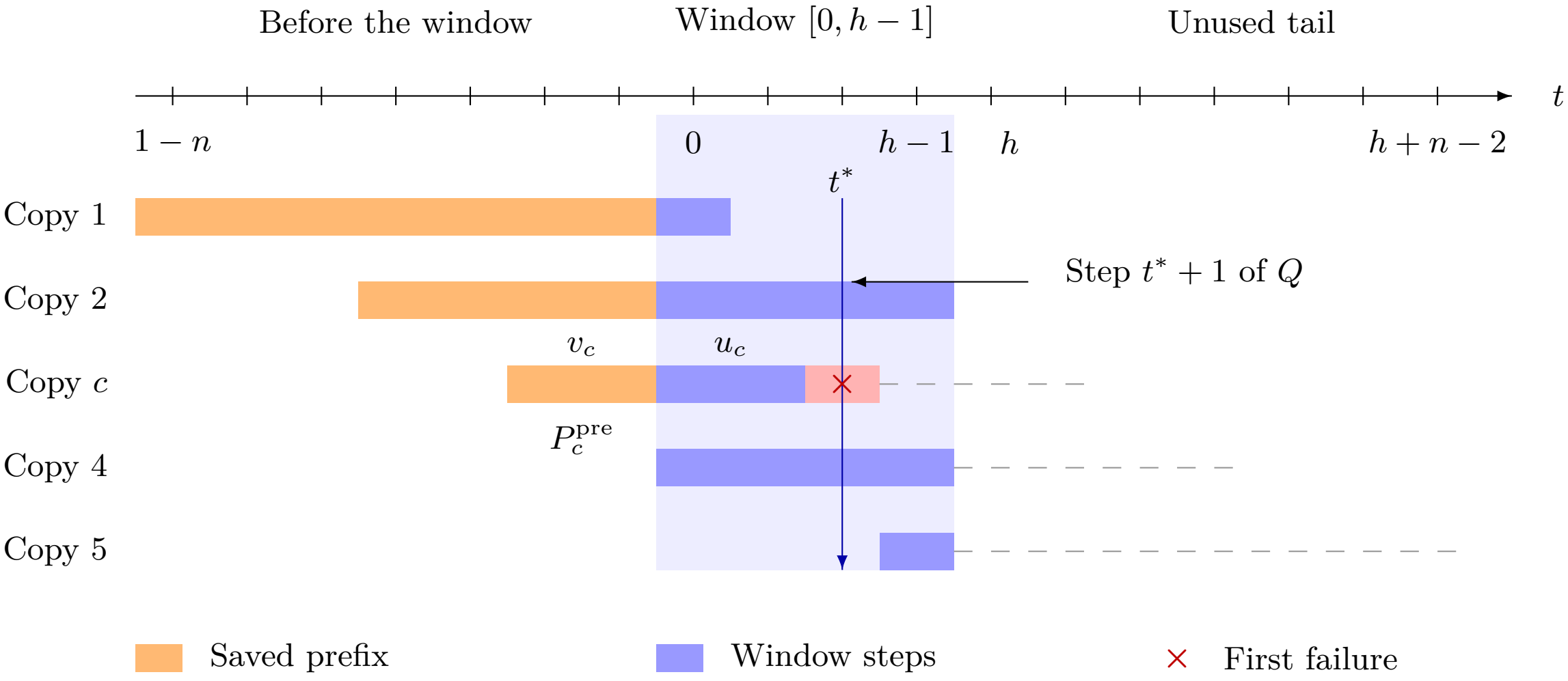
\begin{figure}[htbp]
  \centering
  \begingroup
  \setlength{\unitlength}{0.9mm}
  \footnotesize
  \begin{picture}(178,83)
    % Each row shows eight possible steps; the window contains four.
    \put(76,18){\color{blue!7}\rule{32\unitlength}{49\unitlength}}
    \put(48,77){\makebox(0,0){Before the window}}
    \put(92,77){\makebox(0,0){Window $[0,h-1]$}}
    \put(140,77){\makebox(0,0){Unused tail}}
    \put(20,69){\vector(1,0){148}}
    \put(173,69){\makebox(0,0){$t$}}
    \multiput(24,68)(8,0){18}{\line(0,1){2}}
    \put(24,64){\makebox(0,0){$1-n$}}
    \put(80,64){\makebox(0,0){$0$}}
    \put(104,64){\makebox(0,0){$h-1$}}
    \put(114,64){\makebox(0,0){$h$}}
    \put(160,64){\makebox(0,0){$h+n-2$}}
    \put(17,56){\makebox(0,0)[r]{Copy $1$}}
    \put(17,47){\makebox(0,0)[r]{Copy $2$}}
    \put(17,38){\makebox(0,0)[r]{Copy $c$}}
    \put(17,29){\makebox(0,0)[r]{Copy $4$}}
    \put(17,20){\makebox(0,0)[r]{Copy $5$}}
    % Orange prefixes are generated jointly by the prefix test.
    \put(20,54){\color{orange!55}\rule{56\unitlength}{4\unitlength}}
    \put(44,45){\color{orange!55}\rule{32\unitlength}{4\unitlength}}
    \put(60,36){\color{orange!55}\rule{16\unitlength}{4\unitlength}}
    % Blue segments contribute lists of $\GSampler$ calls to the steps of Q.
    \put(76,54){\color{blue!40}\rule{8\unitlength}{4\unitlength}}
    \put(76,45){\color{blue!40}\rule{32\unitlength}{4\unitlength}}
    \put(76,36){\color{blue!40}\rule{16\unitlength}{4\unitlength}}
    \put(92,36){\color{red!30}\rule{8\unitlength}{4\unitlength}}
    \put(76,27){\color{blue!40}\rule{32\unitlength}{4\unitlength}}
    \put(100,18){\color{blue!40}\rule{8\unitlength}{4\unitlength}}
    % Potential steps after the relevant part of the copy are dashed.
    \put(100,38){\color{black!40}\line(1,0){2}}
    \put(104,38){\color{black!40}\line(1,0){2}}
    \multiput(108,38)(4,0){4}{\color{black!40}\line(1,0){2}}
    \multiput(108,29)(4,0){8}{\color{black!40}\line(1,0){2}}
    \multiput(108,20)(4,0){14}{\color{black!40}\line(1,0){2}}
    % The vertical slice becomes one step of the reduced process.
    \put(96,58){\color{blue!65!black}\vector(0,-1){40}}
    \put(96,60){\makebox(0,0){$t^\ast$}}
    \put(96,38){\color{red!75!black}\makebox(0,0){$\boldsymbol{\times}$}}
    \put(68,42){\makebox(0,0){$v_c$}}
    \put(84,42){\makebox(0,0){$u_c$}}
    \put(120,50){\makebox(0,0)[l]{Step $t^\ast+1$ of $Q$}}
    \put(116,49){\vector(-1,0){19}}
    \put(68,32){\makebox(0,0){$P_c^{\mathrm{pre}}$}}
    \put(20,7){\color{orange!55}\rule{5\unitlength}{3\unitlength}}
    \put(28,8.5){\makebox(0,0)[l]{Saved prefix}}
    \put(76,7){\color{blue!40}\rule{5\unitlength}{3\unitlength}}
    \put(84,8.5){\makebox(0,0)[l]{Window steps}}
    \put(132,8.5){\color{red!75!black}\makebox(0,0){$\boldsymbol{\times}$}}
    \put(137,8.5){\makebox(0,0)[l]{First failure}}
  \end{picture}
  \endgroup
  \caption{The window construction for $n=8$ and $h=4$. Copy $c$ starts at $s_c$ and runs step $j$ at time $s_c+j-1$. Orange segments are pre-window prefixes sampled by the joint prefix test in $\WindowReduce$. The slice at $t^\ast$ forms step $t^\ast+1$ of $Q$. For the selected failing copy, joining the saved prefix $v_c$ and completed window steps $u_c$ gives all outputs before its failed step. Dashed lines show unused steps.}
  \label{fig:locator-window}
\end{figure}

\Cref{prot:locator-stopped} gives the recursive sampler. If $n=1$, it calls $\FirstFailure$. If $n\ge2$, it calls $\WindowReduce$ and then samples a stopped record of $Q$ by recursion. It recovers a record of $P$ using $(v_c)_c$ and $\phi$.

\begin{protocol}[H]
  \caption{Sampling a Stopped Record $\SampleStoppedRecord(P)$}
  \label{prot:locator-stopped}
  \begin{protocolio}
    \item[Common Input.] The lists of $\GSampler$ calls and alphabets of an $n$-step process $P$ with positive halting probability.
    \item[Private Inputs.] Alice and Bob hold their own conditional distributions for $P$.
    \item[Common Output.] A stopped record $(w_{<\tau},(\tau,\ell))$ of $P$ sampled conditional on $P$ halting.
  \end{protocolio}
  \begin{protocolsteps}
    \item \textbf{One Step.} If $n=1$, let $\mathcal{L}$ be the list of $\GSampler$ calls at the only step. Draw $\ell\gets\FirstFailure(\mathcal{L})$ (\cref{prot:locator-first-failure}) and return $(\varnothing,(1,\ell))$.
    \item \textbf{Reduction and Recursion.} Run $(Q,(v_c)_c,\phi)\gets\WindowReduce(P)$ (\cref{prot:locator-window}). Then draw $R_Q\gets\SampleStoppedRecord(Q)$, with failure location $(\sigma,r)$.
    \item \textbf{Record Recovery.} Read the label $(c,j,\ell)\gets \phi(\sigma,r)$. Using $\phi$, take from $R_Q$ the output vectors $u_c$ for steps $|v_c|+1,\dots,j-1$ of copy $c$, including any empty vectors. Return $(v_c\circ u_c,(j,\ell))$.
  \end{protocolsteps}
\end{protocol}

The procedure $\WindowReduce$ first chooses a Poisson rate by testing groups of $1,1,2,4,\dots$ independent copies. It then draws copies at that rate. It accepts if all prefixes before the window complete and some call in the window fails. Otherwise, it draws new copies at the same rate. Thus the accepted copies and prefixes have their distribution given these two events.

\begin{protocol}[H]
  \caption{Constructing the Shorter Process $\WindowReduce(P)$}
  \label{prot:locator-window}
  \begin{protocolio}
    \item[Common Input.] The lists of $\GSampler$ calls and alphabets of an $n$-step process $P$ with $n\ge 2$ and positive halting probability.
    \item[Private Inputs.] Alice and Bob hold their own conditional distributions for $P$.
    \item[Common Output.] The lists of $\GSampler$ calls and alphabets of a process $Q$ of length $h=\lceil n/2\rceil$ with positive halting probability, saved prefixes $(v_c)_c$, and a label map $\phi$ for the $\GSampler$ calls.
    \item[Private Outputs.] Each party obtains its own conditional distributions for the calls of $Q$.
  \end{protocolio}
  \begin{protocolsteps}
    \item \textbf{Poisson Rate.} To draw a scale $D$, index independent copies $P_i$ of $P$ by $i\ge 1$. For $k=0,1,\dots$ in order, run $\CompletionTest((P_i)_{\lceil\log_2 i\rceil=k})$ (\cref{prot:locator-test}). At the first $\bot$, set $D\gets 2^k$. Draw $D_1,D_2$ by this rule independently and set $\lambda\gets\max\{D_1,D_2\}/(8n)$.
    \item \textbf{Copies and Prefixes.} For each $s=1-n,\dots,h-1$, publicly draw $N_s\sim\operatorname{Poisson}(\lambda)$ independently and start $N_s$ copies at time $s$. For a copy $c$ starting at $s_c$, step $j$ takes place at time $s_c+j-1$. For each $c$ with $s_c<0$, let $P_c^{\mathrm{pre}}$ be its first $-s_c$ steps. Run $\CompletionTest((P_c^{\mathrm{pre}})_{s_c<0})$.
    \begin{itemize}[leftmargin=1.2em, itemsep=2pt, topsep=2pt]
      \item On $\bot$, restart at Step~2 with the same $\lambda$.
      \item Otherwise, save the returned prefixes as $v_c$. Set $v_c=\varnothing$ for copies with $s_c\ge 0$.
    \end{itemize}
    \item \textbf{Candidate Process.} Order the copies by a uniformly random public order. For $t=0,\dots,h-1$, form step $t+1$ of $Q$ by adding, in that order, the list of $\GSampler$ calls at step $j=t-s_c+1$ of each copy $c$ with $j\in[n]$. For each call at position $r$ in that step, set $\phi(t+1,r)=(c,j,\ell)$ to record its original location. Keep its alphabet. For any prefix of $Q$, compute its conditional distributions using $v_c$ followed by the outputs of $c$ in that prefix.
    \item \textbf{Window Test.} Run $\CompletionTest(Q)$. On $\bot$, return $(Q,(v_c)_c,\phi)$. On a complete record, discard the candidate and restart at Step~2 with the same $\lambda$.
  \end{protocolsteps}
\end{protocol}

Step~1 draws two independent scales and takes their maximum. This gives $\Pr(\eta\le z)\le z^2$ for $0<z<1$, where $\eta=8\lambda nf=f\max\{D_1,D_2\}$. It follows that $\E[1/\eta]=O(1)$. We use this bound in \cref{prop:locator-reduction-cost} to bound the expected number of attempts.

\paragraph{Correctness of the reduction.}
\begin{proposition}[Correctness of the Window Reduction]
  \label{prop:locator-window-law}
  Let $P$ be a process with halting probability $f>0$. Run $\WindowReduce(P)$ at a fixed rate $\lambda>0$ to obtain $Q$ (\cref{prot:locator-window}). Sample a record of $Q$ given that $Q$ halts. Then the record of $P$ recovered in Step~3 of $\SampleStoppedRecord(P)$ (\cref{prot:locator-stopped}) has the distribution of $P$ given that $P$ halts.
\end{proposition}

\begin{proof}
  Let $n\ge2$ be the number of steps of $P$, and set $h=\lceil n/2\rceil$. Fix $\lambda>0$ and consider one attempt of $\WindowReduce(P)$. For the proof, sample an independent record from $P_{GH}$ for each copy. This determines whether the copy halts and, if so, when. Let $E$ be the event that every copy completes its steps before time zero. Let $W$ be the event that at least one copy halts at a time in $\{0,\dots,h-1\}$.

  \emph{Counts of failures inside the window.}
  For each stopped record $\gamma=(w_{<j},(j,\ell))$ of $P$, write $p_\gamma=P_{GH}(\gamma)$. Thus $\sum_\gamma p_\gamma=f$. A copy with record $\gamma$ halts at time $t$ if its start time is
  \[
    s=t-j+1.
  \]
  For every $t\in\{0,\dots,h-1\}$ and $j\in[n]$, this start time is in the range $\{1-n,\dots,h-1\}$ sampled in Step~2.

  Let $N_{t,\gamma}$ count the copies that halt at time $t$ with record $\gamma$. At the required start time, the number of copies is Poisson with mean $\lambda$, and each independently has record $\gamma$ with probability $p_\gamma$. The Poisson splitting property therefore gives
  \[
    N_{t,\gamma}\sim\operatorname{Poisson}(\lambda p_\gamma).
  \]
  All these counts are independent. For a common start time, this follows from Poisson splitting into the different records. For different start times, it follows from the independent draws in Step~2. Hence the total number of copies halting at each time is Poisson with mean $\lambda f$, and these totals are independent across the $h$ window times. It follows that
  \begin{equation}
    \label{eq:locator-window-failure}
    \Pr(W)=\rho=1-\exp(-\lambda h f).
  \end{equation}

  \emph{The first failing copy.}
  Given a positive total number of failures at a window time, a uniformly chosen failing copy has record $\gamma$ with probability $p_\gamma/f$. This probability is the same at every time. Thus choosing the first time with a failure, and then a uniformly random failing copy at that time, gives record $\gamma$ with probability $p_\gamma/f$.

  The event $E$ requires the counts of copies halting before zero to be zero. These counts are independent of all $N_{t,\gamma}$ inside the window, again by Poisson splitting. Thus the same calculation holds given $E$, and $\Pr(W\mid E)=\rho$. Also, the public order of the copies is drawn independently. At the first failing time, the first failing copy in this order is uniformly chosen among the copies failing at that time. Its first failed call is determined by the original order of the calls within its list. Therefore, given $E$ and $W$, the first failing copy selected by this order has record $\gamma$ with probability $p_\gamma/f$.

  \emph{The two completion tests.}
  The prefix test in Step~2 succeeds exactly on $E$. Given success, it samples the saved prefixes with their distribution given $E$. These prefixes and the copy start times and public order determine the candidate process $Q$. Its calls use the same input distributions as the copies of $P$, with each saved prefix followed by that copy's earlier outputs in $Q$. Given these earlier outputs, calls in one step are independent, so $Q$ is a process of the form in \cref{def:stopped-g-process}.

  We now check how the window test and the later conditional sampler combine. Write $V$ for the data that determine the candidate $Q$. For each possible value $v$, let
  \[
    p_v=\Pr(V=v\mid E),\qquad
    q_v=\Pr(Q\text{ halts}\mid V=v).
  \]
  The window test accepts $v$ with probability $q_v$. Since retries keep $\lambda$ fixed, the returned data have probabilities
  \[
    \Pr(V_{\mathrm{out}}=v)=\frac{p_vq_v}{\rho},
    \qquad
    \sum_v p_vq_v=\Pr(W\mid E)=\rho.
  \]
  For a stopped record $\gamma_Q$ of this candidate, write $P_v(\gamma_Q)$ for its probability under an ordinary run of $Q$. The later sampler uses fresh randomness and returns $\gamma_Q$ with probability $P_v(\gamma_Q)/q_v$. For $q_v>0$, the resulting joint probability is
  \[
    \Pr(V_{\mathrm{out}}=v,\ R_Q=\gamma_Q)
    =\frac{p_vq_v}{\rho}\,\frac{P_v(\gamma_Q)}{q_v}
    =\frac{p_vP_v(\gamma_Q)}{\rho}.
  \]
  Values with $q_v=0$ are never accepted. The last expression is exactly the probability of the same data and record in the experiment above, given $E$ and $W$.

  \emph{Recovering the record of $P$.}
  Suppose the failure position in $R_Q$ is $(\sigma,r)$ and $\phi(\sigma,r)=(c,j,\ell)$. Step $\sigma$ is the first failing window time plus one. Within that step, the order of the copy lists selects the first failing copy in the public order, and call $\ell$ is its first failed call.

  The saved prefix $v_c$ contains the outputs of copy $c$ before the window. The completed steps of $Q$ contain its remaining output vectors before step $j$, which we collect as $u_c$, including any empty vectors. Thus $v_c\circ u_c$ is exactly its full prefix before step $j$. Step~3 of $\SampleStoppedRecord$ returns $(v_c\circ u_c,(j,\ell))$, the stopped record of the selected copy. By the calculation above, each stopped record $\gamma$ is returned with probability
  \[
    \frac{p_\gamma}{f}=\frac{P_{GH}(\gamma)}{f},
  \]
  as required.
\end{proof}

\begin{proposition}[Cost of the Window Reduction]
  \label{prop:locator-reduction-cost}
  For an $n$-step process with $n\ge 2$ and halting probability $f>0$, $\WindowReduce(P)$ (\cref{prot:locator-window}) has expected ideal cost $O(1+\log(1/f))$.
\end{proposition}

\begin{proof}
  In Step~1 of $\WindowReduce(P)$ (\cref{prot:locator-window}), the first copy that halts has index $T\sim\operatorname{Geom}(f)$ on the positive integers. The first test that returns $\bot$ is at $k=\lceil\log_2 T\rceil$, so $D=2^{\lceil\log_2 T\rceil}$ and $T\le D\le 2T$. The geometric tail bounds used in \cref{lem:locator-scale} give
  \[
    \Pr(fT\le z)\le z,\qquad \Pr(fT>z)\le e^{1-z}\qquad(z>0).
  \]
  These lower and upper tails imply $\E[|\log(fD)|]=O(1)$. Thus $\E[\log D]\le\log(1/f)+O(1)$. Step~1 tests $1+\log_2 D$ groups before returning a scale. Conditional on reaching each group, $\CompletionTest$ costs $O(1)$ in expectation, so the two independent scales $D_1,D_2$ cost $O(1+\log(1/f))$ in total.

  Put $\eta=f\max\{D_1,D_2\}$. Independence and the lower tail above give $\Pr(\eta\le z)\le z^2$ for $0<z<1$. The upper tail gives $\Pr(\eta>z)\le 2e^{1-z/2}$. Thus $\E[1/\eta]$, $\E[\eta]$, and $\E[e^{\eta/8}]$ are bounded by absolute constants. At the chosen rate, $\lambda n f=\eta/8$ and $\lambda h f\ge \eta/16$.

  At fixed $\lambda$, let $\alpha$ be the probability that the prefix test in Step~2 succeeds. There are $n-1$ negative start times, and a copy at any such time has probability at most $f$ of halting before zero. Poisson thinning gives $\alpha\ge e^{-\lambda n f}=e^{-\eta/8}$. Conditional on prefix success, the window test in Step~4 returns $\bot$ with probability $\rho$ from \eqref{eq:locator-window-failure}. Each attempt therefore returns a candidate with probability $\alpha\rho>0$ and uses at most two completion tests. Both parties can build the lists of $\GSampler$ calls and labels without communication. Each retry uses fresh randomness at the same rate, so the expected total cost of Steps~2--4 is $O(1/(\alpha\rho))$. Since
  \begin{equation}
    \label{eq:locator-inverse-rho}
    \frac1\rho\le 1+\frac{1}{\lambda h f}\le 1+\frac{16}{\eta},
  \end{equation}
  this cost is at most $O(e^{\eta/8}(1+16/\eta))$. On $\eta\le1$, its expectation is bounded using $\E[1/\eta]=O(1)$. On $\eta>1$, use $\E[e^{\eta/8}]=O(1)$. Thus Steps~2--4 cost $O(1)$ after averaging over the rate. Adding Step~1 proves the bound and also shows that $\WindowReduce(P)$ terminates with probability one.
\end{proof}

\begin{proposition}[Halting Probability and List Size]
  \label{prop:locator-next-call}
  Let $P$ have halting probability $f>0$ and at most $B$ $\GSampler$ calls per step. Let $Q$ be the process returned by $\WindowReduce(P)$ (\cref{prot:locator-window}). Write $f'$ for its halting probability and $B'$ for its maximum number of $\GSampler$ calls per step. Then
  \[
    \E[\log(1/f')]=O(1),\qquad
    \E[\log(2+B')]\le \log(2+B)+O(1+\log(1/f)).
  \]
\end{proposition}

\begin{proof}
  Fix $\lambda$, and let $C$ be the event that the prefix test succeeds in one attempt. Given $C$, the copies, saved prefixes, and their order define a candidate process $Q$. Let $\widetilde f$ be its halting probability. By \eqref{eq:locator-window-failure}, $\E[\widetilde f\mid C,\lambda]=\rho$. The window test accepts $Q$ with probability $\widetilde f$. Thus the probability of returning each candidate is its probability given $C$, multiplied by $\widetilde f/\rho$. A candidate with $\widetilde f=0$ is never returned. For any nonnegative function $\psi$,
  \[
    \E[\psi(f')\mid\lambda]
    =\frac{\E[\widetilde f\psi(\widetilde f)\mathbf{1}_{\{\widetilde f>0\}}\mid C,\lambda]}{\rho}.
  \]
  Taking $\psi(u)=1/u$ gives
  \[
    \E[1/f'\mid\lambda]
    =\frac{\Pr(\widetilde f>0\mid C,\lambda)}{\rho}\le\frac1\rho.
  \]
  Each new attempt uses the same $\lambda$. For every $\lambda$, the procedure returns a process with probability one. Thus the returned process uses a rate with the same distribution as the rate drawn in Step~1. By \eqref{eq:locator-inverse-rho} and the bound on $\E[1/\eta]$ in the previous proof, $\E[1/f']\le\E[1/\rho]=O(1)$. Jensen's inequality gives $\E[\log(1/f')]\le\log\E[1/f']=O(1)$.

  Next let $N$ be the number of copies in a candidate. Given $C$, no copy halts before zero. The counts in all other Poisson groups keep their original distributions and remain independent. There are $n+h-1$ start times, so $\E[N\mid C,\lambda]\le\lambda(n+h)$. Let $N_{\mathrm{out}}$ be the number of copies in the returned process. Multiplying candidate probabilities by $\widetilde f/\rho$ and using $\widetilde f\le1$ gives
  \[
    \E[N_{\mathrm{out}}\mid\lambda]
    =\frac{\E[N\widetilde f\mid C,\lambda]}{\rho}
    \le\frac{\lambda(n+h)}{\rho}.
  \]
  Since $\lambda(n+h)\le\eta/(4f)$ and $\eta/\rho\le\eta+16$, averaging over $\eta$ gives $\E N_{\mathrm{out}}=O(1/f)$. Each copy adds at most $B$ calls to a step of $Q$, so $B'\le BN_{\mathrm{out}}$ and
  \[
    \log(2+B')\le\log(2+B)+\log(2+N_{\mathrm{out}}).
  \]
  Applying Jensen's inequality to the last term gives $O(1+\log(1/f))$, proving the second bound.
\end{proof}

\subsection{Proof of the Locator Theorem}

We now prove the distribution and cost bounds for $\Locator$, using the one-step sampler and the step reduction.

\begin{theorem}[First-Failure Locator]
  \label{thm:locator}
  Consider a $b$-step sampling process $P$ as in \cref{def:stopped-g-process}, with one $\GSampler$ call per step, record distribution $P_{GH}$ and halting probability $\pi_{\mathrm{halt}}$. The public-coin protocol $\Locator(P)$ (\cref{prot:locator}) outputs a common record distributed according to $P_{GH}$ at expected ideal cost
  \[
    O\big(1+\pi_{\mathrm{halt}}\log(2+b)\big).
  \]
\end{theorem}

\begin{proof}
  \emph{Correctness.}
  Let $P$ have $n$ steps and halting probability $f>0$. We prove by induction on $n$ that $\SampleStoppedRecord(P)$ returns a stopped record with the distribution of $P$ given that $P$ halts, and terminates with probability one. For $n=1$, this follows from \cref{prop:locator-list}. For $n\ge2$, $\WindowReduce(P)$ terminates with probability one by \cref{prop:locator-reduction-cost}. It returns a process $Q$ with positive halting probability and $\lceil n/2\rceil<n$ steps. The induction hypothesis applies to $\SampleStoppedRecord(Q)$. By \cref{prop:locator-window-law}, the record recovered using $(v_c)_c$ and $\phi$ has the required distribution for each fixed rate $\lambda$. The same holds after averaging over $\lambda$.

  Set $f_0=\pi_{\mathrm{halt}}$. The completion test in Step~1 returns each complete record with its probability under $P_{GH}$ and returns $\bot$ with probability $f_0$. When $f_0>0$, Step~2 samples a stopped record using fresh randomness. Each stopped record $\gamma$ is therefore returned with probability $f_0\cdot P_{GH}(\gamma)/f_0=P_{GH}(\gamma)$, proving correctness of $\Locator$.

  \emph{Expected ideal cost.}
  Condition on entering Step~2. Let $P_k$ be the process at recursion depth $k$, with halting probability $f_k$ and at most $B_k$ calls per step. Initially $f_0=\pi_{\mathrm{halt}}$ and $B_0=1$. The number $d$ of reductions is at most $\lceil\log_2 b\rceil$. At every reduction, \cref{prop:locator-next-call} applies conditional on the current process. Averaging this bound gives
  \[
    \E[\log(1/f_k)]=O(1)\quad(1\le k\le d).
  \]
  For $d\ge1$, \cref{prop:locator-reduction-cost} bounds the expected cost of the first reduction by $O(1+\log(1/f_0))$ and that of each later reduction by $O(1)$. Hence the total expected reduction cost is
  \[
    O(1+\log(1/f_0))+\sum_{k=1}^{d-1}O(1)
    =O(1+\log(1/f_0)+d).
  \]
  When $d=0$, no reduction is required.

  The second part of \cref{prop:locator-next-call} gives, at each reduction,
  \[
    \E[\log(2+B_{k+1})]
    \le \E[\log(2+B_k)]+O\!\left(1+\E[\log(1/f_k)]\right).
  \]
  Summing from $B_0=1$ gives $\E[\log(2+B_d)]=O(1+\log(1/f_0)+d)$. The final one-step call uses $\FirstFailure$ on a list of size at most $B_d$. Its expected cost is bounded by \cref{prop:locator-list} and the bounds on $B_d$ and $f_d$. For $d=0$, the original process has one call and $f_d=f_0$, so the same bound holds. Recovering the record needs no communication. Combining these bounds, $\SampleStoppedRecord(P)$ has expected ideal cost $O(1+\log(1/f_0)+\log(2+b))$. Thus the total cost is a sum of a $\log(1/f_0)$ term and a term for the recursion depth.

  Finally, the initial completion test costs $O(1)$ and the stopped-record call is made with probability $f_0$. For $f_0>0$, the total expected cost is therefore
  \[
    O(1)+f_0\,O\!\left(1+\log(1/f_0)+\log(2+b)\right)
    =O\!\left(1+f_0\log(2+b)\right),
  \]
  using $f_0\log(1/f_0)=O(1)$. If $f_0=0$, the completion test succeeds with probability one and already gives the stated bound.
\end{proof}

% !TEX root = ../main.tex
\section{The Exact Interval Sampler \texorpdfstring{$\Sample(a, \mathrm{interval})$}{Sample(a, interval)}}
\label{sec:sample-interval}

\subsection{Intuition, Weak Distribution, Intermediate Distribution and Strong Distribution}

Given a contiguous slot interval $J \subseteq [n]$, Alice and Bob must sample a common transcript on $J$ from its distribution in $\Pi$ conditional on a supported starting state $(x, y, h)$ and public randomness $z$. To support recursion, for each parameter $a \in \{1, 2, 4, \dots\}$, we introduce a single-slot subdistribution $K_a$.
At each slot, the sampling process emits a bit according to $K_a$ or halts with the remaining probability. This defines a stopped-prefix distribution $P_{K_a}$ over the interval. At $a=1$, $K_1$ is the conditional distribution of the next bit in $\Pi$, so the process halts with probability $0$ at every slot.
Since it is hard to sample an entire interval under $K_a$ directly, at each slot we split $K_a$ into an intermediate slot subdistribution $R_a \le K_a$—whose induced interval stopped-prefix distribution $P_{R_a}$ can be sampled in one shot by $\SampleRa(a, J)$—and a single-slot repair process whenever halting occurs.

To implement the intermediate sampler $\SampleRa(a, J)$ itself, we combine two complementary slot subdistributions that bracket $R_a$ in likelihood tilt: a \emph{weak slot subdistribution} $R_0$ and a \emph{strong slot subdistribution} $R_{2a}$ (inducing interval stopped-prefix distributions $P_{R_0}$ and $P_{R_{2a}}$).
At each slot, all three subdistributions $R_0, R_a, R_{2a}$ satisfy $R_a(w) = \sqrt{R_0(w) R_{2a}(w)}$ for $w \in \{0, 1\}$ (and hence multiplicatively along any emitted prefix) while their slot halting probabilities stay within a constant factor of one another. Because of this geometric-mean structure, we can combine samplers for $P_{R_0}$ and $P_{R_{2a}}$ to obtain a sampler for $P_{R_a}$.
Crucially, both proposals admit efficient constructions on $J$: at each slot $R_0$ carries zero likelihood tilt relative to $\sqrt{p_w q_w}$, so the weak stopped-prefix sampler for $P_{R_0}$ is obtained by modifying the Geometric-Mean Sampling with Halting protocol $\Locator$ (\cref{thm:locator}),
whereas the strong slot subdistribution $R_{2a}$ coincides identically with the target slot subdistribution $K_{2a}$, so $P_{R_{2a}} = P_{K_{2a}}$ can be sampled by cutting the interval $J$ into its left and right halves and recursively calling $\Sample(2a, \cdot)$.

We now formalize the slot subdistributions $K_a, R_0, R_a, R_{2a}$ and their induced stopped-prefix distributions for a fixed parameter $a$. Fix public randomness $Z = z$. Recall from \cref{sec:prelim-laws} (\cref{eq:slot-tilt-form}) that at any slot $t \in [n]$ and supported prefix $h' \in \{0,1\}^{t-1}$, the active speaker holds the true bit distribution $p = p_t(\cdot \mid h')$ and the receiver holds the predicted distribution $q = q_t(\cdot \mid h')$ with $\supp(p) \subseteq \supp(q)$. On $S = \{w \in \{0,1\} : p_w q_w > 0\}$, we write
\[
  G_w = \sqrt{p_w q_w}, \qquad
  r = \sum_{w \in \{0,1\}} G_w = 1 - F(p, q),
\]
so that $p_w = G_w (p_w / q_w)^{1/2}$ and $q_w = G_w (p_w / q_w)^{-1/2}$ for all $w \in S$.

\begin{definition}
  \label{def:scaled-stopped-laws}
  Let $a \in \{1, 2, 4, \dots\}$ be a fixed parameter. For a slot $t \in [n]$ and supported prefix $h' \in \{0,1\}^{t-1}$, define the damping factor on $S = \{w \in \{0,1\} : G_w > 0\}$ by
  \[
    H_a(w) = \frac{2\, r^{32a^2}}{(p_w / q_w)^{a/2} + (p_w / q_w)^{-a/2}} \qquad (w \in S).
  \]
  \begin{enumerate}[label=\textnormal{(\roman*)}]
    \item The target slot subdistribution $K_a$ and its halting probability $d_a = 1 - \sum_{w \in \{0,1\}} K_a(w)$ are given by $K_1(w) = p_w$ (with $d_1 = 0$) at scale $a = 1$, and for $a \ge 2$ by
    \[
      K_a(w) = \begin{cases} G_w H_a(w) (p_w / q_w)^{a/2} & \text{if } w \in S, \\ 0 & \text{if } w \notin S. \end{cases}
    \]
    \item For $k \in \{0, a, 2a\}$, the weak, intermediate, and strong slot subdistributions and their halting probabilities $f_k = 1 - \sum_{w \in \{0,1\}} R_k(w)$ are given for all $a \ge 1$ by
    \[
      R_k(w) = \begin{cases} G_w H_{2a}(w) (p_w / q_w)^{k/2} & \text{if } w \in S, \\ 0 & \text{if } w \notin S. \end{cases}
    \]
  \end{enumerate}
  For a contiguous slot interval $J = \{t_0, t_0 + 1, \dots, t_0 + b - 1\} \subseteq [n]$ of length $b = |J| \ge 1$ starting at a supported state $(x, y, z, h)$ with $h \in \{0,1\}^{t_0 - 1}$, running $Q \in \{K_a, R_0, R_a, R_{2a}\}$ (with slot halting deficit $\delta_Q \in \{d_a, f_0, f_a, f_{2a}\}$) sequentially across $i = 1, \dots, b$ until completion or the first halt defines the \emph{stopped-prefix distribution} $P_Q(\cdot \mid x, y, z, h; J)$ over complete transcripts $w = (w_1, \dots, w_b) \in \{0,1\}^b$ and stopped prefixes $(w_{<\tau}, \bot_\tau)$ ($\tau \in [b],\, w_{<\tau} \in \{0,1\}^{\tau-1}$):
  \begin{align}
    P_Q(w_1, \dots, w_b \mid x, y, z, h; J) &= \prod_{i=1}^b Q_{t_0+i-1}(w_i \mid h \circ w_{<i}), \label{eq:interval-complete} \\
    P_Q(w_{<\tau}, \bot_\tau \mid x, y, z, h; J) &= \left(\prod_{i=1}^{\tau-1} Q_{t_0+i-1}(w_i \mid h \circ w_{<i})\right) \delta_{Q, t_0+\tau-1}(h \circ w_{<\tau}). \label{eq:interval-stopped}
  \end{align}
  We denote the halting probabilities of $P_{R_k}$ ($k \in \{0, a, 2a\}$) and $P_{K_a}$ on $J$ by
  \begin{align*}
    \pi_k(x, y, z, h; J) &= \sum_{\tau=1}^b \sum_{w_{<\tau}} P_{R_k}(w_{<\tau}, \bot_\tau \mid x, y, z, h; J), \\
    P_{\mathrm{stop}}(x, y, z, h; a, J) &= \sum_{\tau=1}^b \sum_{w_{<\tau}} P_{K_a}(w_{<\tau}, \bot_\tau \mid x, y, z, h; J).
  \end{align*}
\end{definition}

\begin{remark}
  For a fixed parameter $a$, we write $R_0, R_a, R_{2a}$ for the weak, intermediate, and strong slot subdistributions (all damped by $H_{2a}$). Note that for another parameter $a' = 2a$, its intermediate slot subdistribution $R_{a'}$ (damped by $H_{4a}$) is not equal to the strong slot subdistribution $R_{2a} = K_{2a}$ of parameter $a$; since these two scales do not use the $R$-notation simultaneously, no ambiguity arises.
\end{remark}

Here we show that the intermediate distribution is smaller than our goal distribution point by point, slot by slot. Thus we can have the ability to split the process of sampling from the goal distribution into sampling from the intermediate distribution and then fixing.

\begin{proposition}
  \label{prop:ra-le-ka}
  Fix $a \in \{1, 2, 4, \dots\}$, a slot $t \in [n]$, and a supported prefix $h' \in \{0,1\}^{t-1}$. For every $w \in \{0, 1\}$,
  \begin{equation}\begin{aligned}
    R_a(w) = \sqrt{R_0(w)\, R_{2a}(w)} \\ 0 \le R_a(w) \le K_a(w).
  \end{aligned}\end{equation}
  Consequently, the halting probabilities $f_a$ and $d_a$ satisfy
  \begin{equation}
    \label{eq:repair-decomp}
    f_a = d_a + \big(K_a(0) - R_a(0)\big) + \big(K_a(1) - R_a(1)\big),
  \end{equation}
  with $0\le K_a(w) - R_a(w) \le 1$ for each $w \in \{0, 1\}$.
\end{proposition}

\begin{proof}
  For $w \notin S$, we have $R_0(w) = R_a(w) = R_{2a}(w) = 0$ by \cref{def:scaled-stopped-laws}. Since $K_a(w)\ge 0$, we have $R_a(w)\le K_a(w)$. For $w \in S$, we have
  \[
    R_0(w)\, R_{2a}(w) = \big(G_w H_{2a}(w)\big) \left(G_w H_{2a}(w) \left(\frac{p_w}{q_w}\right)^a\right) = R_a(w)^2,
  \]
  yielding $R_a(w) = \sqrt{R_0(w)\, R_{2a}(w)}$. 
  
  Next, let $u = (p_w / q_w)^{a/2} > 0$. By the AM-GM inequality, $u + u^{-1} \ge 2$, and hence
  \[
    (u^2 + u^{-2}) - (u + u^{-1}) = (u + u^{-1} - 2)(u + u^{-1} + 1) \ge 0.
  \]
  Since $0\le r\le 1$, $0 \le r^{128a^2} \le r^{32a^2} \le 1$ and hence
  \[
    0 \le H_{2a}(w) = \frac{2\, r^{128a^2}}{u^2 + u^{-2}} \le \frac{2\, r^{32a^2}}{u + u^{-1}} = H_a(w) \le 1.
  \]
  When $a = 1$, it follows that $R_1(w) = G_w H_2(w) (p_w / q_w)^{1/2} = p_w H_2(w) \le p_w = K_1(w)$; when $a \ge 2$, we obtain $R_a(w) = G_w H_{2a}(w) (p_w / q_w)^{a/2} \le G_w H_a(w) (p_w / q_w)^{a/2} = K_a(w)$. 
  
  Since $f_a+R_a(0)+R_a(1) = d_a+K_a(0)+K_a(1) = 1$, it yields~\eqref{eq:repair-decomp}.
\end{proof}

We then show that we can bound the probability of halting, so that our fix process can run reasonably.

\begin{proposition}
  \label{prop:slot-halt-ratio}
  Fix $a \in \{1, 2, 4, \dots\}$, a slot $t \in [n]$, and a supported prefix $h' \in \{0,1\}^{t-1}$, and write $F = F(p, q)$. For every $k \in \{0, a, 2a\}$,
  \begin{equation}
    \label{eq:fk-two-sided}
    (1 - e^{-20}) \min\{1, 4a^2 F\} \le f_k \le \min\{1, 180 a^2 F\},
  \end{equation}
  and for $a \ge 2$, 
  \[
    (1 - e^{-20}) \min\{1, a^2 F\} \le d_a \le \min\{1, 45 a^2 F\}
  \]
\end{proposition}
\begin{proof}
  We first unify the lemmas we need to prove. Set $A\in\{a,2a\}$, $s\in\{0,1/2,1\}$, $h_s(u) = \frac{2e^{su}}{e^u + e^{-u}}$ and $\theta = A^2 F$. The formula 
  $$1 - r^{32A^2}\sum_{w \in S} G_w\, h_s\big(\frac{A}{2}\ln\frac{p_w}{q_w}\big)$$
  unifies $f_k$ when $A=2a, s=k/2a$ and $d_a$ when $A=a, s=1$. So it suffices to show that
  \[
    (1 - e^{-20}) \min\{1, \theta\} \le 1 - r^{32A^2}\sum_{w \in S} G_w\, h_s\!\left(\tfrac{A}{2}\ln\tfrac{p_w}{q_w}\right) \le \min\{1, 45\theta\}.
  \]

  For each $w \in \{0,1\}$, write $a_w = \sqrt{p_w}$ and $b_w = \sqrt{q_w}$. Then $G_w = a_w b_w$, $\ln(p_w/q_w) = 2\ln(a_w/b_w)$ for $w \in S$, and $2F = \sum_{w} (a_w - b_w)^2$.
  We can verify that for all $t \ge 1$, $t (\ln t)^2 \le (t-1)^2$ and $0 \le (t^2 - 1) - 2t \ln t \le (t-1)^2$.

  By symmetry between $a_w$ and $b_w$, setting $t = \max\{a_w, b_w\} / \min\{a_w, b_w\} \ge 1$ for each $w \in S$ gives
  \[
  a_w b_w \Bigl(\ln \frac{a_w}{b_w}\Bigr)^2 \le (a_w - b_w)^2
  \qquad\text{and}\qquad
  \Bigl|2a_w b_w \ln \frac{a_w}{b_w} - (a_w^2 - b_w^2)\Bigr| \le (a_w - b_w)^2.
  \]
  Summing the first bound over $w \in S$ and multiplying by $4$ yields
  \[
  \sum_{w \in S} G_w \Bigl(\ln \frac{p_w}{q_w}\Bigr)^2
  = 4 \sum_{w \in S} a_w b_w \Bigl(\ln \frac{a_w}{b_w}\Bigr)^2
  \le 4 \sum_{w \in S} (a_w - b_w)^2
  \le 4 \sum_{w} (a_w - b_w)^2
  = 8F.
  \]
  Observe that $\sum_{w} (a_w^2 - b_w^2) = \sum_{w} (p_w - q_w) = 0$, and for every $w \notin S$ at least one of $a_w, b_w$ is zero, so $|a_w^2 - b_w^2| = (a_w - b_w)^2$. Applying the triangle inequality gives
  \[
  \Bigl|\sum_{w \in S} G_w \ln \frac{p_w}{q_w}\Bigr|
  = \Bigl|\sum_{w \in S} \Bigl(2a_w b_w \ln \frac{a_w}{b_w} - (a_w^2 - b_w^2)\Bigr) - \sum_{w \notin S} (a_w^2 - b_w^2)\Bigr|
  \le \sum_{w} (a_w - b_w)^2
  = 2F.
  \]

  Next, we can verify that $|h_s(u) - 1 - su| \le 3u^2$ for all $s \in [0,1]$ and $u \in \mathbb{R}$ by Taylor's expansion.

  Finally, evaluating at $u_w = \frac{A}{2}\ln\frac{p_w}{q_w}$, recalling that $\sum_{w \in S} G_w = r$, and applying the inequation above gives
  \begin{align*}
  \Bigl|\sum_{w \in S} G_w h_s(u_w) - r\Bigr|
  &\le s\Bigl|\sum_{w \in S} G_w u_w\Bigr| + 3\sum_{w \in S} G_w u_w^2 \\
  &= \frac{sA}{2}\Bigl|\sum_{w \in S} G_w \ln\frac{p_w}{q_w}\Bigr| + \frac{3A^2}{4}\sum_{w \in S} G_w \Bigl(\ln\frac{p_w}{q_w}\Bigr)^2 \\
  &\le sAF + 6A^2F \le 7\theta \le 12\theta,
  \end{align*}
  where the last line uses $s \in [0,1]$ and $A \ge 1$.

  Since $r = 1 - F \le e^{-F}$ and $1 + 12\theta \le e^{12\theta}$, we obtain $r^{32A^2}\sum_{w \in S} G_w\, h_s\big(\frac{A}{2}\ln\frac{p_w}{q_w}\big) \le e^{-32\theta}(1 + 12\theta) \le e^{-20\theta}$, which implies the lower bound $1 - e^{-20\theta} \ge (1 - e^{-20})\min\{1, \theta\}$. For the upper bound, non-negativity gives $\le 1$, while $1 - r^{32A^2}(r - 12\theta) \le (1 - r^{32A^2 + 1}) + 12\theta \le (32A^2 + 1)F + 12\theta \le 45\theta$.
\end{proof}

%have not simplified.TODO

\begin{proposition}
  \label{prop:interval-halt-order}
  Fix $a \in \{1, 2, 4, \dots\}$, a contiguous slot interval $J \subseteq [n]$ of length $b = |J| \ge 1$, and a supported starting state $(x, y, z, h)$ with $h \in \{0,1\}^{\min J - 1}$. The halting probabilities $\pi_k = \pi_k(x, y, z, h; J)$ ($k \in \{0, a, 2a\}$) satisfy
  \[
    \pi_0 = \Theta(\pi_a) = \Theta(\pi_{2a});
  \]
  specifically, $\pi_{k'} \le 32\, \pi_k$ for all $k, k' \in \{0, a, 2a\}$.
\end{proposition}
\begin{proof}
  Let $J = \{t_0, \dots, t_0 + b - 1\}$ and $A = 2a \ge 2$, and fix $k, k' \in \{0, a, 2a\}$. At any slot $t \in J$ and supported prefix $h' \in \{0,1\}^{t-1}$, let $\widetilde{R}_k = \big(R_k(0), R_k(1), f_k\big)$ denote the single-slot distribution on $\{0, 1, \bot\}$. We claim that
  \begin{equation}
    \label{eq:one-step-kl-rk}
    (\ln 2)\, D(\widetilde{R}_k \Vert \widetilde{R}_{k'}) \le 15\, f_k.
  \end{equation}
  Indeed, if $F = F(p, q) = 0$, then $p = q$ and $\widetilde{R}_k = \widetilde{R}_{k'}$, so both sides of~\eqref{eq:one-step-kl-rk} vanish. Suppose $F > 0$. By~\eqref{eq:fk-two-sided}, $f_k, f_{k'} > 0$ with $f_k / f_{k'} \le \frac{45}{1 - e^{-20}} < 64$, and $\supp(R_k) = S = \supp(R_{k'})$ with $R_k(w) / R_{k'}(w) = (p_w / q_w)^{(k - k')/2}$ on $S$, so
  \[
    (\ln 2)\, D(\widetilde{R}_k \Vert \widetilde{R}_{k'})
    = \frac{k - k'}{2} \sum_{w \in S} R_k(w) \ln \frac{p_w}{q_w} + f_k \ln \frac{f_k}{f_{k'}}.
  \]
  Write $R_k(w) = r^{32A^2} G_w\, h_{k/A}(u_w)$ with $u_w = \frac{A}{2}\ln(p_w / q_w)$ as in the proof of \cref{prop:slot-halt-ratio}. Since $h_{k/A}(0) = 1$ and $|h_{k/A}'(u)| \le 4$, we have $|h_{k/A}(u_w) - 1| \le 4|u_w| = 2A \big|\ln(p_w / q_w)\big|$. Using $|k - k'| \le A$, $r \le e^{-F}$, and the two log-ratio moment bounds established in the proof of \cref{prop:slot-halt-ratio}, we bound
  \begin{align*}
    \left|\frac{k - k'}{2} \sum_{w \in S} R_k(w) \ln \frac{p_w}{q_w}\right|
    &\le \frac{A}{2}\, r^{32A^2} \left(\left|\sum_{w \in S} G_w \ln \frac{p_w}{q_w}\right| + 2A \sum_{w \in S} G_w \left(\ln \frac{p_w}{q_w}\right)^2\right) \\
    &\le \frac{A}{2}\, e^{-32 A^2 F}(2F + 16 A F) \le 9\theta e^{-32\theta},
  \end{align*}
  where $\theta = A^2 F = 4a^2 F > 0$. Since $\theta e^{-32\theta} \le \min\{1, \theta\}$ for all $\theta > 0$ (as $e^{-32\theta} \le 1$ on $(0, 1]$ and $\theta e^{-32\theta} \le (32e)^{-1} < 1$ on $(1, \infty)$),~\eqref{eq:fk-two-sided} implies $9\theta e^{-32\theta} \le \frac{9}{1 - e^{-20}}\, f_k \le 10\, f_k$. Adding $f_k \ln(f_k / f_{k'}) \le (\ln 64)\, f_k < 5\, f_k$ establishes~\eqref{eq:one-step-kl-rk}.

  Now notice that any prefix $h \circ w_{<i}$ reached with positive probability under $P_{R_k}$ satisfies $p_{t_0+s-1}(w_s \mid h \circ w_{<s}) > 0$ for all $s < i$ and is therefore supported. Writing $\rho_{k,i}(w_{<i}) = \prod_{s=1}^{i-1} R_{k, t_0+s-1}(w_s \mid h \circ w_{<s})$ for the probability that $P_{R_k}$ reaches step $i$ with prefix $w_{<i}$, expanding $D(P_{R_k} \Vert P_{R_{k'}})$ over~\eqref{eq:interval-complete}--\eqref{eq:interval-stopped} by the chain rule across $i = 1, \dots, b$ and applying~\eqref{eq:one-step-kl-rk} yields
  \begin{align*}
    (\ln 2)\, D(P_{R_k} \Vert P_{R_{k'}})
    &= \sum_{i=1}^b \sum_{w_{<i} \in \{0,1\}^{i-1}} \rho_{k,i}(w_{<i})\, (\ln 2)\, D\big(\widetilde{R}_{k, t_0+i-1}(\cdot \mid h \!\circ\! w_{<i}) \big\Vert \widetilde{R}_{k', t_0+i-1}(\cdot \mid h \!\circ\! w_{<i})\big) \\
    &\le 15 \sum_{i=1}^b \sum_{w_{<i} \in \{0,1\}^{i-1}} \rho_{k,i}(w_{<i})\, f_{k, t_0+i-1}(h \circ w_{<i})
    = 15\, \pi_k.
  \end{align*}
  Applying \cref{lem:hellinger-kl}(iii) to the halting event $E_{\mathrm{halt}} = \{(w_{<\tau}, \bot_\tau) : \tau \in [b],\, w_{<\tau} \in \{0,1\}^{\tau-1}\}$ under $P = P_{R_k}$ and $Q = P_{R_{k'}}$ gives $\pi_{k'} \le 2\pi_k + (2\ln 2)\, D(P_{R_k} \Vert P_{R_{k'}}) \le 32\, \pi_k$.
\end{proof}

\subsection{The Weak Stopped-Prefix Sampler \texorpdfstring{$\SampleRzero(a, \mathrm{interval})$}{Sample\_R0(a, interval)}}
\label{sec:sample-r0}

Before constructing the intermediate sampler $\SampleRa$, we show how to sample from the weak stopped-prefix distribution $P_{R_0}(\cdot \mid x, y, z, h; J)$ at any scale $a \in \{1, 2, 4, \dots\}$ and on any contiguous slot interval $J = \{t_{\mathrm{start}}, \dots, t_{\mathrm{end}}\} \subseteq [n]$ of length $b = |J| \ge 1$ using $\Locator$ (\cref{thm:locator}). At each slot $t \in J$ and bit prefix $h' \in \{0,1\}^{t-1}$, recall from \cref{def:scaled-stopped-laws} that for $w \in S = \{w \in \{0,1\} : p_w q_w > 0\}$,
\[
  R_0(w) = G_w H_{2a}(w) = \sqrt{p_w q_w} \cdot r^{128a^2} \cdot \frac{2\, p_w^a q_w^a}{p_w^{2a} + q_w^{2a}}.
\]

Recall that \cref{thm:locator} shows alphabet size is irrelevant to the communication complexity, and the last 2 terms in this product are less than $1$. Therefore, we can construct some auxiliary messages whose distribution matches the latter two terms of the product, and then discard these auxiliary messages at the end to obtain $w$ which satisfies $P_{R_0}$.

We can construct an augmented tuple $(w, u, c)$ at each slot. Once $u$ and $c$ show it halts, $\Locator$ halts; o.w., we throw $u$ and $c$. $w \in \{0,1\}$ is the actual communication bit we want to obtain directly from $\Locator$. Since the sender owns $p_w$ and the receiver owns $q_w$, $\Locator$ can sample this bit easily. $u \in \{0,1\}^{128a^2}$ consists of $128a^2$ independent trash bits drawn from the same slot distribution as $w$. Each copy of $u$ halts with probability $1-\sum\sqrt{p_w q_w}=1-r$. Thus every copy successfully samples with probability $r^{128a^2}$, which gives the second correction factor of our product. $c$ is drawn from an exponential distribution with rate $p_w^{2a}$ on the sender's side and $q_w^{2a}$ on the receiver's side. Let $\lambda = p_w^{2a}$ and $\lambda'= q_w^{2a}$. The probability that $c$ does not halt is
\[
  \int_0^\infty \sqrt{(\lambda e^{-\lambda \xi})(\lambda' e^{-\lambda'\xi})}\,\mathrm{d}\xi
  = \frac{2\sqrt{\lambda\lambda'}}{\lambda+\lambda'}
  = \frac{2\, p_w^a q_w^a}{p_w^{2a} + q_w^{2a}}
\]
So it provides the third correction factor.

By feeding these locally defined distributions over the 3-tuple $(w, u, c)$ into $\Locator$ and projecting the output back onto the primary bit $w$, we gain the sampler of $P_{R_0}$.

However, the bad news is that $\Locator$ does not support continuous distributions, but $c$ is sampled from an exponential distribution. So we have the following lemma for converting the distribution of $c$ into a discrete distribution.

\begin{lemma}
\label{lem:hyperbolic-damping}
Let $\mathcal{R} \subset (0, 1]$ be a nonempty finite set containing all rate parameters of the exponential distributions that may be used. Then there exist a finite alphabet $\Omega_{\mathcal{R}}$ of size $|\Omega_{\mathcal{R}}| \le \frac{|\mathcal{R}|(|\mathcal{R}|+1)}{2} + 1$ and a family of probability distributions $\{M_{\lambda}\}_{\lambda \in \mathcal{R}}$ supported on $\Omega_{\mathcal{R}}$, such that
\[
  \sum_{c \in \Omega_{\mathcal{R}}} \sqrt{M_{\lambda}(c)\, M_{\lambda'}(c)}
  = \frac{2\sqrt{\lambda\lambda'}}{\lambda + \lambda'}
  \qquad \forall \lambda, \lambda' \in \mathcal{R}.
\]
\end{lemma}

The lemma is obviously proved by Carath\'eodory's theorem. So we move this proof to \cref{app:hyperbolic-damping}.

Because $\mathcal{X}$, $\mathcal{Y}$, and $\{0,1\}^{t-1}$ are finite, at each slot $t \in J$ the set of all rate parameters that may arise,
\[
  \mathcal{R}_t = \{1\} \cup \Big\{p_t(w \mid h')^{2a} > 0,\, q_t(w \mid h')^{2a} > 0 : x' \in \mathcal{X},\, y' \in \mathcal{Y},\, h' \in \{0,1\}^{t-1},\, w \in \{0,1\}\Big\},
\]
is a publicly known finite subset of $(0, 1]$. Applying \cref{lem:hyperbolic-damping} to $\mathcal{R}_t$, Alice and Bob deterministically fix the same finite alphabet $\Omega_{\mathcal{R}_t}$ and discrete distributions $\{M_\lambda\}_{\lambda \in \mathcal{R}_t}$ for the third coordinate $c$ with zero communication. Feeding the resulting discrete distributions over $(w, u, c) \in \{0, 1\} \times \{0, 1\}^{128a^2} \times \Omega_{\mathcal{R}_t}$ into $\Locator$ and projecting back onto the primary bit $w$ yields the weak sampler $\SampleRzero(a, J)$ (\cref{prot:sample-r0}).

\begin{protocol}[H]
  \caption{The Weak Stopped-Prefix Sampler $\SampleRzero(a, J)$}
  \label{prot:sample-r0}
  \begin{protocolio}
    \item[Common Input.] A dyadic scale $a \in \{1, 2, 4, \dots\}$, a contiguous slot interval $J = \{t_{\mathrm{start}}, \dots, t_{\mathrm{end}}\} \subseteq [n]$ of length $b=|J|\ge 1$, the original public tape $z$, and a supported starting prefix $h \in \{0,1\}^{t_{\mathrm{start}} - 1}$.
    \item[Private Inputs.] Alice holds $x \in \mathcal{X}$, and Bob holds $y \in \mathcal{Y}$.
    \item[Common Output.] A record $R$ distributed according to $P_{R_0}(\cdot \mid x, y, z, h; J)$.
  \end{protocolio}
  \begin{protocolsteps}
    \item \textbf{Local Augmented Slot Distributions.} For each step $i \in [b]$ and slot $t=t_{\mathrm{start}}+i-1$, let $\big(\Omega_{\mathcal{R}_t}, \{M_\lambda\}_{\lambda \in \mathcal{R}_t}\big)$ be the canonical finite alphabet and distribution family given by \cref{lem:hyperbolic-damping} for $\mathcal{R}_t$, and set $\Omega_i = \{0, 1\} \times \{0, 1\}^{128a^2} \times \Omega_{\mathcal{R}_t}$. For any prior augmented prefix $\tilde{w}_{<i} \in \Omega_1 \times \dots \times \Omega_{i-1}$ with primary bit projection $w_{<i} \in \{0,1\}^{i-1}$, let $p = p_t(\cdot \mid h \circ w_{<i})$ and $q = q_t(\cdot \mid h \circ w_{<i})$ be the active speaker's and receiver's slot distributions, and define
    \begin{align*}
      P^{\mathrm{aug}}_i(w, u, c \mid \tilde{w}_{<i}) &= p_w \left(\prod_{s=1}^{128a^2} p_{u_s}\right) M_{\lambda_p(w)}(c), \\
      Q^{\mathrm{aug}}_i(w, u, c \mid \tilde{w}_{<i}) &= q_w \left(\prod_{s=1}^{128a^2} q_{u_s}\right) M_{\lambda_q(w)}(c),
    \end{align*}
    where $\lambda_p(w) = p_w^{2a}$ if $p_w > 0$ and $1$ otherwise and $\lambda_q(w) = q_w^{2a}$ if $q_w > 0$ and $1$ otherwise. Set $(A_i, B_i) = (P^{\mathrm{aug}}_i, Q^{\mathrm{aug}}_i)$ if Alice speaks at slot $t$, and $(A_i, B_i) = (Q^{\mathrm{aug}}_i, P^{\mathrm{aug}}_i)$ if Bob speaks.
    \item \textbf{Location and Projection.} Let $P$ be the $b$-step process on $J$ with local distributions $(A_i,B_i)_{i=1}^b$. Draw $\widetilde{R}\gets\Locator(P)$ (\cref{prot:locator}).
    \begin{itemize}[leftmargin=1.2em, itemsep=2pt, topsep=2pt]
      \item If $\widetilde{R} = (\tilde{w}_1, \dots, \tilde{w}_b)$ completes all $b$ steps with $\tilde{w}_i = (w_i, u_i, c_i)$, halt and output $R \gets (w_1, \dots, w_b) \in \{0,1\}^b$.
      \item If $\widetilde{R} = (\tilde{w}_{<\tau}, \bot_\tau)$ halts at step $\tau \in [b]$ with $\tilde{w}_i = (w_i, u_i, c_i)$ ($i < \tau$), halt and output $R \gets (w_{<\tau}, \bot_\tau)$.
    \end{itemize}
  \end{protocolsteps}
\end{protocol}

\begin{theorem}[Weak Stopped-Prefix Sampler]
  \label{thm:sample-r0}
  Fix public randomness $Z = z$, a dyadic scale $a \in \{1, 2, 4, \dots\}$, a contiguous slot interval $J \subseteq [n]$ of length $b = |J| \ge 1$, and a supported starting state $(x, y, h)$ with $h \in \{0,1\}^{\min J - 1}$. The public-coin protocol $\SampleRzero(a, J)$ outputs a common record $R$ distributed according to $P_{R_0}(\cdot \mid x, y, z, h; J)$, with expected ideal cost
  \[
    O\Big(1 + \pi_0(x, y, z, h; J) \log(2 + b)\Big) = O\Big(1 + \pi_a(x, y, z, h; J) \log(2 + b)\Big)
  \]
\end{theorem}
\begin{proof}
  \textbf{Correctness:} Fix any step $i \in [b]$, slot $t = t_{\mathrm{start}} + i - 1$ and any augmented prefix $\tilde{w}_{<i}$ with primary bit projection $w_{<i}$. For $w \notin S$, we have $p_w q_w = 0$, so the sum over $(u, c) \in \{0,1\}^{128a^2} \times \Omega_{\mathcal{R}_t}$ vanishes and equals $R_{0, t}(w \mid h \circ w_{<i}) = 0$. For $w \in S$, factoring the product and applying \cref{lem:hyperbolic-damping} yields
  \begin{align*}
    &\sum_{u \in \{0,1\}^{128a^2}} \sum_{c \in \Omega_{\mathcal{R}_t}} \sqrt{A_i(w, u, c \mid \tilde{w}_{<i})\, B_i(w, u, c \mid \tilde{w}_{<i})} \\
    &\qquad = \sqrt{p_w q_w} \left(\sum_{u' \in \{0,1\}} \sqrt{p_{u'} q_{u'}}\right)^{128a^2} \sum_{c \in \Omega_{\mathcal{R}_t}} \sqrt{M_{p_w^{2a}}(c)\, M_{q_w^{2a}}(c)} \\
    &\qquad = G_w \cdot r^{128a^2} \cdot \frac{2\, p_w^a q_w^a}{p_w^{2a} + q_w^{2a}}
    = G_w H_{2a}(w)
    = R_{0, t}(w \mid h \circ w_{<i}).
  \end{align*}
  Consequently, the single-step halting probability is
  \begin{align*}
    F_i(\tilde{w}_{<i})
    &= 1 - \sum_{w \in \{0,1\}} \sum_{u, c} \sqrt{A_i(w, u, c \mid \tilde{w}_{<i})\, B_i(w, u, c \mid \tilde{w}_{<i})} \\
    &= 1 - \sum_{w \in \{0,1\}} R_{0, t}(w \mid h \circ w_{<i})
    = f_{0, t}(h \circ w_{<i}).
  \end{align*}
  Since $(A_i, B_i)$ depends on $\tilde{w}_{<i}$ only through the primary bit prefix $w_{<i}$, summing $P_{GH}$ over all auxiliary coordinates $(u_i, c_i)$ factors step by step: for every complete transcript $w = (w_1, \dots, w_b) \in \{0,1\}^b$,
  \[
    \sum_{(u_1, c_1), \dots, (u_b, c_b)} P_{GH}(\tilde{w}_1, \dots, \tilde{w}_b)
    = \prod_{i=1}^b R_{0, t_{\mathrm{start}}+i-1}(w_i \mid h \circ w_{<i})
    = P_{R_0}(w \mid x, y, z, h; J),
  \]
  and for every stopped prefix $(w_{<\tau}, \bot_\tau)$,
  \begin{align*}
    \sum_{(u_1, c_1), \dots, (u_{\tau-1}, c_{\tau-1})} P_{GH}(\tilde{w}_{<\tau}, \bot_\tau)
    &= \left(\prod_{i=1}^{\tau-1} R_{0, t_{\mathrm{start}}+i-1}(w_i \mid h \circ w_{<i})\right) f_{0, t_{\mathrm{start}}+\tau-1}(h \circ w_{<\tau}) \\
    &= P_{R_0}(w_{<\tau}, \bot_\tau \mid x, y, z, h; J).
  \end{align*}
  By \cref{thm:locator}, $\Locator$ outputs a common augmented record $\widetilde{R} \sim P_{GH}$, so projecting onto the primary bits outputs a common record $R \sim P_{R_0}(\cdot \mid x, y, z, h; J)$, and the halting probability of $\Locator$ is $\pi_{\mathrm{halt}} = \pi_0(x, y, z, h; J)$.

  \textbf{Communication Complexity:} By \cref{thm:locator}, the single invocation of $\Locator$ has expected ideal cost $O\big(1 + \pi_{\mathrm{halt}} \log(2 + b)\big) = O\big(1 + \pi_0(x, y, z, h; J) \log(2 + b)\big)$, and projecting $\widetilde{R}$ to $R$ requires no communication. By \cref{prop:interval-halt-order}, we have $\pi_0(x, y, z, h; J) = \Theta\big(\pi_a(x, y, z, h; J)\big)$. Combining the two yields the final expected ideal cost
  \[
    O\Big(1 + \pi_0(x, y, z, h; J) \log(2 + b)\Big) = O\Big(1 + \pi_a(x, y, z, h; J) \log(2 + b)\Big). \qedhere
  \]
\end{proof}

\subsection{The Intermediate Stopped-Prefix Sampler \texorpdfstring{$\SampleRa(a, \mathrm{interval})$}{Sample\_Ra(a, interval)}}
\label{sec:sample-ra-construction}

Fix public randomness $Z = z$, scale $a \in \{1, 2, 4, \dots\}$, parameter $M \ge 1$, and a contiguous slot interval $J = \{t_{\mathrm{start}}, \dots, t_{\mathrm{end}}\} \subseteq [n]$ of length $b = |J| \ge 2$ starting from a supported state $(x, y, h)$ with $h \in \{0,1\}^{t_{\mathrm{start}} - 1}$. Using the weak distribution sampler $\SampleRzero(a, J)$ and recursive access to $\Sample(2a, J')$ on the left and right sides of $J$ defined in \cref{sec:sample-protocol}, we construct $\SampleRa(a, J)$ to draw an exact shared record from $P_{R_a}(\cdot \mid x, y, z, h; J)$. We know that $\Sample(2a, J')$ is actually a strong distribution sampler for our scale parameter $a$. 

Roughly speaking, $\SampleRa(a, J)$ performs rejection sampling over two proposal sources. It draws a weak candidate from $P_{R_0}$ via $\SampleRzero(a, J)$ with high weight $64M$ or draws a strong candidate from $P_{R_{2a}} = P_{K_{2a}}$ with small weight $16/M$ by splitting $J$ into two halves and recursively calling $\Sample(2a, \cdot)$. Each candidate will pass through a two-stage acceptance filter. First, we adjust the terminal completion or halting factor to $P_{R_a}$. Second, we reweight the emitted prefix to the geometric mean by $\HypCoin$ in \cref{thm:hyperbolic-coin} so that by \cref{prop:ra-le-ka} we gain $P_{R_a}$.

Both the first filter in $\SampleRa$ and the single-slot steps in $\Sample(a, J)$ require Alice and Bob to sample a shared outcome from $2$ or $3$ choices whose weights depend on both $p$ and $q$. Since all weights we use are smooth functions of $(\sqrt{p_0}, \sqrt{p_1}, \sqrt{q_0}, \sqrt{q_1})$, they can do this simply by exchanging the binary expansions of these four numbers bit by bit.

\begin{lemma}[Single-Slot Sampling]
\label{lem:single-slot}
Suppose at a slot $t$, one party holds $p=(p_0,p_1)$ and the other holds $q=(q_0,q_1)$, and write $z = (\sqrt{p_0}, \sqrt{p_1}, \sqrt{q_0}, \sqrt{q_1}) \in [0,1]^4$. Let $\ell \in \{2,3\}$, and let $m_1, \dots, m_\ell : [0,1]^4 \to \mathbb{R}_{\ge 0}$ be known functions, each of which is $L$-Lipschitz with $L \ge 1$ for the $\infty$-norm, i.e., 
$$\forall z, z' \in [0,1]^4, |m_j(z) - m_j(z')| \le L \cdot \max_{i \in [4]} |z_i - z'_i|.$$ Whenever the total weight $d := \sum_{j=1}^\ell m_j(z) > 0$, there is a public-coin protocol $\Pi_{\mathrm{slot}}$ that outputs a shared index $j \in [\ell]$ with probability $m_j(z)/d$, using $O(1 + \log(1 + L/d))$ bits of communication in expectation.
\end{lemma}

\begin{remark}
  This protocol does not need an equality check, i.e., it runs in the standard model of communication.
\end{remark}

\begin{proof}[Proof of \cref{lem:single-slot}]
Alice and Bob draw a shared threshold $U \sim \mathrm{Unif}(0,1)$ from public randomness. Their goal is to find the unique $j \in [\ell]$ such that $S_{j-1} < Ud < S_j$, where $S_j := \sum_{i=1}^j m_i$ (with $S_0 = 0$ and $S_\ell = d$).

To do this, they exchange the binary expansions of $\sqrt{p_0}, \sqrt{p_1}, \sqrt{q_0}, \sqrt{q_1} \in [0,1]$ from the most significant bit to the least significant bit, sending $4$ bits per round (the leading integer bit in round $0$, and the $r$-th fractional bit in round $r \ge 1$). After round $r$, both parties know each of the four variables to within $2^{-r}$. Because each $m_i$ is $L$-Lipschitz and $\ell \le 3$, they can enclose $Ud$ and every $S_j$ in common intervals of length at most $3L \cdot 2^{-r}$. They stop at the first round $r$ in which the interval for $Ud$ is disjoint from the intervals for all boundaries $S_1, \dots, S_{\ell-1}$, and output the corresponding index $j$.

Since $d > 0$ and $\Pr[Ud \in \{S_1, \dots, S_{\ell-1}\}] = 0$, the protocol stops almost surely and outputs $j$ with probability $(S_j - S_{j-1})/d = m_j/d$. Moreover, it continues past round $r$ only if $|Ud - S_j| \le 6L \cdot 2^{-r}$ for some $j \in [\ell-1]$. Since $U$ is uniform on $[0,1]$, a union bound over at most two boundaries bounds this probability by $\min\{1, 24L \cdot 2^{-r}/d\}$. Summing over $r \ge 0$ gives $O(1 + \log(1 + L/d))$ expected bits.
\end{proof}

\begin{corollary}
\label{cor:single-slot-weights}
For $a \ge 1$ and $k \in \{0, 2a\}$, Alice and Bob can run $\Pi_{\mathrm{slot}}$ to sample from each of the following weight tuples using $O(1 + \log a + \log(1 + 1/d))$ expected bits (where $d$ is the total weight):
\begin{enumerate}
    \item $(f_a, \, 64f_k - f_a)$ whenever $f_k > 0$ (with $d = 64f_k$);
    \item $(d_a, \, K_a(0), \, K_a(1))$ (with $d = 1$);
    \item $(d_a, \, K_a(0) - R_a(0), \, K_a(1) - R_a(1))$ whenever $f_a > 0$ (with $d = f_a$).
\end{enumerate}
\end{corollary}

\begin{proof}
By Lemma~\ref{lem:single-slot}, it suffices to check that $K_a(w)$ and $R_k(w)$---and hence $d_a = 1 - K_a(0) - K_a(1)$ and $f_k = 1 - R_k(0) - R_k(1)$---are $O(a^2)$-Lipschitz in $(\sqrt{p_0}, \sqrt{p_1}, \sqrt{q_0}, \sqrt{q_1})$. For $a = 1$, $K_1(w) = (\sqrt{p_w})^2$ is $2$-Lipschitz. Every other $K_a(w)$ and $R_k(w)$ has the form $r^{32A^2}\psi(x,y)$, where $A \in \{a, 2a\}$, $r = \min\{1, \sqrt{p_0q_0} + \sqrt{p_1q_1}\}$, and $\psi(x,y) = xy\, h_s(A \ln(x/y))$ for $s \in \{0, 1/2, 1\}$ (extended by $0$ when $xy = 0$). Since $|h_s| \le 2$ and $|h_s'| \le 4$, a direct calculation gives $|\psi| \le 2$ and $|\partial_x \psi|, |\partial_y \psi| \le 2 + 4A$, while $r^{32A^2}$ is $O(A^2)$-Lipschitz. To ensure non-negativity on $[0,1]^4$, we replace each weight $m_j(z)$ by $\max\{0,m_j(z)\}$. By the product rule, all three weight tuples above are $O(A^2) = O(a^2)$-Lipschitz on $[0,1]^4$, yielding an expected cost of $O(1 + \log(1 + a^2/d)) = O(1 + \log a + \log(1 + 1/d))$ bits.
\end{proof}

Now we present $\SampleRa(a, J)$. Since the protocol needs recursion, for readability, we prove its correctness and complexity in \cref{sec:sample-ra} after the $\Sample$ protocol.

\begin{protocol}[H]
  \caption{The Intermediate Stopped-Prefix Sampler $\SampleRa(a, J)$}
  \label{prot:sample-ra}
  \begin{protocolio}
    \item[Common Input.] A dyadic scale $a \in \{1, 2, 4, \dots\}$, a parameter $M\ge 1$, a contiguous slot interval $J = \{t_{\mathrm{start}}, \dots, t_{\mathrm{end}}\} \subseteq [n]$ of length $b=|J|\ge 2$, the original public tape $z$, and a supported starting prefix $h \in \{0,1\}^{t_{\mathrm{start}} - 1}$.
    \item[Private Inputs.] Alice holds $x \in \mathcal{X}$, and Bob holds $y \in \mathcal{Y}$.
    \item[Common Output.] A record $R$ distributed according to $P_{R_a}(\cdot \mid x, y, z, h; J)$.
  \end{protocolio}
  \begin{protocolsteps}
    \item \textbf{Proposal Selection and Candidate Generation.} Using shared public randomness, draw $k \in \{0, 2a\}$ with $\Pr[k = 0] = \frac{64M}{64M + 16/M}$ and $\Pr[k = 2a] = \frac{16/M}{64M + 16/M}$.
    \begin{itemize}[leftmargin=1.2em, itemsep=2pt, topsep=2pt]
      \item If $k = 0$, we execute $\SampleRzero(a, J)$ starting from prefix $h$ to obtain a common candidate record $R_{\mathrm{cand}} \sim P_{R_0}(\cdot \mid x, y, z, h; J)$.
      \item If $k = 2a$, we set $m \gets \lceil b / 2 \rceil$, $J_L \gets \{t_{\mathrm{start}}, \dots, t_{\mathrm{start}} + m - 1\}$, and $J_R \gets \{t_{\mathrm{start}} + m, \dots, t_{\mathrm{end}}\}$. Execute $\Sample(2a, J_L)$ starting from prefix $h$ to obtain $R_L$.
      \begin{itemize}[leftmargin=1.2em, itemsep=2pt, topsep=2pt]
        \item If $R_L = (w_{<\tau}, \bot_\tau)$ halts at relative step $\tau \in [m]$, set $R_{\mathrm{cand}} \gets (w_{<\tau}, \bot_\tau)$.
        \item Otherwise ($R_L = w_L \in \{0,1\}^m$ completes $J_L$), execute $\Sample(2a, J_R)$ starting from prefix $h \circ w_L$ to obtain $R_R$: if $R_R = (w'_{<\tau'}, \bot_{\tau'})$ halts at relative step $\tau' \in [b - m]$, set $R_{\mathrm{cand}} \gets (w_L \circ w'_{<\tau'}, \bot_{m + \tau'})$; if $R_R = w_R \in \{0,1\}^{b - m}$ completes $J_R$, set $R_{\mathrm{cand}} \gets w_L \circ w_R \in \{0,1\}^b$.
      \end{itemize}
    \end{itemize}
    \item \textbf{First Filter.}
    \begin{itemize}[leftmargin=1.2em, itemsep=2pt, topsep=2pt]
      \item If $R_{\mathrm{cand}} = w \in \{0,1\}^b$ completes $J$, throw a public coin of bias $1/64$. If it is tails, discard $R_{\mathrm{cand}}$ and restart at Step~1. Otherwise, $R_{\mathrm{cand}}$ remains for the next step.
      \item If $R_{\mathrm{cand}} = (w_{<\tau}, \bot_\tau)$ halts at slot $t^* = t_{\mathrm{start}} + \tau - 1$, execute $\Pi_{\mathrm{slot}}$ (\cref{cor:single-slot-weights}(1)) at $(t^*, h \circ w_{<\tau})$ on weights $(f_a,\, 64 f_k - f_a)$. W.p. $(64f_k-f_a) / (64 f_k)$, discard $R_{\mathrm{cand}}$ and restart at Step~1. Otherwise, $R_{\mathrm{cand}}$ remains for the next step.
    \end{itemize}
    \item \textbf{Second Filter.} Let $w_{\mathrm{emit}} = (w_1, \dots, w_s) \in \{0,1\}^s$ ($0 \le s \le b$) be the emitted bit prefix of $R_{\mathrm{cand}}$. Let $t_i = t_{\mathrm{start}} + i - 1$. Alice and Bob locally compute their factors of $\Lambda(w_{\mathrm{emit}}) = \Lambda_A \Lambda_B = \prod_{i=1}^s \big(p_{t_i}(w_i \mid h \circ w_{<i}) / q_{t_i}(w_i \mid h \circ w_{<i})\big)^{a/2}$ (setting $\Lambda_A = \Lambda_B = 1$ when $s = 0$):
    \begin{align}
      \Lambda_A &= \left(\prod_{\substack{i \in [s] :\\ t_i \text{ Alice-owned}}} p_{t_i}(w_i \mid h \circ w_{<i})^{a/2}\right) \left(\prod_{\substack{i \in [s] :\\ t_i \text{ Bob-owned}}} q_{t_i}(w_i \mid h \circ w_{<i})^{-a/2}\right), \label{eq:lambda-split} \\
      \Lambda_B &= \left(\prod_{\substack{i \in [s] :\\ t_i \text{ Bob-owned}}} p_{t_i}(w_i \mid h \circ w_{<i})^{a/2}\right) \left(\prod_{\substack{i \in [s] :\\ t_i \text{ Alice-owned}}} q_{t_i}(w_i \mid h \circ w_{<i})^{-a/2}\right). \nonumber
    \end{align}
    Both parties execute $\HypCoin(\Lambda_A, \Lambda_B; M)$ (\cref{thm:hyperbolic-coin}) to obtain a common bit $B \in \{0, 1\}$ with $\Pr[B = 1] = \frac{\Lambda(w_{\mathrm{emit}})}{M + \Lambda(w_{\mathrm{emit}})^2 / (4M)}$. If $B = 1$, halt and output $R \gets R_{\mathrm{cand}}$; if $B = 0$, discard $R_{\mathrm{cand}}$ and restart at Step~1.
  \end{protocolsteps}
\end{protocol}

\begin{theorem}[Intermediate Stopped-Prefix Sampler]
  \label{thm:sample-ra}
  Let $M \ge 1$ be an adjustable parameter, let $a \in \{1, 2, 4, \dots\}$ be a scale parameter, and let $J \subseteq [n]$ be a contiguous slot interval of length $b = |J| \ge 2$ starting from a supported state $(x, y, z, h)$. Suppose that for every contiguous subinterval $J' \subseteq J$ of length $1 \le |J'| \le \lceil b/2 \rceil$ and every supported prefix $h' \in \{0,1\}^{\min J' - 1}$, $\Sample(2a, J')$ is a public-coin protocol that outputs a common record under distribution $P_{K_{2a}}$. Then $\SampleRa(a, J)$ (\cref{prot:sample-ra}) satisfies:
  \begin{enumerate}
    \item \emph{Correctness:} Alice and Bob output the same record $R$ distributed according to $P_{R_a}(\cdot \mid x, y, z, h; J)$.
    \item \emph{Non-recursive Ideal Cost:} Excluding the internal cost of subroutine calls to $\Sample(2a, \cdot)$, the expected ideal cost of $\SampleRa(a, J)$ is
    \[
      O_M\!\Big(a \big(1 + \pi_a \log(2 + b)\big)\Big),
    \]
    where $\pi_a = \pi_a(x, y, z, h; J)$.
    \item \emph{Recursive Call Cost:} During an execution of $\SampleRa(a, J)$, the expected number of recursive invocations of $\Sample(2a, \cdot)$ is $O(1/M)$, and the expected sum of the halting probabilities $P_{\mathrm{stop}}(x, y, z, h'; 2a, J')$ across all invoked subcalls $\Sample(2a, J')$ is $O(\pi_a / M)$, with implied constants absolute and independent of $M$, $a$, and $b$.
  \end{enumerate}
\end{theorem}

\subsection{The Exact Interval Sampler \texorpdfstring{$\Sample(a, \mathrm{interval})$}{Sample(a, interval)}}
\label{sec:sample-protocol}

With the powerful $\SampleRa$ (\cref{thm:sample-ra}) and the single-slot sampling protocol $\Pi_{\mathrm{slot}}$ (\cref{lem:single-slot,cor:single-slot-weights}), we now have the ability to construct the interval sampler $\Sample(a, J)$. Fix a sufficiently large $M = M_0 \ge 1$ so that the recursive call overhead in \cref{thm:sample-ra}(3) contracts by at least a factor of $1/2$ across successive scales.

Whenever only a single slot remains, $\Sample(a, J)$ samples directly from $(d_a, K_a(0), K_a(1))$ via $\Pi_{\mathrm{slot}}$ (\cref{cor:single-slot-weights}(2)). When at least two slots remain, it invokes $\SampleRa(a, \cdot)$ to draw an intermediate stopped prefix; if a halt occurs at some slot $t^*$ (so $f_a > 0$), it repairs that slot via~\eqref{eq:repair-decomp} by running $\Pi_{\mathrm{slot}}$ (\cref{cor:single-slot-weights}(3)) on $\big(d_a, K_a(0) - R_a(0), K_a(1) - R_a(1)\big)$, either halting or appending the repaired bit and continuing on the remaining suffix. The complete protocol is given in \cref{prot:sample-interval} and characterized by \cref{thm:sample-interval}.

\begin{protocol}[H]
  \caption{The Interval Sampling Protocol $\Sample(a, J)$}
  \label{prot:sample-interval}
  \begin{protocolio}
    \item[Common Input.] A dyadic scale $a \in \{1, 2, 4, \dots\}$, a contiguous slot interval $J = \{t_{\mathrm{start}}, \dots, t_{\mathrm{end}}\} \subseteq [n]$ of length $b=|J|\ge 1$, the original public tape $z$, a supported starting prefix $h \in \{0,1\}^{t_{\mathrm{start}} - 1}$, and the fixed constant $M_0$.
    \item[Private Inputs.] Alice holds $x \in \mathcal{X}$, and Bob holds $y \in \mathcal{Y}$.
    \item[Common Output.] A record $R$ distributed according to $P_{K_a}(\cdot \mid x, y, z, h; J)$.
  \end{protocolio}
  \begin{protocolsteps}
    \item \textbf{Initialization.} Both parties initialize the common slot pointer $t \gets t_{\mathrm{start}}$, the accumulated interval prefix $w_{\mathrm{acc}} \gets \varnothing$, and the current protocol history $h_{\mathrm{cur}} \gets h$.
    \item \textbf{Prefix Generation and Repair.} While $t \le t_{\mathrm{end}}$, let $J_{\ge t} = \{t, \dots, t_{\mathrm{end}}\}$ be the remaining suffix and proceed as follows.
    \begin{enumerate}[label=\textnormal{(\alph*)}, leftmargin=1.6em, itemsep=3pt, topsep=2pt]
      \item \textbf{Single Slot.} If $|J_{\ge t}|=1$, the active speaker locally computes $p = p_t(\cdot \mid h_{\mathrm{cur}})$ and the receiver locally computes $q = q_t(\cdot \mid h_{\mathrm{cur}})$. Both parties execute $\Pi_{\mathrm{slot}}$ (\cref{cor:single-slot-weights}(2)) on weights $\big(d_a,\, K_a(0),\, K_a(1)\big)$.
      \begin{itemize}[leftmargin=1.2em, itemsep=2pt, topsep=2pt]
        \item With probability $d_a$, return $(w_{\mathrm{acc}}, \bot_b)$.
        \item With probability $K_a(0)$, return $w_{\mathrm{acc}} \circ 0$.
        \item With probability $K_a(1)$, return $w_{\mathrm{acc}} \circ 1$.
      \end{itemize}
      \item \textbf{Intermediate Sampling.} If $|J_{\ge t}| \ge 2$, use public randomness to execute $\SampleRa(a, J_{\ge t})$ (\cref{prot:sample-ra}) with $M = M_0$ starting from $h_{\mathrm{cur}}$ to obtain a common record $R_{\mathrm{sub}}$.
      \begin{itemize}[leftmargin=1.2em, itemsep=2pt, topsep=2pt]
        \item If $R_{\mathrm{sub}}=w\in \{0,1\}^{|J_{\ge t}|}$ completes $J_{\ge t}$, return $w_{\mathrm{acc}} \circ w$.
        \item Otherwise, $R_{\mathrm{sub}} = (w, \bot_\tau)$ halts at step $\tau$, i.e., the slot $t^* = t + \tau - 1$. Update $w_{\mathrm{acc}} \gets w_{\mathrm{acc}} \circ w$ and $h_{\mathrm{cur}} \gets h \circ w_{\mathrm{acc}}$, and proceed to Step~2(c).
      \end{itemize}
      \item \textbf{Stopping-Slot Repair.} At the stopping slot $t^*$, the active speaker locally computes $p = p_{t^*}(\cdot \mid h_{\mathrm{cur}})$ and the receiver locally computes $q = q_{t^*}(\cdot \mid h_{\mathrm{cur}})$. Both parties execute $\Pi_{\mathrm{slot}}$ (\cref{cor:single-slot-weights}(3)) on the weight tuple $\big(d_a,\, K_a(0) - R_a(0),\, K_a(1) - R_a(1)\big)$ with normalization coefficient $f_a$.
      \begin{itemize}[leftmargin=1.2em, itemsep=2pt, topsep=2pt]
        \item With probability $\frac{d_a}{f_a}$, return $(w_{\mathrm{acc}}, \bot_{t^* - t_{\mathrm{start}} + 1})$.
        \item With probability $\frac{K_a(0) - R_a(0)}{f_a}$, update $w_{\mathrm{acc}} \gets w_{\mathrm{acc}} \circ 0$, $h_{\mathrm{cur}} \gets h \circ w_{\mathrm{acc}}$, and $t \gets t^* + 1$, and repeat Step~2.
        \item With probability $\frac{K_a(1) - R_a(1)}{f_a}$, update $w_{\mathrm{acc}} \gets w_{\mathrm{acc}} \circ 1$, $h_{\mathrm{cur}} \gets h \circ w_{\mathrm{acc}}$, and $t \gets t^* + 1$, and repeat Step~2.
      \end{itemize}
    \end{enumerate}
    \item \textbf{Completion.} If the loop terminates with $t = t_{\mathrm{end}} + 1$, both parties output the completed interval transcript $w_{\mathrm{acc}} \in \{0,1\}^b$.
  \end{protocolsteps}
\end{protocol}

\begin{theorem}[Interval Sampler]
  \label{thm:sample-interval}
  Fix public randomness $Z = z$, a contiguous slot interval $J \subseteq [n]$ of length $b = |J| \ge 1$, and a supported starting state $(x, y, h)$ with $h \in \{0,1\}^{\min J - 1}$. Fix a sufficiently large universal constant $M = M_0$. For every scale $a \in \{1, 2, 4, \dots\}$, the public-coin protocol $\Sample(a, J)$ (\cref{prot:sample-interval}) outputs the same record $R$ on both Alice's and Bob's sides distributed according to $P_{K_a}(\cdot \mid x, y, z, h; J)$. Moreover:
  \begin{enumerate}[label=\textnormal{(\roman*)}]
    \item For $a=1$, $\Sample(1, J)$ never halts and outputs a complete interval transcript $W \in \{0,1\}^b$ distributed identically to $T_J \mid (X = x, Y = y, Z = z, T_{<\min J} = h)$, with expected ideal cost
    \[
      O\Big(1 + j(x, y, z, h; J) \log(2 + b)\Big).
    \]
    \item For $a \ge 2$, letting $P_{\mathrm{stop}} = P_{\mathrm{stop}}(x, y, z, h; a, J)$ be the halting probability of $P_{K_a}$ on $J$, the expected ideal cost of $\Sample(a, J)$ is
    \[
      O\Big(a \big(1 + P_{\mathrm{stop}} \log(2 + b)\big)\Big).
    \]
  \end{enumerate}
\end{theorem}

\begin{proof}

\textbf{Correctness:}
We prove by strong induction on $b = |J| \ge 1$ that for any scale $a \in \{1, 2, 4, \dots\}$ and any supported starting state $(x, y, z, h)$, \cref{prot:sample-interval} outputs a common record distributed as $P_{K_a}(\cdot \mid x, y, z, h; J)$.

For the base case $b = 1$, \cref{prot:sample-interval} goes directly to Step~2(a) and runs $\Pi_{\mathrm{slot}}$ on $(d_a, K_a(0), K_a(1))$. By \cref{cor:single-slot-weights}(2), it outputs $\perp$ with probability $d_a$ and $u \in \{0, 1\}$ with probability $K_a(u)$, which is exactly $P_{K_a}$ on one slot.

Now assume $b \ge 2$. By induction, correctness holds for all intervals of length strictly less than $b$ at all scales. In the first round of Step~2, since $|J| \ge 2$, \cref{prot:sample-interval} enters Step~2(b) and calls $\SampleRa(a, J)$. Inside $\SampleRa(a, J)$, every recursive call $\Sample(2a, J')$ runs on a subinterval of length $|J'| \le \lceil b/2 \rceil < b$, so its output is exact by the induction hypothesis. By \cref{thm:sample-ra}(1), Step~2(b) returns $R_{\mathrm{sub}} \sim P_{R_a}(\cdot \mid x, y, z, h; J)$.

To see why Step~2(b)--(c) and the rest of the loop give $P_{K_a}$, we can view sampling from $P_{K_a}$ slot by slot in an equivalent way. By \cref{prop:ra-le-ka}, at each slot we have $f_a = d_a + (K_a(0) - R_a(0)) + (K_a(1) - R_a(1))$. So at each slot, instead of sampling from $K_a$ directly, we can first emit $w \in \{0, 1\}$ with probability $R_a(w)$, or trigger a ``repair'' with probability $f_a$ and then pick $(\perp, 0, 1)$ with probabilities $(d_a / f_a, (K_a(0) - R_a(0))/f_a, (K_a(1) - R_a(1))/f_a)$.

Under this view, the prefix up to the first repair (or completion of $J$) follows $P_{R_a}(\cdot \mid x, y, z, h; J)$, which matches Step~2(b). If it stops at step $\tau \in [b]$ with prefix $w_{<\tau}$, Step~2(c) performs the exact repair at slot $t^* = t_{\mathrm{start}} + \tau - 1$. If Step~2(c) halts, we stop at $\tau$; if it emits a bit $u \in \{0, 1\}$, we either finish (when $t^* = t_{\mathrm{end}}$) or continue the loop on the remaining suffix $J_{\ge t^*+1}$ starting from $h \circ w_{<\tau} \circ u$. Since $|J_{\ge t^*+1}| = b - \tau < b$, the remaining loop outputs $P_{K_a}(\cdot \mid x, y, z, h \circ w_{<\tau} \circ u; J_{\ge t^*+1})$ by the induction hypothesis. Putting these together, the final output has distribution $P_{K_a}(\cdot \mid x, y, z, h; J)$.

\textbf{Setup for the cost analysis:}
Let $L$ be the total number of rounds of the \texttt{while} loop in \cref{prot:sample-interval}, and let $N$ be the number of times Step~2(b) halts and enters Step~2(c). Write $W := \mathbb{E}[N]$. Since every round except possibly the last one enters Step~2(c), we have $L \le 1 + N$, so
\begin{equation}\label{eq:thm610-loop}
\mathbb{E}[L] \le 1 + W.
\end{equation}
Also, let $A_k$ be the event that the $k$-th round enters Step~2(b) on suffix $J_{\ge t_k}$ with history $h_k$. Given $A_k$, the probability that $\SampleRa(a, J_{\ge t_k})$ halts in round $k$ is $\pi_a(h_k; J_{\ge t_k})$. Summing over all $k \ge 1$ gives
\begin{equation}\label{eq:thm610-sum-pi}
\mathbb{E}\!\left[\sum_{k \ge 1} \mathbf{1}_{A_k}\,\pi_a(h_k; J_{\ge t_k})\right] = \mathbb{E}[N] = W.
\end{equation}

Next, we bound the total expected cost of Step~2(c) using the same Jensen trick as in \cref{thm:sample-ra}. For each step $i \in [b]$ and prefix $w_{<i} \in \{0,1\}^{i-1}$, let $\rho_{K_a, i}(w_{<i})$ be the probability that $P_{K_a}$ reaches step $i$ with prefix $w_{<i}$ without halting. By our view of \cref{prot:sample-interval} above, the probability $q(i, w_{<i})$ that \cref{prot:sample-interval} runs Step~2(c) at $(i, w_{<i})$ satisfies $q(i, w_{<i}) \le \rho_{K_a, i}(w_{<i})\, f_{a, i}$ (strict inequality happens only when $i = b$ is handled by Step~2(a)). By \cref{cor:single-slot-weights}(3), running $\Pi_{\mathrm{slot}}$ at $(i, w_{<i})$ costs $O(1 + \log a + \log(1 + 1/f_{a,i}))$ in expectation.

If $W = 0$, Step~2(c) is never called and costs $0$. Otherwise, $\sum_{i, w_{<i}} q(i, w_{<i}) = W$, so we can treat $q(i, w_{<i}) / W$ as a probability distribution and apply Jensen's inequality to $\log$:
\begin{align*}
\sum_{i=1}^b \sum_{w_{<i},\, f_{a,i} > 0} q(i, w_{<i}) \log\!\left(1 + \frac{1}{f_{a,i}}\right)
&\le W \log\!\left(1 + \frac{1}{W} \sum_{i=1}^b \sum_{w_{<i},\, f_{a,i} > 0} \frac{q(i, w_{<i})}{f_{a,i}}\right) \\
&\le W \log\!\left(1 + \frac{1}{W} \sum_{i=1}^b \sum_{w_{<i}} \rho_{K_a, i}(w_{<i})\right)
\le W \log\!\left(1 + \frac{b}{W}\right),
\end{align*}
where the last step uses $\sum_{w_{<i}} \rho_{K_a, i}(w_{<i}) \le 1$ for each $i \in [b]$. Note that for any $x > 0$ and $b \ge 1$, we have $x \log(1 + b/x) \le 1 + x \log(2+b)$ (if $x \ge 1$, it is at most $x \log(1+b)$; if $0 < x < 1$, it is at most $x \log(1+b) + x \log(1/x) \le x \log(1+b) + 1$). Therefore, the total expected ideal cost of Step~2(c) is
\begin{equation}\label{eq:thm610-repair}
O\!\left(1 + W(\log a + \log(2+b))\right).
\end{equation}

\textbf{Communication Complexity for $a \ge 2$:}
First, we relate $W$ to $P_{\mathrm{stop}}$. Set $c_0 := \frac{1 - e^{-20}}{180}$. By \cref{prop:slot-halt-ratio}, when $a \ge 2$ and $f_a > 0$, we have $d_a \ge (1 - e^{-20})\min\{1, a^2 F\}$ and $f_a \le \min\{1, 180 a^2 F\} \le 180 \min\{1, a^2 F\}$, so $d_a / f_a \ge c_0$. This means every time \cref{prot:sample-interval} enters Step~2(c), it halts with probability at least $c_0$. Since \cref{prot:sample-interval} can halt at most once, and its total halting probability is $P_{\mathrm{stop}}$, we get
\[
c_0 W \le \Pr[\text{the sampler halts in Step~2(c)}] \le P_{\mathrm{stop}},
\qquad\text{so}\qquad
W \le \frac{P_{\mathrm{stop}}}{c_0}.
\]

By \cref{thm:sample-ra}(3), there is an absolute constant $K_{\mathrm{rec}} \ge 1$ (independent of $M, a, b$) such that in each call to $\SampleRa(a, J_{\ge t_k})$, the expected number of recursive calls to $\Sample(2a, \cdot)$ is at most $K_{\mathrm{rec}} / M$, and the expected sum of their $P_{\mathrm{stop}}$ values is at most $(K_{\mathrm{rec}} / M)\, \pi_a(h_k; J_{\ge t_k})$. We now fix the universal constant
\[
M_0 := \max\!\left\{1,\; \frac{8 K_{\mathrm{rec}}}{c_0}\right\}.
\]

With $M_0$ fixed, we prove by strong induction on $b = |J| \ge 1$ that there is a constant $C_0 = C_0(M_0)$ such that for all $a \ge 2$, the expected ideal cost of $\Sample(a, J)$ is at most $C_0\, a (1 + P_{\mathrm{stop}} \log(2+b))$.

For $b = 1$, Step~2(a) runs $\Pi_{\mathrm{slot}}$ once with $d = 1$. By \cref{cor:single-slot-weights}(2), this costs $O(1 + \log a) \le C_{\mathrm{base}}\, a$ for some constant $C_{\mathrm{base}}$.

For $b \ge 2$, we add up the four parts of the expected ideal cost:
\begin{enumerate}
\item \emph{Step~2(a):} called at most once, costing $O(1 + \log a) = O(a)$.
\item \emph{Step~2(b), non-recursive cost:} by \cref{thm:sample-ra}(2), each call to $\SampleRa(a, J_{\ge t_k})$ has expected non-recursive cost $O_{M_0}(a(1 + \pi_a(h_k; J_{\ge t_k}) \log(2+b)))$. Summing over all rounds via \eqref{eq:thm610-loop}--\eqref{eq:thm610-sum-pi} and using $W \le P_{\mathrm{stop}}/c_0$, the total expected cost is $O_{M_0}(a(1 + P_{\mathrm{stop}} \log(2+b)))$.
\item \emph{Step~2(c):} by \eqref{eq:thm610-repair}, $\log a \le a$, and $W \le P_{\mathrm{stop}}/c_0$, this costs $O(a(1 + P_{\mathrm{stop}} \log(2+b)))$.
\item \emph{Step~2(b), recursive calls:} every subcall $\Sample(2a, J')$ has length $|J'| \le \lceil b/2 \rceil < b$, so by the induction hypothesis its expected cost is at most $C_0 (2a)(1 + P_{\mathrm{stop}}(h'; 2a, J') \log(2+b))$. Using \cref{thm:sample-ra}(3) for each round and summing via \eqref{eq:thm610-loop}--\eqref{eq:thm610-sum-pi}, the total expected recursive cost is at most
\begin{align*}
\frac{2 K_{\mathrm{rec}}}{M_0}\, C_0 a \big(\mathbb{E}[L] + W \log(2+b)\big)
&\le \frac{2 K_{\mathrm{rec}}}{M_0}\, C_0 a \!\left(1 + \frac{2}{c_0} P_{\mathrm{stop}} \log(2+b)\right) \\
&\le \frac{4 K_{\mathrm{rec}}}{c_0 M_0}\, C_0 a \big(1 + P_{\mathrm{stop}} \log(2+b)\big) \\
&\le \frac{1}{2}\, C_0 a \big(1 + P_{\mathrm{stop}} \log(2+b)\big),
\end{align*}
where we used $c_0 < 1$, $\log(2+b) \ge 1$, and our choice of $M_0$.
\end{enumerate}

Let $C_{\mathrm{nr}}(M_0)$ be the sum of the hidden constants in parts 1--3, and set $C_0 \coloneqq \max\!\{C_{\mathrm{base}}, 2 C_{\mathrm{nr}}(M_0)\}$. Putting all four parts together gives a total expected ideal cost of at most
\[
C_{\mathrm{nr}}(M_0)\, a(1 + P_{\mathrm{stop}} \log(2+b)) + \frac{1}{2}\, C_0\, a(1 + P_{\mathrm{stop}} \log(2+b))
\le C_0\, a(1 + P_{\mathrm{stop}} \log(2+b)),
\]
which completes the induction for $a \ge 2$.

\textbf{Communication Complexity for $a = 1$:}
When $a = 1$, we have $K_1(w) = p_w$ and $d_1 = 0$, so $\Sample(1, J)$ never halts and outputs a complete transcript $W$ distributed as $T_J \mid (X=x, Y=y, Z=z, T_{<\min J} = h)$.

To bound $W$, we use \cref{prop:slot-halt-ratio} ($f_1 \le 180 F$) and \cref{lem:hellinger-kl}(ii) ($F \le \frac{\ln 2}{2} D(p \| q)$):
\begin{align*}
W
&\le \sum_{i=1}^b \sum_{w_{<i}} \rho_{K_1, i}(w_{<i})\, f_{1, i} \\
&\le (90 \ln 2)\,\mathbb{E}\!\left[\sum_{t \in J} D\big(p_t(\cdot \mid T_{<t}) \,\|\, q_t(\cdot \mid T_{<t})\big) \,\middle|\, x, y, z, h\right]
= (90 \ln 2)\, j(x, y, z, h; J).
\end{align*}
Now we just add up the same four cost parts (with $M_0$ fixed and Part~(ii) already proved for $a = 2$):
\begin{itemize}
\item Step~2(a) is called at most once and costs $O(1)$.
\item By \cref{thm:sample-ra}(2) and \eqref{eq:thm610-loop}--\eqref{eq:thm610-sum-pi}, the non-recursive cost of Step~2(b) is $O(\mathbb{E}[L] + W \log(2+b)) = O(1 + j \log(2+b))$.
\item By \eqref{eq:thm610-repair}, Step~2(c) costs $O(1 + W \log(2+b)) = O(1 + j \log(2+b))$.
\item Each recursive call $\Sample(2, J')$ in Step~2(b) costs $O(1 + P_{\mathrm{stop}}(h'; 2, J') \log(2+b))$ by Part~(ii) at $a = 2$. Using \cref{thm:sample-ra}(3) and summing over all rounds via \eqref{eq:thm610-loop}--\eqref{eq:thm610-sum-pi}, the total expected cost of recursive calls is $O(\mathbb{E}[L] + W \log(2+b)) = O(1 + j \log(2+b))$.
\end{itemize}
Putting these four parts together gives expected ideal cost $O(1 + j(x, y, z, h; J) \log(2+b))$.
\end{proof}

% !TEX root = ../main.tex
\section[The Correctness and Communication Complexity of \texorpdfstring{$\SampleRa(a, \mathrm{interval})$}{Sample\_Ra(a, interval)}]
  {The Correctness and Communication Complexity\\of $\SampleRa(a, \mathrm{interval})$}
\label{sec:sample-ra}

In this section, we prove \cref{thm:sample-ra}.

\begin{proof}[Proof of \cref{thm:sample-ra}]
    \textbf{Correctness:} In Step~1, with probability $\frac{64M}{64M+16/M}$, the candidate $R_{\mathrm{cand}}$ is sampled from $P_{R_0}$ by \cref{thm:sample-r0}. With probability $\frac{16/M}{64M+16/M}$, the recursive calls $\Sample(2a,J_L)$ and $\Sample(2a,J_R)$ sample a record distributed according to $P_{K_{2a}}$. By \cref{def:scaled-stopped-laws}, $K_{2a}$ is the strong slot subdistribution $R_{2a}$.

    Now consider the second step. By \cref{def:scaled-stopped-laws} and \cref{prop:slot-halt-ratio}, $P_{R_0}$, $P_{R_a}$, and $P_{R_{2a}}$ have the exact same support. We consider records $r$ in this support.
    Let $w_{\mathrm{emit}} = (w_1, \dots, w_s)$ be the emitted bit prefix of record $r$, and set
    \[
      \Lambda = \Lambda(w_{\mathrm{emit}}) := \prod_{i=1}^s \left(\frac{p_{t_i}(w_i \mid h \circ w_{<i})}{q_{t_i}(w_i \mid h \circ w_{<i})}\right)^{a/2} > 0.
    \]
    By \cref{def:scaled-stopped-laws}, at each slot we have $R_0(w) = (p_w / q_w)^{-a/2} R_a(w)$ and $R_{2a}(w) = (p_w / q_w)^{a/2} R_a(w)$. So we have
    \[
      \prod_{i=1}^s R_0(w_i) = \Lambda^{-1} \prod_{i=1}^s R_a(w_i), \qquad
      \prod_{i=1}^s R_{2a}(w_i) = \Lambda \prod_{i=1}^s R_a(w_i).
    \]
    If $r = w$, the acceptance probability is $\frac{1}{64}$. If $r = (w_{<\tau}, \bot_\tau)$ halts at slot $t^*$, the acceptance probability is $\frac{f_a}{64 f_k}$. By \cref{prop:slot-halt-ratio}, $f_k>0$ implies $f_a/f_k\le \frac{45}{1-e^{-20}}\le 64$, showing that $\frac{f_a}{64 f_k}$ is a legal probability. The factor $\frac{f_a}{64 f_k}$ replaces the halting factor $f_k$ of $P_{R_k}(r)$ by $\frac{1}{64} f_a$:
    \[
      P_{R_k}(w_{<\tau}, \bot_\tau) \cdot \frac{f_a}{64 f_k}
      = \left(\prod_{i=1}^{\tau-1} R_k(w_i)\right) f_k \cdot \frac{f_a}{64 f_k} 
      = \frac{1}{64} \left(\prod_{i=1}^{\tau-1} R_k(w_i)\right) f_a.
    \]
    Therefore, whether $r$ completes or halts, the conditional probability of passing Step~2 with $R_{\mathrm{cand}} = r$ given $k$ is
    \begin{align*}
      \Pr[R_{\mathrm{cand}} = r \text{ passes Step~2} \mid k = 0] &= \frac{1}{64} \Lambda^{-1} P_{R_a}(r), \\
      \Pr[R_{\mathrm{cand}} = r \text{ passes Step~2} \mid k = 2a] &= \frac{1}{64} \Lambda P_{R_a}(r).
    \end{align*}
    Combining these two cases and writing $Z_M = 64M + 16/M$, we obtain the probability at the end of Step~2:
    \[
      \frac{64M}{Z_M} \cdot \frac{1}{64}\Lambda^{-1} P_{R_a}(r) + \frac{16/M}{Z_M} \cdot \frac{1}{64}\Lambda P_{R_a}(r)
      = \frac{1}{Z_M}\left(M\Lambda^{-1} + \frac{\Lambda}{4M}\right) P_{R_a}(r)
      = \frac{M + \Lambda^2/(4M)}{Z_M \cdot \Lambda} P_{R_a}(r).
    \]
    In Step~3, $\Lambda_A$ and $\Lambda_B$ satisfy $\Lambda_A \Lambda_B = \Lambda$. By \cref{thm:hyperbolic-coin}, the acceptance probability of $\HypCoin$ is $\frac{\Lambda}{M + \Lambda^2/(4M)}$. Therefore,
    \[
      \Pr[\text{a single round accepts and outputs } r]
      = \frac{M + \Lambda^2/(4M)}{Z_M \cdot \Lambda} P_{R_a}(r) \cdot \frac{\Lambda}{M + \Lambda^2/(4M)}
      = \frac{1}{Z_M} P_{R_a}(r).
    \]
    Since $Z_M$ is a constant, by rejection sampling,
    \[
      \Pr[R = r] = \frac{\frac{1}{Z_M} P_{R_a}(r)}{\frac{1}{Z_M}} = P_{R_a}(r).
    \]

    \textbf{Non-recursive Ideal Cost:} By the correctness proof above, with probability $1/Z_M$, \cref{prot:sample-ra} accepts and gives an output $r$. By the linearity of expectation, the expected total non-recursive ideal cost of \cref{prot:sample-ra} equals $Z_M$ times the expected non-recursive ideal cost. We now prove that \cref{prot:sample-ra} costs $O(a(1 + \pi_a \log(2+b)))$ in one round.

    For the first step, if $k=0$, it calls the weak sampler $\SampleRzero(a, J)$. By \cref{thm:sample-r0}, it costs $O(1 + \pi_0 \log(2+b)) = O(1 + \pi_a \log(2+b))$ in expectation. If $k=2a$, it calls a recursive protocol, which costs $0$ for non-recursive ideal cost. Since $k=0$ with probability $64M/(64M+16/M)$, the expected ideal cost of this step is $O(1 + \pi_a \log(2+b))$.

    For the second step, if $R_{\mathrm{cand}}$ completes $J$, it costs $0$ since we only throw a public coin. If $R_{\mathrm{cand}}$ halts at $t^*$, executing $\Pi_{\mathrm{slot}}$ costs $O\big(1 + \log a + \log(1 + 1/f_k)\big)$ by \cref{cor:single-slot-weights}. Step 1 halts with probability $\pi_k$, so the total expected ideal cost can be written as
    
    $$O\!\left(\pi_k(1 + \log a) + \pi_k \cdot \mathbb{E}\!\left[\log\!\left(1 + \frac{1}{f_k}\right) \,\middle\vert{}\, \mathrm{halt}\right]\right).$$

    Here the expectation in this formula is taken with respect to the halting position.

    By Jensen's inequality, we have
    
    $$\pi_k \cdot \mathbb{E}\!\left[\log\!\left(1 + \frac{1}{f_k}\right) \,\middle\vert{}\, \mathrm{halt}\right] \le \pi_k \log\!\left(1 + \mathbb{E}\!\left[\frac{1}{f_k} \,\middle\vert{}\, \mathrm{halt}\right]\right).$$
    
    Let $\rho_{k,\tau}(w_{<\tau})$ denote the probability that Step 1 completed the first $\tau-1$ slots, generated $w_{<\tau}$ and did not halt. We have
    
    \begin{equation}
    \begin{aligned}\mathbb{E}\!\left[\frac{1}{f_k} \,\middle\vert{}\, \mathrm{halt}\right] &= \sum_{\tau=1}^b \sum_{w_{<\tau}, f_k > 0} \frac{\rho_{k,\tau}(w_{<\tau}) f_k}{\pi_k} \cdot \frac{1}{f_k} 
    \\&\le \sum_{\tau=1}^b \sum_{w_{<\tau}} \frac{\rho_{k,\tau}(w_{<\tau})}{\pi_k}
    \\&\le \sum_{\tau=1}^b \frac{1}{\pi_k}
    \\&\le \frac{b}{\pi_k}
    \end{aligned}
    \end{equation}

    Thus the expected ideal cost of Step 2 is
    $$O\big(1 + \pi_k \log a + \pi_k \log(2+b)\big).$$

    For the third step, by \cref{thm:hyperbolic-coin}, it costs $O(1)$ to throw such a coin.

    Putting these three things together, and using $\pi_0 = \Theta(\pi_a) = \Theta(\pi_{2a})$ by \cref{prop:interval-halt-order}, we have the total expected ideal cost:

    $O(1 + \pi_a \log(2+b))+O\big(1 + \pi_k \log a + \pi_k \log(2+b)\big)+O(1)= O\big(a(1 + \pi_a \log(2+b))\big)$
    with a hidden constant only related to $M$.
    
    \textbf{Recursive Cost:} By the correctness in this proof, \cref{prot:sample-ra} executes $Z_M$ times in expectation. In each round of \cref{prot:sample-ra}, with probability $\frac{16/M}{64M+16/M}$, it calls the strong distribution sampler for the left half and right half. By the linearity of expectation, the total time of calls is less than $2*\frac{16/M}{64M+16/M}*Z_M=32/M=O(1/M)$ in expectation. Moreover, conditioned on $k = 2a$, the expected sum of $P_{\mathrm{stop}}$ over the calls on $J_L$ and $J_R$ (if $J_L$ completes) is simply the probability that $P_{K_{2a}} = P_{R_{2a}}$ halts on $J$, namely $\pi_{2a}$; by the linearity of expectation and the bound $\pi_{2a} \le 32\pi_a$ from \cref{prop:interval-halt-order}, the total expected sum is $\frac{16}{M}\pi_{2a} \le \frac{512}{M}\pi_a = O(\pi_a/M)$.
\end{proof}
\section{The Compression Theorem in the Equality Oracle Model}
\label{sec:exact-simulator}

Let $C=\CC(\Pi)$ and $I=\IC_\mu(\Pi)$. As in \cref{sec:prelim-laws},
we add zeros to the transcript of $\Pi$ so that Alice and Bob take turns
sending bits. The resulting transcript $T^{\mathrm{sched}}$ has length $n=2C$.

Suppose $C>0$. We can sample the whole transcript by calling $\Sample(1,[n])$
once. By \cref{thm:sample-interval}(i) and \cref{lem:charge-chain}(ii),
the expected ideal cost is $O(1+I\log(2+n))$.
If we divide $[n]$ into blocks of length at most $b$ and sample them
one by one, we can replace $\log(2+n)$ by $\log(2+b)$ at an additional
cost of $O(1)$ per block. To keep this additional cost at $O(1+I)$
in total, we take
\begin{equation}
  \label{eq:block-params}
  b=\left\lceil\frac{n}{1+I}\right\rceil,
  \qquad K=\left\lceil\frac{n}{b}\right\rceil.
\end{equation}

\begin{protocol}[H]
  \caption{Sampling the Transcript of $\Pi$ Block by Block ($\Pi_{\mathrm{ideal}}$)}
  \label{prot:exact-ideal}
  \begin{protocolio}
    \item[Common Input.] The protocol $\Pi$ with $C>0$, the distribution $\mu$ and the public tape $z$.
    \item[Private Inputs.] Alice holds $x$ and Bob holds $y$, where $(x,y)\in\supp(\mu)$.
    \item[Common Output.] A transcript $\widehat T$ sampled from $T\mid (X=x,Y=y,Z=z)$.
  \end{protocolio}
  \begin{protocolsteps}
    \item Divide $[n]$ into $K$ consecutive blocks $J_1,\dots,J_K$ of length $b$,
    except that the last block may be shorter. Set $h_0=\varnothing$.
    \item For $r=1,\dots,K$, run $\Sample(1,J_r)$ with prefix $h_{r-1}$ and
    public tape $z$, using fresh public randomness. Let $w_r$ be the output
    and set $h_r=h_{r-1}\circ w_r$.
    \item Using $z$, remove the zeros added in \cref{sec:prelim-laws}
    from $h_K$ and output the resulting transcript.
  \end{protocolsteps}
\end{protocol}

\begin{theorem}[Exact Simulation in the Equality Oracle Model]
  \label{thm:exact-ideal}
  Let $\Pi$ be a two-party randomized protocol with public tape $Z$ and transcript $T$,
  and let $\mu$ be a known distribution on a finite product $\mathcal X\times\mathcal Y$.
  For every $(x,y)\in\supp(\mu)$ and every public tape $z$, the public-coin protocol
  $\Pi_{\mathrm{ideal}}$ terminates almost surely and both parties output the same
  transcript $\widehat T$ distributed as $T\mid (X=x,Y=y,Z=z)$.
  Its expected ideal cost under $\mu$ is
  \[
    O\!\left(1+I\log\!\left(2+\frac{C}{1+I}\right)\right),
    \qquad C=\CC(\Pi),\quad I=\IC_\mu(\Pi).
  \]
\end{theorem}
\begin{proof}
  If $C=0$, both parties output the empty transcript. Otherwise, they run
  \cref{prot:exact-ideal}.

  Fix $(x,y)\in\supp(\mu)$ and $z$. Initially $h_0=\varnothing$.
  Suppose $h_{r-1}$ is a supported prefix.
  By \cref{thm:sample-interval}(i), $\Sample(1,J_r)$ terminates almost surely
  and samples $w_r$ from the conditional distribution of the next block given
  $x,y,z$ and $h_{r-1}$. In particular, $h_r=h_{r-1}\circ w_r$ is again
  supported. By induction, $h_r$ has the same distribution as the first $r$
  blocks of $T^{\mathrm{sched}}$ given $x,y,z$. Thus removing the added zeros
  from $h_K$ gives the desired distribution of $T$.

  We now bound the expected ideal cost. Since each $h_{r-1}$ has the correct
  distribution, \cref{lem:charge-chain}(i) and (ii) give
  \[
    \sum_{r=1}^K \E\big[j(X,Y,Z,h_{r-1};J_r)\big]
    =\E\big[j(X,Y,Z,\varnothing;[n])\big]=I.
  \]
  Applying \cref{thm:sample-interval}(i) to each block and using $|J_r|\le b$,
  we get a total expected ideal cost of
  \[
    O\big(K+I\log(2+b)\big)
    =O\!\left(1+I\log\!\left(2+\frac{C}{1+I}\right)\right),
  \]
  where the last equality follows from $K\le 2+I$ and $b\le 1+2C/(1+I)$.
\end{proof}

% Worst-case compression theorem, corollaries, and tightness
% !TEX root = ../main.tex
\section{From the Equality Oracle Model to the Worst-Case Communication of the General Model}
\label{sec:worst-case}

\Cref{thm:exact-ideal} provides an exact simulator $\Pi_{\mathrm{ideal}}$ whose cost is measured in \emph{expectation} in the \emph{equality oracle model}. In this section, we convert $\Pi_{\mathrm{ideal}}$ into a standard public-coin protocol with \emph{worst-case} bit complexity, and thereby establish \cref{thm:main}.

The first step is to convert expected communication complexity into worst-case communication complexity with an extra error. Clearly, we can use Markov's inequality. So we give the following fact.

\begin{fact}[Expected-Cost to Worst-Case Truncation~\cite{KN97,RY20}]
  \label{thm:expected-to-worst}
  Let $\mu$ be a probability distribution on $\mathcal{X} \times \mathcal{Y}$, and let $\Pi$ be a protocol with public tape $Z$ and transcript $T$. Suppose $\Pi_0$ is a public-coin protocol with local outputs $(T_A, T_B)$ satisfying
  \[
    \TV\big((X, Y, Z, T_A, T_B),\ (X, Y, Z, T, T)\big) \le \eta
  \]
  under $(X, Y) \sim \mu$, whose expected cost averaged over $(X, Y) \sim \mu$, $Z$, and the simulation randomness is $\overline{T} < \infty$. Then for every $\delta \in (0, 1)$, halting $\Pi_0$ whenever it is about to perform a $(d + 1)$-st operation with
  \[
    d = \left\lceil \frac{\overline{T}}{\delta} \right\rceil
  \]
  and outputting a fixed default transcript upon timeout yields a public-coin protocol $\Pi_1$ in the same model with worst-case cost at most $d$ on all inputs and random tapes, satisfying
  \[
    \TV\big((X, Y, Z, T^{(1)}_A, T^{(1)}_B),\ (X, Y, Z, T, T)\big) \le \eta + \delta.
  \]
\end{fact}
\begin{proof}
  Couple $\Pi_1$ and $\Pi_0$ on the same inputs $(X, Y) \sim \mu$, public tape $Z$, and simulation randomness. Their local outputs coincide whenever the number of operations $N$ performed by $\Pi_0$ is at most $d$. By Markov's inequality,
  \[
    \Pr\big[(T^{(1)}_A, T^{(1)}_B) \neq (T_A, T_B)\big]
    \le \Pr[N \ge d + 1]
    \le \frac{\E[N]}{d + 1}
    < \frac{\overline{T}}{\overline{T} / \delta}
    = \delta,
  \]
  and the triangle inequality for $\TV$ gives the stated error bound $\eta + \delta$.
\end{proof}

The second step is to remove the equality oracle. Fix the public
random tape of $\Pi_1$. Notice that sending a bit $b$ is equivalent
to making an equality query, where the sender holds $b$ and the receiver holds $1$. Thus, we can view $\Pi_1$ as an equality decision tree of depth at most $d$. Once Alice and Bob know which
leaf they reach, they can compute their respective outputs locally.
Applying the result of Harms and Riazanov~\cite[Theorem~11]{HR24}
to the problem of finding this leaf gives the following theorem.

\begin{theorem}[Removing the Equality Oracle~\cite{HR24}]
  \label{thm:ideal-to-general}
  Let $\Pi_1$ be a public-coin protocol in the equality oracle model over $\mathcal{X} \times \mathcal{Y}$ that performs at most $d \ge 1$ ideal operations in the worst case across all $(x, y) \in \mathcal{X} \times \mathcal{Y}$ and all random tapes, producing local outputs $(T^{(1)}_A, T^{(1)}_B)$. For every $\delta \in (0, 1/2)$, there exists an ordinary public-coin protocol $\Pi_2$ with local outputs $(T^{(2)}_A, T^{(2)}_B)$ and worst-case communication cost
  \[
    O\!\left(d + \log\frac{1}{\delta}\right)
  \]
  such that for every input pair $(x, y) \in \mathcal{X} \times \mathcal{Y}$ and every public tape realization of $\Pi_1$,
  \[
    \Pr\Big[\big(T^{(2)}_A, T^{(2)}_B\big) \neq \big(T^{(1)}_A, T^{(1)}_B\big)\Big] \le \delta.
  \]
\end{theorem}

Combining \cref{thm:exact-ideal,thm:expected-to-worst,thm:ideal-to-general} yields our main result.

\begin{proof}[Proof of \cref{thm:main}]
  By \cref{thm:exact-ideal}, $\Pi_{\mathrm{ideal}}$ simulates $\Pi$ with
  zero error. Let $\overline T$ be its expected ideal cost.
  Applying \cref{thm:expected-to-worst} with $\delta=\varepsilon/2$ gives
  a protocol $\Pi_1$ with error at most $\varepsilon/2$ and worst-case
  ideal cost at most
  \[
    d=\max\!\left\{1,\left\lceil\frac{2\overline T}{\varepsilon}\right\rceil\right\}
    =O\!\left(\frac{1+I\log\!\left(2+\frac{C}{1+I}\right)}{\varepsilon}\right).
  \]
  Now apply \cref{thm:ideal-to-general} with $\delta=\varepsilon/2$.
  The outputs of $\Pi_2$ differ from those of $\Pi_1$ with probability
  at most $\varepsilon/2$. By the triangle inequality, the simulation
  error of $\Pi_2$ is at most $\varepsilon$. Its worst-case communication
  cost is
  \[
    O\!\left(d+\log\frac{2}{\varepsilon}\right)
    =O\!\left(\frac{1+I\log\!\left(2+\frac{C}{1+I}\right)}{\varepsilon}\right).
  \]
  Alternatively, Alice and Bob can run $\Pi$ using at most $C$ bits and
  output the transcript. They use independent parts of the fresh public tape
  for their private randomness. Taking the smaller of the two bounds proves
  \cref{thm:main}.
\end{proof}

% !TEX root = ../main.tex
\section{Direct Sum Theorem}
\label{sec:direct-sum}

Let $f$ be a two-party function on a finite domain. On $k$ valid input pairs, define
\[
  f^k(x^k,y^k)=\bigl(f(x_1,y_1),\ldots,f(x_k,y_k)\bigr).
\]
Both parties output a vector of $k$ answers. As in \cref{def:cc-measures}, we bound the error separately for each coordinate.

\begin{theorem}[Direct Sum Theorem]
\label{thm:direct-sum}
Let $f : \mathcal{P} \to \mathcal{O}$ be a two-party function on a finite domain $\mathcal{P} \subseteq \mathcal{X} \times \mathcal{Y}$, and let $\mu$ be an input distribution supported on $\mathcal{P}$. For every integer $k \ge 1$, $\epsilon \in [0, 1)$, and $\delta \in (0, 1/2)$ satisfying $\epsilon + \delta < 1$,
\[
    \delta \cdot D_{\epsilon+\delta}^{\mu}(f)
    = O\!\left(1 + \frac{D_{\epsilon}^{\mu,k}(f)}{k} \log(2 + k)\right).
\]
Equivalently, there exists an absolute constant $A > 0$ such that
\[
    D_{\epsilon}^{\mu,k}(f)
    \ge \frac{k}{A\log(2 + k)} \bigl(\delta \cdot D_{\epsilon+\delta}^{\mu}(f) - A\bigr).
\]
\end{theorem}

\begin{proof}
The proof uses the standard additivity of information complexity~\cite{BBCR13,Bra15}. Let $\Pi$ be a randomized protocol for $f^k$ under $\mu^k$ with worst-case communication cost $C = D_{\epsilon}^{\mu,k}(f)$ such that each coordinate errs with probability at most $\epsilon$. We construct a single-copy protocol $\Pi_1$ for $f$ on $(X, Y) \sim \mu$ by coordinate embedding.

Using public randomness, Alice and Bob sample a uniformly random index $i \in [k]$, together with $X_{<i} \sim \mu_X^{i-1}$ and $Y_{>i} \sim \mu_Y^{k-i}$ from the marginals of $\mu$. Alice then privately samples $X_{>i}$ conditioned on $Y_{>i}$, and Bob privately samples $Y_{<i}$ conditioned on $X_{<i}$. Placing $(X, Y)$ at the $i$-th coordinate yields a full input $(X^k, Y^k)$ distributed according to $\mu^k$. Both parties run $\Pi$ on $(X^k, Y^k)$ and output the $i$-th coordinate of the result.

Since every coordinate of $\Pi$ errs with probability at most $\epsilon$, the protocol $\Pi_1$ computes $f$ under $\mu$ with error at most $\epsilon$, while maintaining worst-case communication cost $C$. By the chain rule for mutual information, its information cost under $\mu$ satisfies
\[
    I = \mathrm{IC}_{\mu}(\Pi_1) \le \frac{C}{k}.
\]
Applying \cref{thm:main} and using $I \le C/k$, and $\log\bigl(2 + \frac{C}{1 + C/k}\bigr) \le \log(2 + k)$, we have a compressed protocol solving $f$ with communication complexity:
\[
    D_{\epsilon+\delta}^{\mu}(f)=O\!\left(\frac{1}{\delta}\left(1 + \frac{C}{k}\log(2 + k)\right)\right).
\]
Because $C = D_{\epsilon}^{\mu,k}(f)$, by simple transposition, we have:
\[
    D_{\epsilon}^{\mu,k}(f)=\Omega\!\left(\frac{k}{\log(2+k)}\left(\delta D_{\epsilon+\delta}^{\mu}(f)-A\right)\right)
\]
\end{proof}

% !TEX root = ../main.tex
\section{Lower Bounds for Protocol Compression}
\label{sec:lower-bound}

Ganor, Kol, and Raz~\cite{GKR16} proved an exponential separation between internal information complexity and distributional communication complexity for Boolean functions. We use Rao and Sinha's $k$-ary pointer-jumping function on a tree of depth $n$. Alice holds pointers $X$ and leaf labels $F$, and Bob holds pointers $Y$ and leaf labels $G$. At each node the sum of the two pointers modulo $k$ determines the next child. The function returns the XOR of the labels at the leaf reached from the root. Write $q=q(X,F,Y,G)$ for the input distribution in Figure~1 of~\cite{RS18}.

\begin{theorem}[{Rao and Sinha~\cite[Theorem~1.1]{RS18}}]
  \label{thm:rs-pointer-information}
  There is a randomized protocol for the $k$-ary pointer jumping problem under the input distribution $q(X,F,Y,G)$ that has internal information cost $O((\log k+\log\log n)\cdot 2^{(2\log n)/k})$ and errs with probability at most $4/\log n$.
\end{theorem}

\begin{theorem}[{Rao and Sinha~\cite[Theorem~1.2]{RS18}}]
  \label{thm:rs-pointer-communication}
  For large enough values of $k$ and $n$, every protocol for the $k$-ary pointer jumping function that has communication complexity at most $\varepsilon^3\cdot\min\{k,\log n\}$ errs with probability at least $1/2-8\varepsilon$ on inputs drawn from the distribution $q(X,F,Y,G)$.
\end{theorem}

We also use Braverman's bound~\cite{Bra15} to determine the information cost of this protocol up to a constant factor.

\begin{theorem}[{Braverman~\cite[Theorem~5.3]{Bra17}}]
  \label{thm:braverman-information-communication}
  Let $f:\mathcal{X}\times\mathcal{Y}\to\mathbb{Z}_K$ be any function, and let $\rho,\varepsilon>0$ be error parameters:
  \begin{enumerate}[label=\textnormal{\arabic*.},nosep]
    \item For any distribution $\mu$, $\DCC^\mu_{\rho+\varepsilon}(f)=2^{O(1/\varepsilon+\IC_\mu(f,\rho)/\varepsilon^2)}$.
    \item $\RCC_{\rho+\varepsilon}(f)=2^{O(1/\varepsilon+\IC(f,\rho)/\varepsilon^2)}$.
  \end{enumerate}
\end{theorem}

For the next lemma let $h(X,Y)$ be a Boolean function, $T$ the transcript of a protocol $\pi$ on $(X,Y)\sim\mu$, and $R_\pi$ its random tapes. Write $L_\sigma$ for the number of bits sent by a simulator $\sigma$. Its joint error is the total variation distance in~\eqref{eq:intro-sim-error}.

\begin{lemma}[Decoding and truncation]
  \label{lem:lower-decoding-truncation}
  Suppose a fixed map $d$ satisfies
  $\Pr_{(X,Y)\sim\mu,\,R_\pi}[d(T)\ne h(X,Y)]\le\alpha$.
  Suppose also that every protocol of worst-case cost at most $m+1$ bits computes $h$ with distributional error at least $\beta$, where $m$ is a positive integer. If a simulator $\sigma$ has joint error at most $\varepsilon$, then
  \[
    \E_{(X,Y)\sim\mu,\,R}[L_\sigma]\ \ge\ m(\beta-\alpha-\varepsilon).
  \]
  Here $R$ includes the original public tape and the simulator's fresh randomness.
\end{lemma}

\begin{proof}
  Extend $d$ by a default bit on malformed strings. By~\eqref{eq:intro-sim-error}, the probability that $d(T_A)\ne h(X,Y)$ is at most $\alpha+\varepsilon$. Run $\sigma$ for at most $m$ bits. If it finishes, Alice sends $d(T_A)$ to Bob and both output it. Otherwise both output a fixed bit. This protocol costs at most $m+1$ bits, so Markov's inequality gives
  \[
    \beta\le\alpha+\varepsilon+\Pr[L_\sigma>m]
          \le\alpha+\varepsilon+\E[L_\sigma]/m .\qedhere
  \]
\end{proof}

Applying \cref{lem:lower-decoding-truncation} to the protocol in \cref{thm:rs-pointer-information} with $n=2^k$ turns the function lower bound in \cref{thm:rs-pointer-communication} into the following transcript simulation lower bound.

\begin{corollary}
  \label{cor:compression-lower-bound}
  There are protocols $\Pi_k$ and distributions $\mu_k$ on finite input sets for which $r_k=C_k/I_k\to\infty$, where $C_k=\CC(\Pi_k)$ and $I_k=\IC_{\mu_k}(\Pi_k)$. For all sufficiently large $k$, every simulator $\Pi'$ of $\Pi_k$ satisfying~\eqref{eq:intro-sim-error} with $\varepsilon=1/20$ has expected communication cost
  \[
    \overline{\CC}_{\mu_k}(\Pi')
    = \Omega\!\left(I_k\,\frac{\log r_k}{\log\log r_k}\right).
  \]
\end{corollary}

\begin{proof}
  Set $n=2^k$ and $\mu_k=q$. Let $h_k$ denote the pointer-jumping function and $\Pi_k$ the protocol of Figure~2 in~\cite{RS18} with noise probability $1/k$. This is the protocol in \cref{thm:rs-pointer-information}, which gives $I_k=O(\log k)$ and error at most $4/k$. A full run exchanges two $k$-ary symbols per level and two final bits, giving $C_k=2\cdot 2^k\lceil\log k\rceil+2$ with fixed-length binary encodings. The XOR of the final bits, with a fixed bit on abort, defines the decoder $d$.

  Set $c=64^{-3}$. Taking $\varepsilon=1/64$ in \cref{thm:rs-pointer-communication} shows that every protocol using at most $ck$ bits has error at least $3/8$. Apply \cref{lem:lower-decoding-truncation} with $m=\lfloor ck\rfloor-1$, $\alpha=4/k$, $\beta=3/8$, and simulation error $1/20$. For sufficiently large $k$, every such simulator $\Pi'$ satisfies
  \[
    \overline{\CC}_{\mu_k}(\Pi')\ge
    (\lfloor ck\rfloor-1)\bigl(3/8-4/k-1/20\bigr)=\Omega(k).
  \]

  For sufficiently large $k$, $4/k\le 1/6$, so $\IC_{\mu_k}(h_k,1/6)\le I_k$. By part~1 of \cref{thm:braverman-information-communication} with $\rho=\varepsilon=1/6$, we have $\DCC^{\mu_k}_{1/3}(h_k)\le 2^{O(1+I_k)}$. Since $1/3<3/8$, the same communication lower bound gives $ck<\DCC^{\mu_k}_{1/3}(h_k)$. It follows that $I_k=\Theta(\log k)$ and $r_k=\Theta(2^k)$. Therefore $I_k\log r_k/\log\log r_k=\Theta(k)$, as claimed.
\end{proof}

On this family, $r_k=\Theta(2^k)$ and $C_k=\Theta(2^k\log k)$ give $\log r_k=\Theta(\log C_k)=\Theta(k)$. Thus $I_k\log r_k$ and $I_k\log C_k$ are both of order $k\log k$. At $\varepsilon=1/20$, the upper bound in~\eqref{eq:intro-explicit-cc} gives a simulator with worst-case communication $O(I_k\log r_k)=O(k\log k)$. The $\Omega(k)$ lower bound in \cref{cor:compression-lower-bound} leaves a factor of order $\log k=\Theta(\log\log r_k)$ between the two bounds.

The same family bounds the direct sum coefficient in \cref{thm:intro-direct-sum}.
We now write $a$ for the branching factor and $k$ for the number of independent copies.

\begin{theorem}[{Braverman and Rao~\cite{BR14}, bounded-round compression}]
  \label{thm:br-bounded-rounds}
  Suppose an $r$-message protocol has internal information cost $I$ under $\mu$.
  For $0<\eta<1/r$, there is a simulation coupled to the original protocol on the same inputs.
  On an event of probability at least $1-r\eta$, both parties recover the original transcript.
  Conditional on this event, the expected communication is at most
  \[
    I+2r\log(1/\eta)+O(\sqrt{rI}+r).
  \]
\end{theorem}

\begin{corollary}[Optimality of direct sum]
  \label{thm:obstruction}
  Fix $0<\varepsilon\le\rho<1/2$. For every sufficiently large integer $k$, there are a Boolean function $f$ and an input distribution $\mu$ such that
  \[
    \DCC^\mu_\rho(f)=\Omega_\rho(\log k)
    \qquad\text{and}\qquad
    D_{\varepsilon}^{\mu,k}(f)=O_\varepsilon(k\log\log k).
  \]
\end{corollary}

\begin{proof}
  Set $a=\lfloor(\log_2 k)/2\rfloor$. Take $f$ to be the $a$-ary pointer-jumping function of depth $2^a$ with its Rao--Sinha distribution $\mu$.
  By \ifSubfilesClassLoaded{Rao and Sinha~\cite[Corollary~1.3]{RS18}}{\cref{thm:rs-pointer-information,thm:rs-pointer-communication}}, the protocol has internal information cost $O(\log a)$ and error at most $4/a$, while $\DCC^\mu_\rho(f)=\Omega_\rho(a)=\Omega_\rho(\log k)$.
  Run $k$ independent copies of the protocol in parallel. Pad finished copies with fixed messages.
  In each round the speaker sends one vector. The schedule in Figure~2 of~\cite{RS18} gives $r\le 2(2^a+1)=O(\sqrt{k})$ messages, and the transcript determines every output.
  By independence, the internal information costs add, giving $I=O(k\log a)$.

  Apply \cref{thm:br-bounded-rounds} with $\eta=\varepsilon/(4r)$. Its bound on the conditional expected communication is
  \[
    B=O_\varepsilon(I+r\log(2r))
     =O_\varepsilon(k\log a+\sqrt{k}\log k)
     =O_\varepsilon(k\log\log k).
  \]
  Stop after $\lceil4B/\varepsilon\rceil$ bits and output zeros on timeout.
  By Markov's inequality, the conditional timeout probability is at most $\varepsilon/4$.
  Each coordinate therefore has error at most $4/a+r\eta+\varepsilon/4\le\varepsilon$ for large $k$.
\end{proof}

On this family, $D_{\varepsilon}^{\mu,k}(f)=O_{\varepsilon,\rho}\bigl((k\log\log k/\log k)\,\DCC^\mu_\rho(f)\bigr)$.

For equal errors $\varepsilon=\rho\ge1/2$, this bound holds because always outputting the more likely bit gives zero communication.
For fixed $0<\varepsilon<\rho<1/2$, the additive constant in the distributional direct sum bound\ifSubfilesClassLoaded{}{ of \cref{thm:intro-direct-sum}} is negligible since $\DCC^\mu_\rho(f)\to\infty$.
Its $k/\log(2+k)$ factor is therefore optimal up to a factor of $O(\log\log k)$.

% ============================================================================
% Appendices
% ============================================================================
\appendix
% !TEX root = ../main.tex
\section{The Coin-Flipping Protocol}
\label{app:hyperbolic-coin}

In Step~3 of $\SampleRa$, Alice and Bob each hold a private non-negative real number ($\Lambda_A$ and $\Lambda_B$, respectively) and a public parameter $M > 0$. They need to flip a coin $B \in \{0,1\}$ satisfying
\[
  \Pr[B = 1] = \frac{\Lambda_A\Lambda_B}{M + (\Lambda_A\Lambda_B)^2/(4M)}.
\]
By the AM--GM inequality, $M + \Lambda^2/(4M) \ge \Lambda \ge 0$, so this quantity always lies in $[0,1]$. Notice that $\Lambda_A$ and $\Lambda_B$ may be arbitrarily large or small, so neither party can afford to transmit their values directly. Below we show how to
implement this coin flip exactly at $O(1)$ expected ideal cost. 
The main idea is to convert the bias into the form $2\alpha\beta/(\alpha^2+\beta^2)$ where Alice owns $\alpha=2M/\Lambda_A$ and Bob owns $\beta=\Lambda_B$. Then we resolve their mantissas bit by bit as in \cref{lem:single-slot}.

\begin{theorem}
  \label{thm:hyperbolic-coin}
  Let $M > 0$ be a publicly known real parameter. Suppose Alice privately holds a real number $\Lambda_A \ge 0$ and Bob privately holds a real number $\Lambda_B \ge 0$, and write $\Lambda = \Lambda_A \Lambda_B$. There exists a public-coin protocol $\HypCoin(\Lambda_A, \Lambda_B; M)$ in the equality oracle model after which Alice and Bob output the same random bit $B \in \{0, 1\}$ satisfying
  \[
    \Pr[B = 1] = \frac{\Lambda}{M + \Lambda^2 / (4M)}, \qquad
    \Pr[B = 0] = 1 - \frac{\Lambda}{M + \Lambda^2 / (4M)}.
  \]
  Moreover, the expected ideal cost of $\HypCoin(\Lambda_A, \Lambda_B; M)$ is $O(1)$, bounded by an absolute constant independent of $M$, $\Lambda_A$, and $\Lambda_B$.
\end{theorem}

\begin{proof}
First, Alice and Bob spend $2$ bits to check whether $\Lambda_A = 0$ or $\Lambda_B = 0$;
if either is zero, both halt and output $0$. Assume now that $\Lambda_A, \Lambda_B > 0$,
and let Alice set $\alpha := 2M/\Lambda_A$ and Bob set $\beta := \Lambda_B$. If we write
$\alpha = 2^K r_A$ and $\beta = 2^L r_B$ with integer exponents $K, L \in \mathbb{Z}$ and
mantissas $r_A, r_B \in [1,2)$, the target probability becomes
\[
  p := \frac{\Lambda}{M + \Lambda^2/(4M)}
     = \frac{2\alpha\beta}{\alpha^2 + \beta^2}
     = \frac{2 \cdot 2^d r_A r_B}{2^{2d} r_A^2 + r_B^2}, \qquad \text{where } d := K - L.
\]

Alice and Bob first learn $d$. They use three equality queries testing if
$K=L-1$, $K = L$, or $K = L+1$ to show whether $d=-1,d=0$ or $d=1$. If one matches, they proceed with the revealed $d$ and scaling factor $s_d := 1$. Otherwise, for $m = 2, 3, \dots$, they use two equality queries to test if $|d|=m$ by testing $K=L+m$ and $K=L-m$. If one matches, they proceed with the revealed $d \in \{m, -m\}$ and $s_d := 2^{m-2}$, and if not, they flip a fair public coin, halting with output $0$ on tails and continuing to $m + 1$ on heads.

Once $d$ and $s_d$ are known, Alice and Bob need to flip a coin with probability
\[
  g_d(r_A,r_B)
  := s_d \cdot \frac{2\cdot 2^d r_A r_B}
  {2^{2d}r_A^2+r_B^2}.
\]
To apply \cref{lem:single-slot}, Alice and Bob locally construct the distributions
\[
  P_A = \big((r_A-1)^2,1-(r_A-1)^2\big),
  \qquad
  P_B = \big((r_B-1)^2,1-(r_B-1)^2\big),
\]
respectively. For $u =(u_1,u_2,u_3,u_4)\in[0,1]^4$, define
\[
  m_1(u)=g_d(1+u_1,1+u_3),
  \qquad
  m_2(u)=1-m_1(u).
\]
Alice and Bob run $\Pi_{\mathrm{slot}}$ in
\cref{lem:single-slot} with input distributions $P_A,P_B$ and weights $m_1,m_2$. They output $B=1$ if the sampled index is $1$, and $B=0$ otherwise.

\paragraph{Correctness.}
We first verify that $g_d(x,y) \in (0,1]$ and $|\partial_x g_d|, |\partial_y g_d| \le 1$
on $[1,2]^2$. For $|d| \le 1$, AM--GM gives $g_d(x,y) \le 1$. For $d \ge 2$, we have
$g_d(x,y) = \frac{\frac{1}{2}xy}{x^2 + 2^{-2d}y^2} < 1$ since $y \le 2 \le 2x$, and the
case $d \le -2$ is symmetric. In all cases, $g_d(x,y)$ has the form
$\frac{cxy}{ax^2 + by^2}$ ($a,b,c > 0$), so
\[
  |\partial_x g_d(x,y)|
  = \frac{g_d(x,y)}{x} \cdot \frac{|by^2 - ax^2|}{ax^2 + by^2} \le 1,
\]
and symmetrically $|\partial_y g_d(x,y)| \le 1$.

Consequently, for all $u = (u_1, u_2, u_3, u_4) \in [0,1]^4$, we have
$(1 + u_1, 1 + u_3) \in [1,2]^2$, so $m_1(u) \in (0,1]$ and $m_2(u) = 1 - m_1(u) \in [0,1)$.
They are non-negative with total weight $m_1 + m_2 \equiv 1$. Moreover, by the mean value
theorem, $|m_1(u) - m_1(u')| \le |u_1 - u_1'| + |u_3 - u_3'| \le 2\|u - u'\|_\infty$
(and identically for $m_2$), so both $m_1$ and $m_2$ are $2$-Lipschitz in the
$\ell_\infty$-norm. By \cref{lem:single-slot}, conditional on entering the second
phase, $\Pi_{\mathrm{slot}}$ outputs $j = 1$ (and hence $B = 1$) with probability
$m_1/(m_1 + m_2) = g_d(r_A, r_B) = s_d p$. In the first phase, the parties reach the
second phase with probability $1$ if $|d| \le 1$ and with probability
$2^{-(m-2)} = 1/s_d$ if $|d| = m \ge 2$ (requiring $m - 2$ consecutive heads). Hence
$\Pr[B = 1] = \frac{1}{s_d} \cdot s_d p = p$.

\paragraph{Expected ideal cost.}
The zero check and initial $|d| \le 1$ queries cost $5$ operations. For $m \ge 2$,
iteration $m$ is reached with probability at most $2^{-(m-2)}$ and uses $2$ equality
queries, contributing at most $\sum_{m=2}^{\infty} 2 \cdot 2^{-(m-2)} = 4$ queries in
expectation. The second phase is entered with probability $1/s_d \le 1$; when entered,
\cref{lem:single-slot} (with $L = 2$ and total weight $1$) guarantees that
$\Pi_{\mathrm{slot}}$ uses $O(1 + \log(1 + 2/1)) = O(1)$ bits in expectation and no
equality queries. Summing all terms yields an expected ideal cost of $O(1)$ independent
of $M$, $\Lambda_A$, and $\Lambda_B$.
\end{proof}
% !TEX root = ../main.tex
\section{Proof of \texorpdfstring{\cref{lem:hyperbolic-damping}}{the Discretization Lemma}}
\label{app:hyperbolic-damping}

\begin{lemhyperbolicrestate}[Restated]
Let $\mathcal{R} \subset (0, 1]$ be a nonempty finite set containing all rate parameters of the exponential distributions that may be used. Then there exist a finite alphabet $\Omega_{\mathcal{R}}$ of size $|\Omega_{\mathcal{R}}| \le \frac{|\mathcal{R}|(|\mathcal{R}|+1)}{2} + 1$ and a family of probability distributions $\{M_{\lambda}\}_{\lambda \in \mathcal{R}}$ supported on $\Omega_{\mathcal{R}}$, such that
\[
  \sum_{c \in \Omega_{\mathcal{R}}} \sqrt{M_{\lambda}(c)\, M_{\lambda'}(c)}
  = \frac{2\sqrt{\lambda\lambda'}}{\lambda + \lambda'}
  \qquad \forall \lambda, \lambda' \in \mathcal{R}.
\]
\end{lemhyperbolicrestate}

\begin{proof}[Proof of \cref{lem:hyperbolic-damping}]
Let $r_0 = |\mathcal{R}|$ and $\lambda_{\min} = \min \mathcal{R} > 0$. For each $\lambda \in \mathcal{R}$, define the normalized rate $\alpha_{\lambda} := \lambda / \lambda_{\min} \ge 1$. Under the change of variable $u = e^{-\lambda_{\min}\xi} \in (0, 1]$, the exponential distribution $\mathrm{Exp}(\lambda)$ on $[0, \infty)$ is pushed forward to the continuous probability density on $[0, 1]$ given by
\[
  f_{\lambda}(u) := \alpha_{\lambda} u^{\alpha_{\lambda} - 1} \qquad (u \in [0, 1]),
\]
with the convention $0^0 = 1$ (so $f_{\lambda_{\min}}(u) \equiv 1$). A direct integration gives, for all $\lambda, \lambda' \in \mathcal{R}$,
\[
  \int_0^1 f_{\lambda}(u)\,\mathrm{d}u = 1,
  \qquad
  \int_0^1 \sqrt{f_{\lambda}(u) f_{\lambda'}(u)}\,\mathrm{d}u
  = \sqrt{\alpha_{\lambda}\alpha_{\lambda'}} \int_0^1 u^{\frac{\alpha_{\lambda} + \alpha_{\lambda'}}{2} - 1}\,\mathrm{d}u
  = \frac{2\sqrt{\alpha_{\lambda}\alpha_{\lambda'}}}{\alpha_{\lambda} + \alpha_{\lambda'}}
  = \frac{2\sqrt{\lambda\lambda'}}{\lambda + \lambda'}.
\]

Now let $D := r_0 + \binom{r_0}{2} = \frac{r_0(r_0+1)}{2}$, and define the continuous map $\Phi : [0, 1] \to \mathbb{R}^D$ by
\[
  \Phi(u) := \Big(\,(f_{\lambda}(u))_{\lambda \in \mathcal{R}},\; \big(\sqrt{f_{\lambda}(u) f_{\lambda'}(u)}\big)_{\{\lambda, \lambda'\} \subset \mathcal{R},\, \lambda < \lambda'}\,\Big).
\]
Because $[0, 1]$ is compact and $\Phi$ is continuous, the image $\Phi([0, 1])$ is compact, and hence its convex hull $\operatorname{conv}(\Phi([0, 1])) \subset \mathbb{R}^D$ is also compact. Every Riemann sum $\frac{1}{N}\sum_{k=1}^N \Phi(k/N)$ is a convex combination of points in $\Phi([0, 1])$, so letting $N \to \infty$ shows that $\int_0^1 \Phi(u)\,\mathrm{d}u \in \operatorname{conv}(\Phi([0, 1]))$.

By Carath\'eodory's theorem, there exist $m \le D + 1$ points $u_1, \dots, u_m \in [0, 1]$ and weights $\mu_1, \dots, \mu_m \ge 0$ with $\sum_{j=1}^m \mu_j = 1$ such that
\[
  \sum_{j=1}^m \mu_j \Phi(u_j) = \int_0^1 \Phi(u)\,\mathrm{d}u.
\]
Set $\Omega_{\mathcal{R}} := [m]$ and $M_{\lambda}(j) := \mu_j f_{\lambda}(u_j) \ge 0$ for each $\lambda \in \mathcal{R}$ and $j \in [m]$. Matching coordinates of the identity above immediately yields:
\begin{enumerate}
  \item $\sum_{j=1}^m M_{\lambda}(j) = \sum_{j=1}^m \mu_j f_{\lambda}(u_j) = \int_0^1 f_{\lambda}(u)\,\mathrm{d}u = 1$, so each $M_{\lambda}$ is a valid probability distribution on $\Omega_{\mathcal{R}}$;
  \item for all distinct $\lambda, \lambda' \in \mathcal{R}$ (and trivially for $\lambda = \lambda'$ by~(1)),
  \[
    \sum_{j=1}^m \sqrt{M_{\lambda}(j) M_{\lambda'}(j)}
    = \sum_{j=1}^m \mu_j \sqrt{f_{\lambda}(u_j) f_{\lambda'}(u_j)}
    = \int_0^1 \sqrt{f_{\lambda}(u) f_{\lambda'}(u)}\,\mathrm{d}u
    = \frac{2\sqrt{\lambda\lambda'}}{\lambda + \lambda'}.
  \]
\end{enumerate}
Since the entire construction depends only on $\mathcal{R}$, fixing a canonical choice of $(m, (u_j), (\mu_j))$ completes the proof.
\end{proof}

% ============================================================================
% Bibliography (Paste BibTeX entries directly into references.bib)
% ============================================================================
\bibliographystyle{alpha}
\bibliography{references}

\end{document}